\documentclass[11pt,a4paper]{article}
\usepackage[T1]{fontenc}
\usepackage[utf8]{inputenc}
\usepackage[margin=1in]{geometry}
\usepackage{amsmath,amssymb,booktabs,graphicx,array,longtable}
\usepackage{placeins}
\usepackage{needspace}
\usepackage{etoolbox}
\makeatletter
\@ifundefined{@startpbox@action}{%
  \patchcmd{\@startpbox}{\@arrayparboxrestore}{\@arrayparboxrestore\raggedright\arraybackslash\hyphenpenalty=10000\relax}{}{\PackageWarning{main}{p-column patch failed}}%
}{%
  \patchcmd{\@startpbox@action}{\@arrayparboxrestore}{\@arrayparboxrestore\raggedright\arraybackslash\hyphenpenalty=10000\relax}{}{\PackageWarning{main}{p-column patch failed}}%
}
\makeatother
\usepackage{caption}
\usepackage{xurl}
\usepackage[numbers]{natbib}
\usepackage[hidelinks]{hyperref}
\usepackage{doi}
\graphicspath{{./}}
\newcommand{\suppfigure}[3]{%
  \begin{figure}[p]\centering
  \includegraphics[width=\linewidth,height=0.72\textheight,keepaspectratio]{#1}
  \caption{#2}\label{#3}\end{figure}}
\title{\fontsize{14.5}{18}\selectfont GLIMPSE: Representations of gaze and pupil size\\for
decoding and predicting behaviour and individual differences}
\author{Roy Urbach, Roy Segal and Tomer Fekete\\[3pt]
\normalsize brain.space\\[2pt]
\normalsize Correspondence: \texttt{roy.urbach@\{gmail.com, brain.space\}}}
\date{}
\hypersetup{hypertexnames=false}
\makeatletter
\let\glimpseMakeTitle\maketitle
\let\glimpseInnerTitle\@maketitle
\makeatother
\begin{document}
\addtocontents{toc}{\protect\setcounter{tocdepth}{-1}}
\maketitle
\begin{abstract}
Eye movements and pupil size reflect tasks, behaviour and individual characteristics.
We examine these overlapping influences using GLIMPSE, a self-supervised encoder
combining masked reconstruction and latent prediction, in a proprietary cohort of
21,160 quality-filtered recordings from 4,886 participants. GLIMPSE identifies tasks
and stages and decodes individual responses. Most notably, a single pre-task ocular
recording predicts aggregated performance across a participant's tasks and sessions
($r=0.480$) and performance in the upcoming task across five paradigms
($r=0.225$--$0.496$; 0.221--0.373 after removing age). An exploratory decomposition
finds the instruction to close the eyes particularly informative, beyond evaluated
closure-latency and sample-validity controls. The same representation ranks age
across ages 18--78 (Pearson $r=0.604$; Spearman $\rho=0.432$). Gaze position and pupil dynamics contribute
differently across readouts; adding latent prediction to
reconstruction consistently improves age prediction. Although
within-person prediction of upcoming responses remains modest, GLIMPSE captures
substantial differences between participants, connecting task structure, behaviour
and individual characteristics through a shared ocular representation.
\end{abstract}

\section{Introduction}
Eye movements and pupil dynamics reflect what an observer sees and does, as well
as characteristics of the observer. These overlapping influences complicate their
interpretation: task classification may reflect visual layout rather than cognitive
demands, and behavioural prediction may reflect differences between people rather
than changes in state. Can a shared ocular representation help examine these
influences together?

Conventional eye-tracking measures illustrate these overlapping sources of
information. Some signals depend on what is presented: pupils dilate as
luminance decreases~\cite{guillon2016pupil}, observers make more saccades
and microsaccades when freely exploring natural rather than blank
scenes~\cite{otero2008saccades} and blink rates are higher during fear-provoking
than erotic film clips~\cite{maffei2019blink}. Other changes reflect task demands and behaviour.
Harder visual searches elicit smaller saccades, and fatigue slows saccades
of matched amplitude~\cite{mahanama2022review}; the low/high index of pupillary
activity decreases with difficulty in mental calculation and memorized eye typing,
and with perceived effort during eye typing~\cite{duchowski2020lhipa}.
Blink timing during stimulus viewing is also associated with memory: longer inter-blink intervals during
film viewing have been associated with better scene recall four weeks
later~\cite{shin2015memory}.
Task-related ocular responses can also reflect individual characteristics:
during fetal ultrasound examinations, operators show greater pupil dilation
during brain than heart imaging, with somewhat greater dilation in experienced
operators~\cite{sharma2021ultrasound}. Older adults tend to initiate saccades
more slowly and have smaller pupils, especially in dim
light~\cite{warren2013latency,guillon2016pupil}. Eye movements during everyday
activities have predicted neuroticism, extraversion, agreeableness,
conscientiousness and perceptual curiosity~\cite{hoppe2018eye}. Learned eye-tracking
features have also been used to classify attention-deficit/hyperactivity
disorder~\cite{deng2023adhd,ranathunga2026adhd}, autism spectrum
disorder~\cite{li2021obf}, and Parkinson's
disease~\cite{sandoval2024parkinson,uribarri2026parkinson}.

Beyond reflecting ongoing behaviour, ocular dynamics can also carry
information about behaviour before it occurs. Pupil dilation begins before
self-initiated finger movements and increases with movement
complexity~\cite{richer1985pupillary}. During visual detection, dilation
is greater before ``yes'' than ``no'' responses regardless of target
presence, particularly among conservative observers~\cite{degee2014decision}.
Such predictive information may extend beyond individual responses to
performance in subsequent cognitive tasks. Pupillary instability at rest
has identified later vigilance impairment in sleep-deprived
participants~\cite{maccora2019}, while greater fixation stability and
lower pupil variability during a two-minute resting period have been
associated with better subsequent inhibitory control~\cite{zhou2024}.
However, studies using baseline pupil measures have also yielded null findings.
Neither mean resting pupil size nor
its variability was significantly associated with fluid intelligence, working
memory capacity or attentional control~\cite{ruuskanen2024}. In visual
working-memory tasks, pretrial pupil diameter did not consistently distinguish successful from
unsuccessful trials, but greater variability in pretrial diameter across trials
was associated with poorer overall performance~\cite{robison2019}. Predefined measures may miss informative
temporal patterns and interactions between ocular signals, motivating
representations learned directly from continuous recordings.

Gaze representation learning already supports biometric
recognition~\cite{bautista2021clrgaze,jager2019deep,lohr2022ekyt,qin2025emmixformer}.
SP-EyeGAN uses synthetic eye movements for contrastive pretraining and subsequent
reading-comprehension prediction~\cite{prasse2023speyegan}; OBF combines reconstruction,
future-sample prediction and contrastive learning for autism and viewed-stimulus
classification~\cite{li2021obf}. Gaze-READ adapts the time-series model MOMENT through
masked modelling for anomaly detection~\cite{goswami2024moment,johari2025gazeread}.
More broadly, self-supervised objectives span input reconstruction~\cite{he2022mae},
target-network alignment~\cite{grill2020byol,caron2021dino}, and masked latent prediction
with joint-embedding predictive architectures (JEPA)~\cite{assran2023ijepa,bardes2024vjepa}.
Whether one ocular representation can support these diverse behavioural and
individual readouts remains less explored.

\noindent\textbf{Contributions.} We introduce GLIMPSE, a self-supervised encoder
for gaze and pupil dynamics, with three main contributions.

First, we combine masked reconstruction with, to our knowledge, the first
JEPA-style masked latent prediction of recorded ocular signals. Pretrained on
11,379 recordings from 2,609 participants, GLIMPSE benefits from latent
prediction in our runs, particularly for age prediction, with a smaller gain
for aggregated performance.

Second, we evaluate a single frozen representation across task and stage
identification, response decoding and prediction of individual differences,
outperforming the evaluated small MOMENT and Moirai checkpoints on most
readouts, including after gaze adaptation. Our analyses distinguish task-stage
recognition from behavioural correlates of cognitive load, and response
decoding from prediction beyond behavioural history.

Third, we show that a single pre-task recording predicts aggregated performance
across tasks and sessions ($r=0.480$), upcoming-task performance across five
paradigms and chronological age ($r=0.604$). Performance associations persist
after age adjustment. An exploratory decomposition identifies the eye-closing
instruction as particularly informative about aggregated performance, beyond
the evaluated closure-latency and validity controls. Input comparisons reveal
distinct contributions of
gaze position, pupil dynamics and missingness.

\section{GLIMPSE: learning from ocular recordings}
\label{sec:our-method}
\begin{figure}[tbp]
\centering
\includegraphics[width=\linewidth]{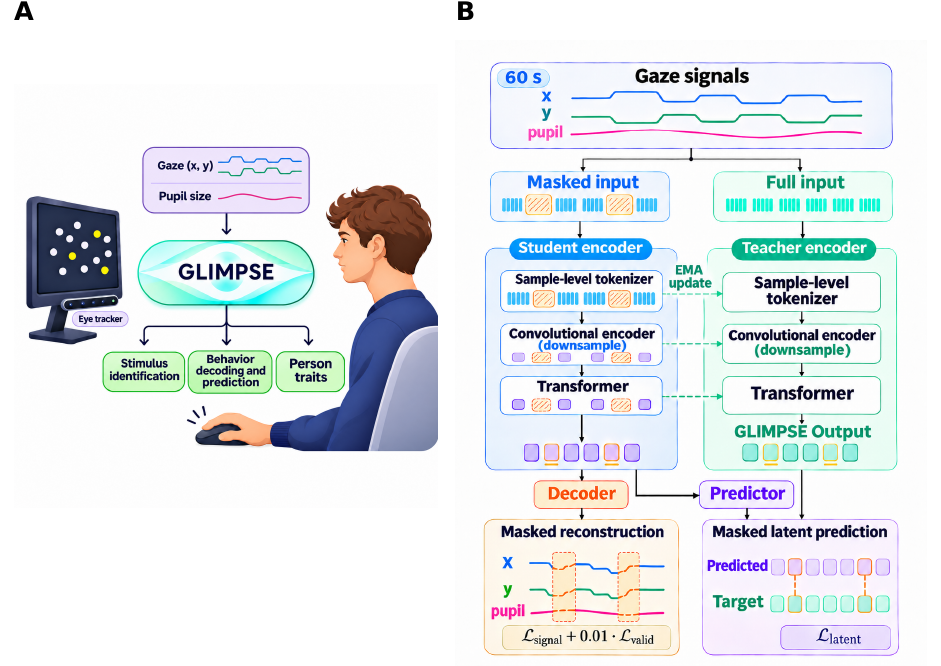}
\caption{\textbf{GLIMPSE learns representations of ocular dynamics.}
(A) An eye tracker records horizontal and vertical gaze position and pupil size
during rest and cognitive tasks. GLIMPSE encodes these time series into a shared
representation. Separate readouts trained on frozen embeddings identify tasks
and their stages, decode or predict individual responses, and predict cognitive
performance and chronological age from pre-task rest.
(B) A student encoder processes masked input; an
exponential-moving-average teacher sees unmasked input. The decoder reconstructs
signals and validity, while the latent predictor estimates teacher representations.
Downstream readouts use frozen teacher embeddings.}
\label{fig:overview}
\end{figure}

We developed \emph{Gaze Latent and Input Masked Prediction Self-supervised Encoder}
(GLIMPSE) to learn a shared representation of gaze and pupil dynamics across rest
and cognitive tasks. Each recording follows a common progression: eyes-open
fixation, an instruction to close the eyes, eyes-closed rest, and then a cognitive
task (Figure~\ref{fig:overview}A). These recordings therefore contain both sustained
periods under similar conditions and transitions between them, providing varied
temporal structure for the encoder to learn from.
The cohort contains 21,160 quality-filtered recordings
from 4,886 participants, with participant-disjoint training, validation and test
splits. Task coverage and exclusions are specified in Methods
(Section~\ref{sec:methods-dataset-recording-selection}).

Recordings are first preprocessed to remove artefacts around blinks, and each eye's
pupil diameter is standardised using whole-recording statistics (Methods,
Section~\ref{sec:methods-preprocessing}).
GLIMPSE encodes 60-second windows of eye-averaged gaze position and standardised
pupil diameter, retaining whether samples were observed or missing (for example, due to blinks).
GLIMPSE connects local ocular dynamics with their broader temporal context.
It first embeds gaze position and pupil diameter at each time step, assigning a
separate learned token when signals are missing. Temporal convolutions build
local features, and self-attention relates them across the 60-second
window~\cite{vaswani2017attention,dosovitskiy2021vit}.

During pretraining,
a student encoder processes masked inputs and predicts both the original signals
and representations produced by an exponential-moving-average (EMA) teacher that
sees the unmasked window (Figure~\ref{fig:overview}B), combining masked
autoencoding~\cite{he2022mae} with JEPA-style latent prediction~\cite{assran2023ijepa}. Naturally missing and
artificially masked samples are replaced by distinct learnable representations; signal reconstruction uses
valid masked samples, while a separate loss predicts original validity.
Architecture, losses and optimisation are detailed in Methods
(Section~\ref{sec:methods-architecture-pretraining}).

The main model's evaluations use frozen EMA embeddings of unmasked windows. Ridge
readouts predict performance and age, and attentive probes classify tasks, stages
and responses. Only these supervised readouts are fitted, allowing the analyses
to examine different information in the same representation
(Methods, Section~\ref{sec:methods-splits-and-probes}).

We compare GLIMPSE with handcrafted gaze features, the gaze-specific encoder
OBF~\cite{li2021obf}, the time-series models MOMENT~\cite{goswami2024moment} and
Moirai~\cite{woo2024moirai} before and after gaze adaptation, and randomly
initialised and supervised versions of the same architecture.
We also compare models using gaze position alone, pupil diameter alone or sample
validity alone, alongside models trained with reconstruction alone or latent
prediction alone.

\section{Results}
\label{sec:results}
We examine task structure (Section~\ref{sec:results-task-stage-classification}),
behavioural correlates of load (Section~\ref{sec:results-stage-preference-vs-performance})
and individual responses (Section~\ref{sec:results-nback-response-decoding}), then
performance and age predicted from pre-task recordings
(Sections~\ref{sec:results-rest-predicts-performance}--\ref{sec:results-rest-predicts-age}).
Section~\ref{sec:results-input-and-objective-ablations} compares the contributions
of ocular signals and learning objectives.

\subsection{Gaze identifies tasks and their stages}
\label{sec:results-task-stage-classification}
\begin{figure}[tbp]
\centering
\includegraphics[width=\linewidth]{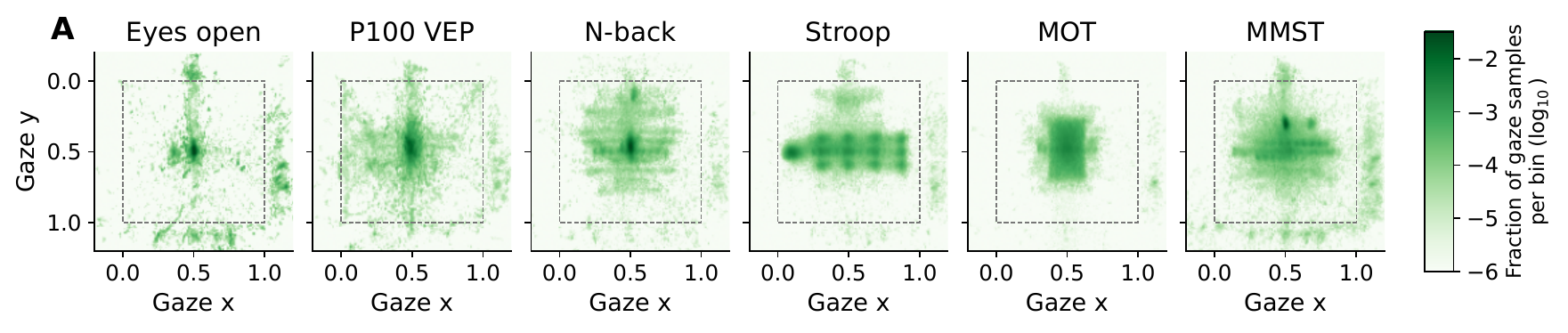}\par\medskip
\includegraphics[width=\linewidth]{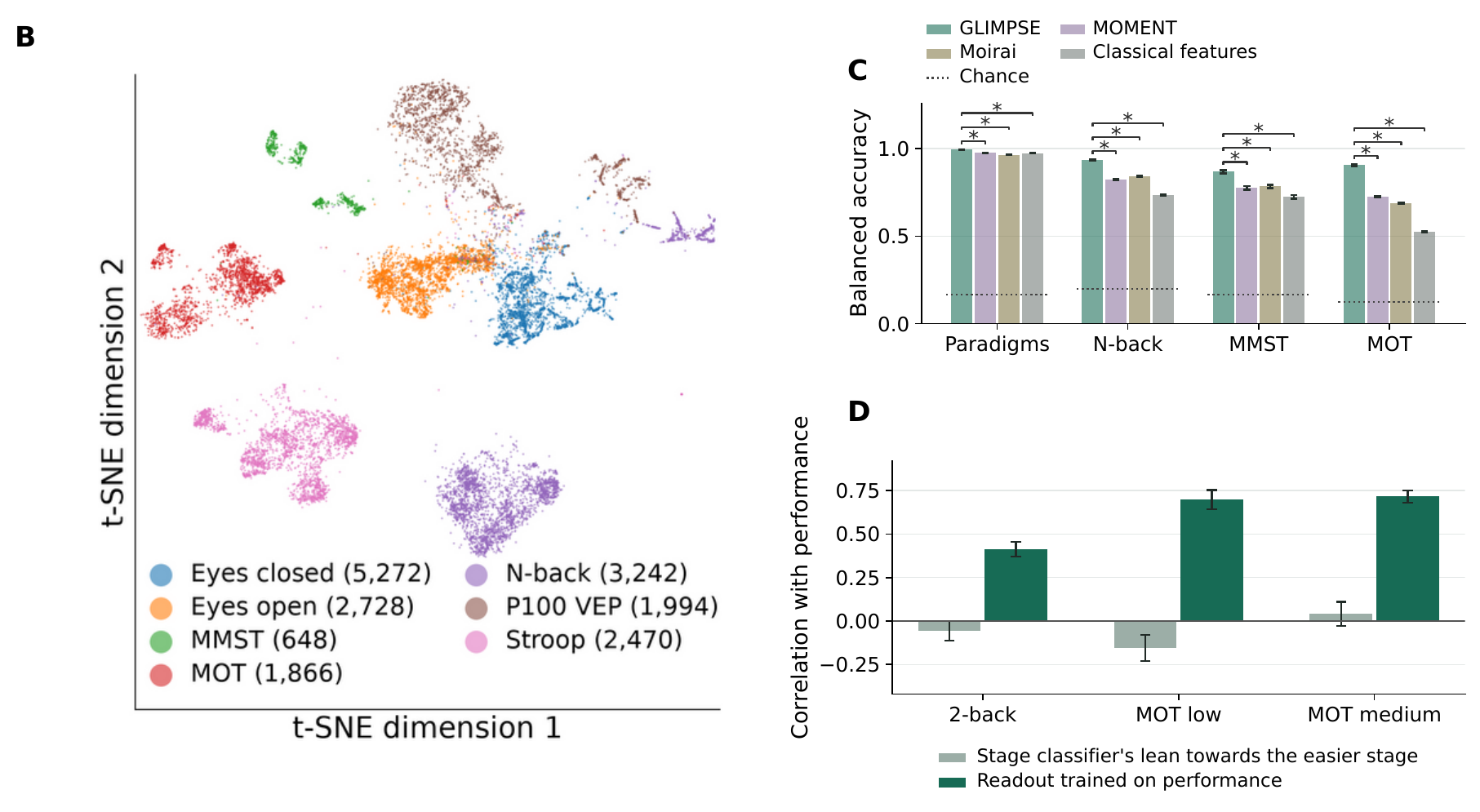}
\caption{\textbf{Gaze distinguishes tasks and stages.}
(A) Gaze-density maps from 40 equally weighted training recordings per paradigm
($\log_{10}$ sample fraction). (B) Descriptive t-SNE by paradigm, with rest stages
separate. (C) Balanced accuracy: GLIMPSE, validation-selected MOMENT/Moirai, and
classical features. (D) Correlations with 2-back $d'$ and MOT partial-credit
accuracy on the same intermediate-stage recordings: grey, stage preference;
green, direct performance readout. These readouts are not tested against each
other. Error bars: 95\% participant-bootstrap intervals. Brackets in C mark
significant score differences using shared participant-bootstrap draws
(Holm-adjusted $p<0.05$). Full results: Supplementary
Tables~\ref{tab:supp-task-stage-classification}--\ref{tab:supp-within-task-performance-readout}.}
\label{fig:task-stage-classification-and-performance}
\end{figure}

Recognising tasks provides a first check of what GLIMPSE preserves. The raw gaze
already offers a clue: gaze-position heatmaps differ visibly between tasks.
These differences are also reflected in the embedding space, which is structured
by task identity (Figure~\ref{fig:task-stage-classification-and-performance}A,B). A probe identifies
six paradigms with \textbf{0.995 balanced accuracy}, exceeding the time-series
foundation models MOMENT (0.976) and Moirai (0.965) and handcrafted gaze features summarised over
one-second intervals (0.974; all Holm-adjusted $p\leq0.028$; Figure~\ref{fig:task-stage-classification-and-performance}C;
Methods, Section~\ref{sec:methods-classical-baselines}).
We evaluated several variants of MOMENT and Moirai, unadapted and adapted to gaze
(Methods, Section~\ref{sec:methods-tsfm-baselines}). For each readout, the variant with
the best validation score is shown, and we refer to it simply as MOMENT or Moirai from here
on; all variants are reported in the Supplementary Tables.

Within-task stages, including rest, are also distinguished: balanced accuracy reaches
\textbf{0.935} for n-back, \textbf{0.868} for the Mannheim Multicomponent Stress
Test (MMST) and \textbf{0.906} for multiple-object tracking (MOT), versus 0.842,
0.784 and 0.725 for the strongest evaluated time-series models. The gaze-specific
encoder OBF, used without adaptation, also scores lower (Supplementary
Table~\ref{tab:supp-task-stage-classification}). More surprisingly, pupil-only
GLIMPSE reaches 0.861, 0.704 and 0.720, respectively. 
This might be partially explained by differences in stimulus luminance. 
GLIMPSE therefore distinguishes both tasks and their stages.
We next asked whether its stage predictions also reflect how demanding a
participant finds the task.

\subsection{Stage preferences miss behavioural correlates of cognitive load}
\label{sec:results-stage-preference-vs-performance}
Classifying nominal difficulty levels is sometimes taken as evidence that gaze reflects cognitive
load. Yet a classifier might distinguish levels from their displays and timing without capturing
how demanding a participant finds them~\cite{touati2026crouching}. Using performance as a correlate of
subjective load, we tested recordings from intermediate stages: does favouring
the easier neighbouring stage accompany better performance? For example, someone
who finds 2-back less demanding might perform better and produce gaze patterns
more typical of 1-back than 3-back. For 2-back, this
\emph{stage preference} is $\log p(\text{1-back})-\log p(\text{3-back})$
(Methods, Section~\ref{sec:methods-stage-preference}).

The expected association did not emerge: 2-back gave $r=-0.06$ (95\% CI
[$-0.11$, $0.00$]), and neither low nor medium MOT showed a reliable association
in the expected direction (Figure~\ref{fig:task-stage-classification-and-performance}D).
Display timing differs between n-back stages, providing a possible alternative
basis for classification (Supplementary Figure~\ref{fig:supp-pupil-traces-all-nback-levels}).

This limitation need not extend to the representation.
Readouts trained directly on performance from the same embeddings predict n-back
sensitivity and MOT accuracy in held-out participants: $r=0.411$ for 2-back and
$0.701$--$0.717$ for MOT on the same recordings (Supplementary
Table~\ref{tab:supp-within-task-performance-readout}). Neither task provides
performance feedback, although the windows contain participants' responses.
Performance readouts therefore recover behavioural information that stage
preference misses. We next asked whether the embeddings also distinguish
individual responses within a recording.

\subsection{Individual responses leave a trace in pupil dynamics}
\label{sec:results-nback-response-decoding}
\begin{figure}[tbp]\centering
\includegraphics[width=\linewidth]{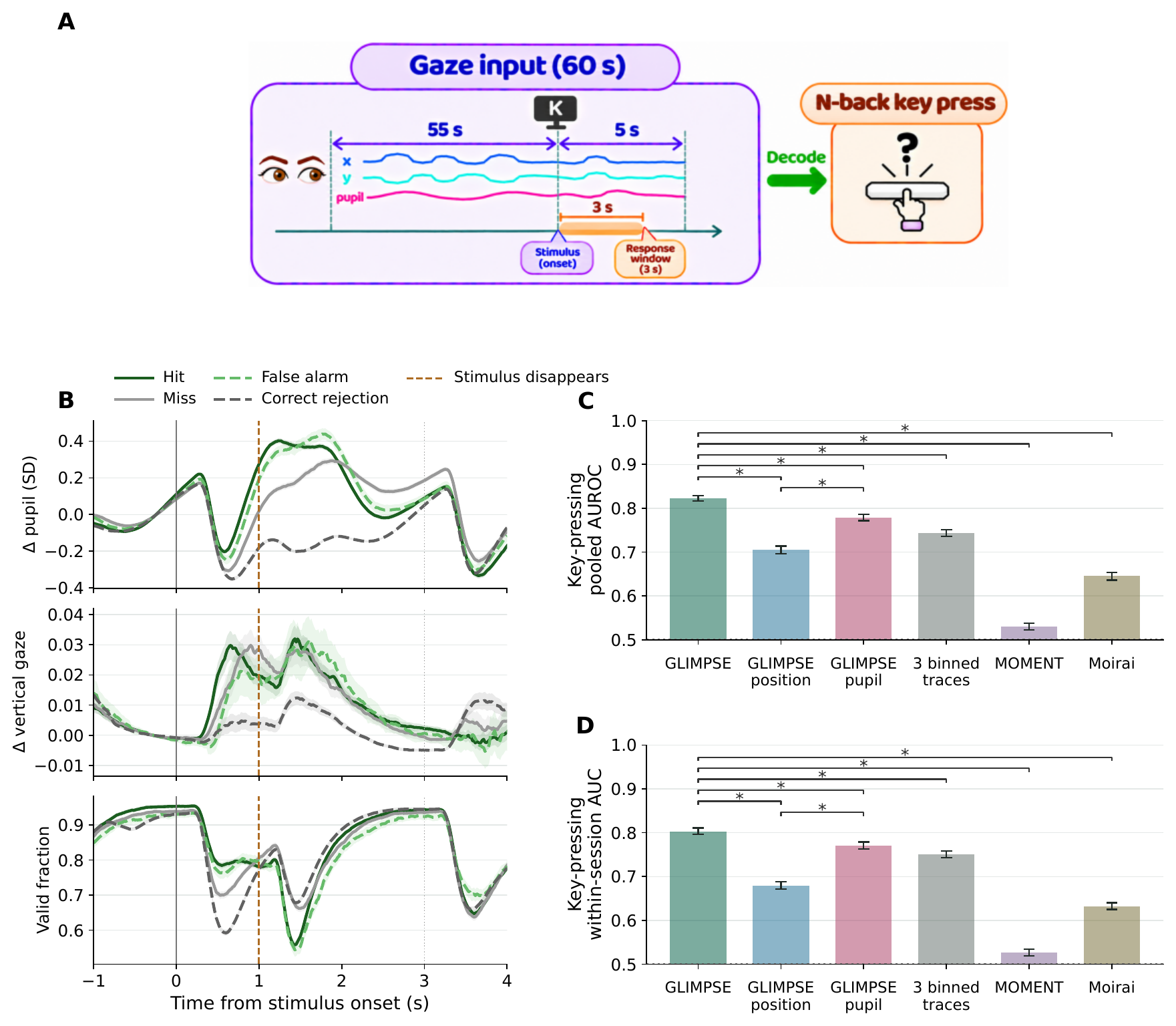}
\caption{\textbf{Individual responses leave a trace in gaze.}
(A) Decoding window: $-55$ to $+5$ seconds relative to stimulus onset.
(B) Stimulus-aligned 2-back traces (141,176 trials; 5,211 recordings;
2,007--5,041 per outcome), averaged within then across recordings; shading:
$\pm$1.96 SEM. (C,D) Pooled and within-session AUROC.
The classical decoder uses 90 features from 0--3-second traces
(100-ms bins), versus $-55$ to $+5$ seconds for all embedding probes. Error bars:
95\% participant-cluster bootstrap intervals; brackets: paired bootstrap tests
(Holm-adjusted $p<0.05$; Supplementary Table~\ref{tab:supp-nback-response-decoding}).}
\label{fig:nback-response-decoding}
\end{figure}

N-back provides a promising test for individual response decoding: pressing the space bar neither selects a screen
location nor changes the stimulus. Yet pressed trials, including false alarms,
show stimulus-aligned pupil dilation and changes in vertical gaze and validity
(Figure~\ref{fig:nback-response-decoding}B), consistent with established
response-related pupillary effects~\cite{richer1985pupillary,degee2014decision}.
An off-screen-gaze control argues against keyboard glances as their main
explanation (Supplementary Section~\ref{sec:supp-offscreen-gaze-control}).

From 60-second windows ending five seconds after onset, GLIMPSE decodes responses
with an area under the receiver operating characteristic curve (AUROC) of
\textbf{0.823} [0.817, 0.829], evaluated within n-back-level and target
conditions before averaging. Discrimination remains \textbf{0.803} [0.796, 0.811]
when trials are compared only within the same recording and condition, excluding
consistent between-recording differences as the explanation
(Figure~\ref{fig:nback-response-decoding}C,D).

Pupil-only input reaches 0.779, versus 0.705 for position and 0.650 for validity.
GLIMPSE also exceeds MOMENT and Moirai, which use 8.5-second chunk tokens, and a classical trace
decoder based on the three traces in Figure~\ref{fig:nback-response-decoding}B (Supplementary
Table~\ref{tab:supp-nback-response-decoding}). Thus, pupil dynamics carry response
information at the individual-trial level.

Furthermore, we examined whether GLIMPSE can predict a response, as opposed to decode it. 
Indeed, GLIMPSE predicts upcoming responses above chance from pre-stimulus gaze in all
three cognitive tasks examined: n-back, Stroop and Flanker. However, a behavioural
model using the participant's earlier responses, response times and trial
conditions performs substantially better across sessions. Adding GLIMPSE's
predictions to this model yields only small gains across sessions and no
statistically significant gain within sessions. In n-back, even when the
behavioural model uses earlier responses decoded from gaze by GLIMPSE instead of
the recorded responses, it performs at least as well as direct pre-stimulus
GLIMPSE prediction. This suggests that pre-stimulus prediction may draw on
response-history information already recoverable by decoding earlier trials
(Supplementary Section~\ref{sec:supp-prestimulus-response-prediction},
Figure~\ref{fig:supp-prestimulus-response-prediction}). 
Next, we sought to explore predictive information in GLIMPSE embeddings that could not be attributed to decoding.

\FloatBarrier
\subsection{Pre-task recordings predict cognitive performance}
\label{sec:results-rest-predicts-performance}
\begin{figure}[p]\centering
\captionsetup{font=small}
\includegraphics[width=\linewidth]{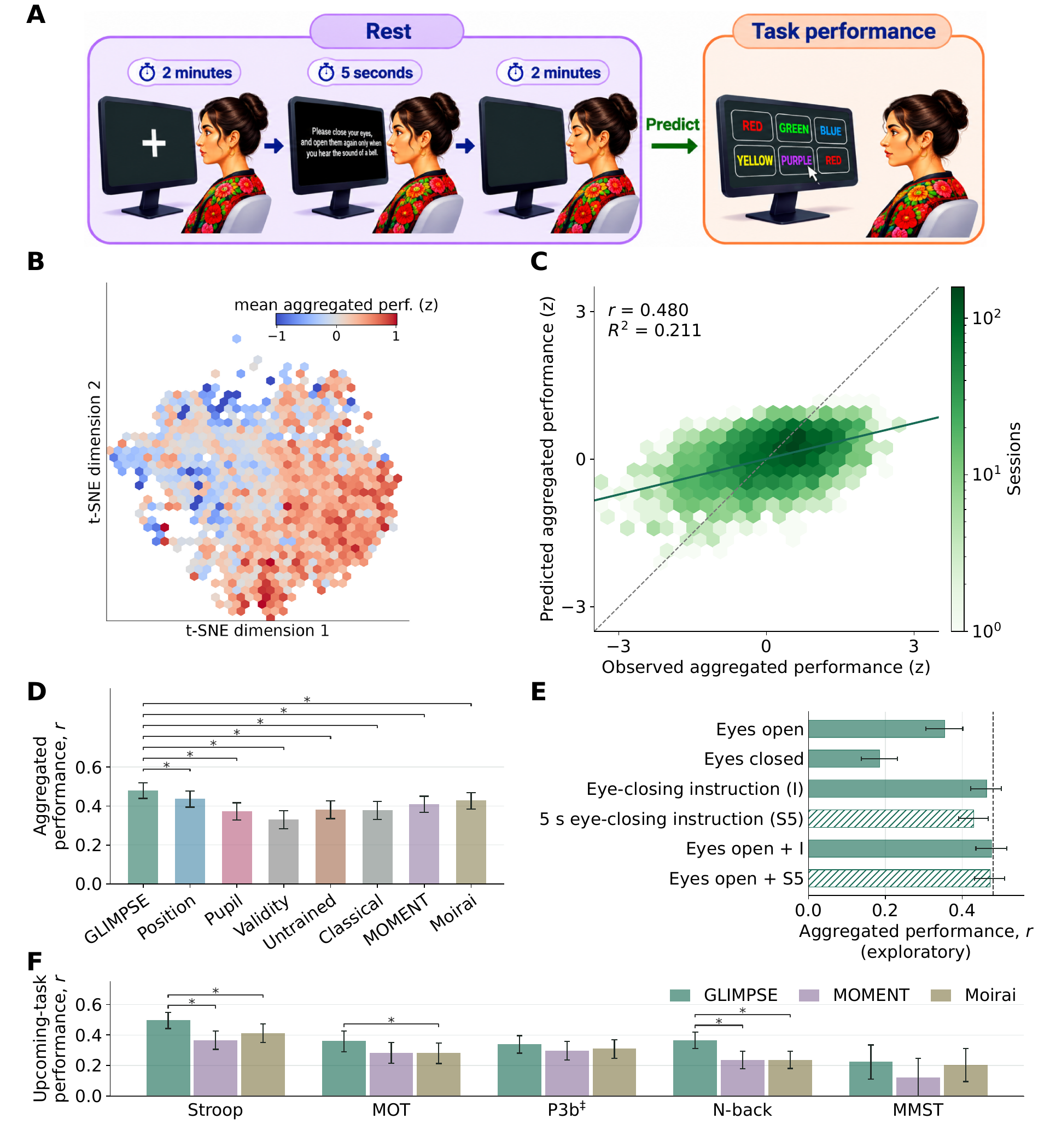}
\caption{\textbf{Pre-task ocular recordings predict performance.}
(A) Pre-task protocol: two minutes of eyes-open fixation, a five-second
eye-closing instruction and two minutes of eyes-closed rest. Readouts of frozen
GLIMPSE embeddings from these recordings predict performance aggregated across
the participant's tasks and sessions, or performance in the upcoming task.
(B) Descriptive t-SNE of eyes-open embeddings, coloured
by the participant-weighted mean observed performance per hexagon ($\geq3$ participants).
Labels average each participant's within-task median scores across at least two tasks,
using standardised accuracy, response speed and other task-specific measures
(Methods, Section~\ref{sec:methods-behavioural-performance-scores}). (C) Aggregated-performance
predictions from GLIMPSE embeddings of the full pre-task rest protocol
(4,541 sessions; 1,223 equally weighted participants); $R^2$ uses the
weighted test-target mean. (D) Aggregated-performance prediction from the full pre-task rest protocol.
(E) Exploratory decomposition:
I, instruction-centred tokens with 60-second context; S5 (hatched), only the five
preprocessed instruction seconds enter the encoder; dashed line, full-block readout.
(F) Upcoming-task prediction; $^{\ddagger}$, task excluded from pretraining but rest
included. MOMENT/Moirai are validation-selected. Error bars: marginal 95\%
participant-cluster intervals. Brackets in D and F mark models that differ significantly
from GLIMPSE (in F, on the same task) in paired bootstrap tests (Holm-adjusted $p<0.05$;
Supplementary Section~\ref{sec:supp-significance-tests}); E is not tested.}
\label{fig:rest-predicts-performance}
\end{figure}

So far, we have used gaze to decode or predict information tied to particular
task stages and individual trials. We now ask whether pre-task gaze can reveal
broader differences in cognitive performance---both across a participant's tasks
and sessions and in the task that follows.
We used two minutes of eyes-open fixation, a five-second eye-closing
instruction and two minutes of eyes-closed rest
(Figure~\ref{fig:rest-predicts-performance}A). We predicted both performance
\emph{aggregated across a participant's tasks and sessions} and performance in
\emph{the upcoming task}, without supplying task gaze to the encoder (Methods,
Section~\ref{sec:methods-rest-probes-behaviour-targets}).

\noindent\textbf{Aggregated performance.}\enspace
The target averages standardised task scores across each participant's available
tasks, using within-task medians across recordings and requiring at least two tasks.
A single pre-task recording predicts aggregated performance with
\textbf{\boldmath$r=0.480$} [0.439, 0.519] across 4,541 sessions from 1,223
participants, weighted equally (Figure~\ref{fig:rest-predicts-performance}C).
The age-adjusted performance target remains predictable ($r=0.393$), including
when fitting and scoring within the largest recording site (the main site;
$r=0.383$; Supplementary Figure~\ref{fig:supp-age-adjusted-performance} and
Section~\ref{sec:supp-main-site}). On the original targets, randomly initialised GLIMPSE and classical
features reach $r=0.383$ and $0.379$, both significantly lower
(Figure~\ref{fig:rest-predicts-performance}D). Accuracy-only and response-time-only
scores show similar associations (Supplementary Table~\ref{tab:supp-split-scores}).
These primarily concern participant differences: predictions agree within a visit
(intraclass correlation, ICC, 0.745), and remain associated with performance after excluding the recording's
own task from its label ($r=0.440$ [0.398, 0.480]; 4,129 recordings; Supplementary
Section~\ref{sec:supp-prediction-agreement}).

\par\smallskip\noindent\textbf{Rest-block components.}\enspace
The pre-task protocol includes both sustained rest and the act of closing the
eyes in response to an instruction, raising the question of which parts carry
information about cognitive performance.
In an exploratory follow-up using the previously analysed test set, instruction-centred
representations predict aggregate performance more strongly than eyes-open
fixation ($r=0.463$ versus $0.355$; paired $\Delta r=0.108$
[0.076, 0.141], Holm-adjusted $p=0.0012$; Figure~\ref{fig:rest-predicts-performance}E).
These embeddings retain 60 seconds of surrounding context, but even when the
encoder sees only the five preprocessed instruction seconds, prediction remains
substantial ($r=0.430$). Eyes-closed rest is less informative ($r=0.185$), and
combining eyes-open and instruction representations nearly matches the full
block ($r=0.477$ versus $0.480$; Supplementary
Table~\ref{tab:supp-rest-decomp-scores}).

To assess whether eye closure or tracking validity explains this information, we extracted simple features.
One possible explanation is that the model captures how quickly participants
close their eyes after the instruction.
Eye-closure latency, explicit validity summaries and validity-only embeddings
also carry information; together with eyes-open fixation they reach $r=0.404$.
Even so, the learned eyes-open-plus-instruction readout remains stronger (paired
$\Delta r=0.073$ [0.049, 0.096]; Holm-adjusted $p=0.0014$), with a similar
advantage for age-adjusted performance (Supplementary
Section~\ref{sec:supp-rest-decomposition}). Thus the instruction-related
transition adds predictive information beyond the evaluated closure and validity
controls. It points to behaviour elicited by the protocol, rather than passive
rest alone, but does not identify the underlying mechanism or establish a
confirmatory result.

\par\smallskip\noindent\textbf{Upcoming-task performance.}\enspace
We next turned from a participant's performance across tasks and sessions to their
performance in the task immediately following each pre-task recording. Predictions
were positively associated with performance in all five tasks: Stroop
$r=0.496$, n-back $0.366$, MOT $0.362$, P3b $0.340$ and MMST $0.225$
(Figure~\ref{fig:rest-predicts-performance}F). GLIMPSE exceeds every evaluated
general time-series model for Stroop and n-back, less consistently for MOT and
P3b, and none for MMST (Supplementary Table~\ref{tab:supp-upcoming-task-performance}).
P3b task recordings were excluded from pretraining, but their rest blocks were
included. Removing age from predictions and targets leaves $r=0.221$--$0.373$
(Supplementary Table~\ref{tab:supp-upcoming-task-performance-age-partial}). Held-out
Flanker and dual-oddball readouts are positive without significant advantages over
the general models (Supplementary Section~\ref{sec:supp-heldout-paradigm-transfer}).

To check whether whole-recording preprocessing affected the predictive results,
we evaluated the pretrained GLIMPSE model using preprocessing that excludes task data.
Reprocessing without task data changes age and aggregate-performance correlations
by less than 0.003 on common eligible recordings, but upcoming n-back falls from
0.373 to 0.331 (Holm-adjusted $p=0.045$; Supplementary
Section~\ref{sec:supp-readout-encoder-pupil-controls}). 
The encoder remained frozen while the ridge readouts were refitted.
Together, these findings support
pre-task predictive information.

\subsection{Resting gaze predicts chronological age}
\label{sec:results-rest-predicts-age}
\begin{figure}[tbp]\centering
\includegraphics[width=\linewidth]{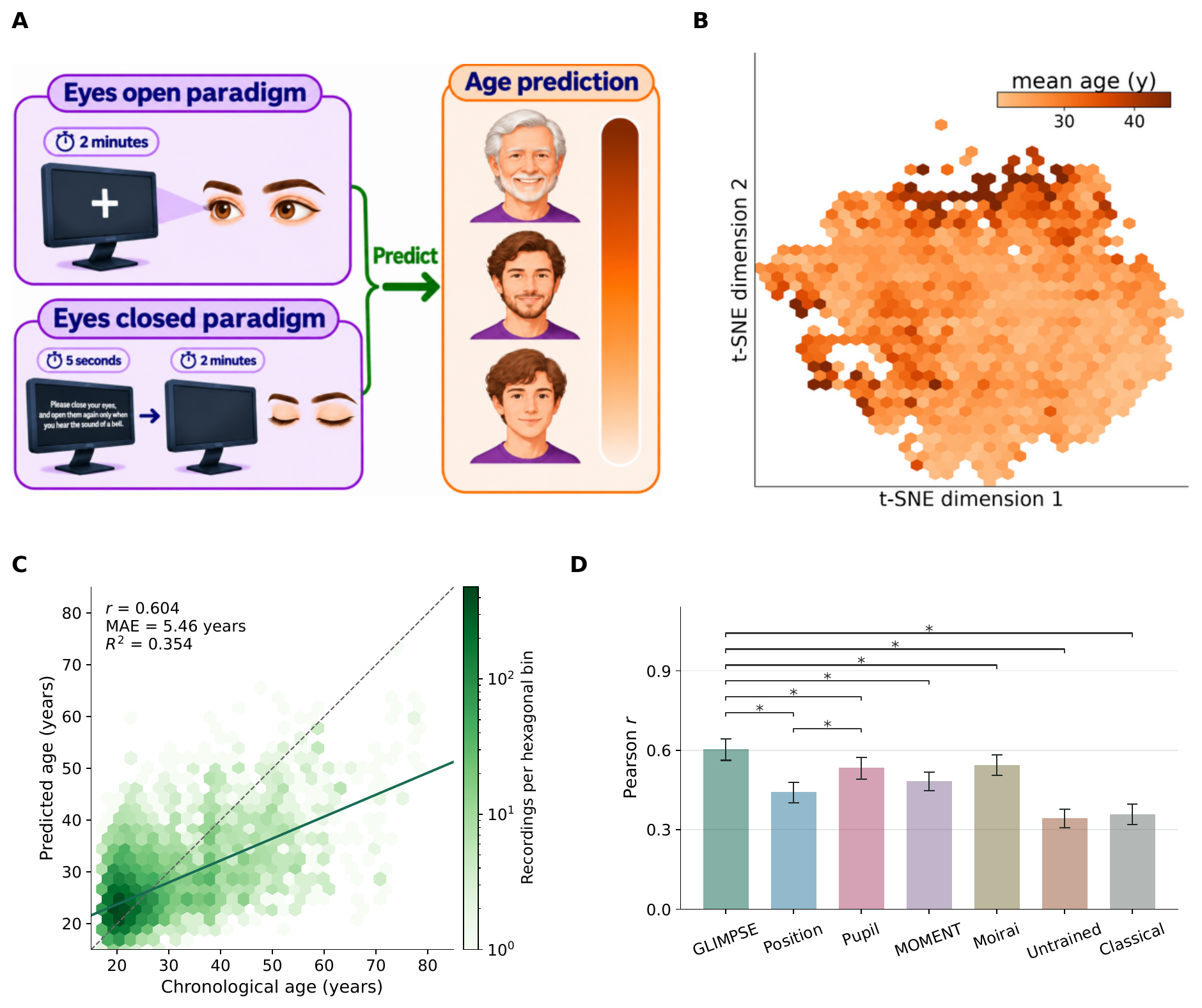}
\caption{\textbf{GLIMPSE captures age-related differences in ocular dynamics.}
(A) Rest-to-age prediction: GLIMPSE encodes pre-task ocular recordings into frozen
embeddings, which a ridge readout uses to predict chronological age.
(B) Descriptive eyes-open t-SNE: participant-weighted mean age ($\geq3$ participants
per bin); colours clipped at the 2nd and 98th percentiles (approximately 20--45 years).
(C) Predicted versus observed age (7,262 recordings; 1,727 participants); solid
line, linear fit; dashed, identity; $R^2$, out-of-sample coefficient of determination.
(D) Ridge-readout comparisons with validation-selected MOMENT/Moirai variants.
Error bars: 95\% participant-bootstrap intervals; brackets: paired bootstrap tests
(Holm-adjusted $p<0.05$; Supplementary Table~\ref{tab:supp-rest-age-models}).}
\label{fig:rest-predicts-age}
\end{figure}

Having found that pre-task gaze predicts cognitive performance, we asked whether
it also captures other differences between participants. Chronological age provides
a complementary test. From the same rest
protocol, GLIMPSE predicts age across 7,262 recordings from 1,727 participants
aged 18--78 with \textbf{Pearson \boldmath$r=0.604$} [0.563, 0.643] and Spearman
$\rho=0.432$ [0.394, 0.467] (Figure~\ref{fig:rest-predicts-age}C); main-site fitting
and scoring gives $r=0.546$. The broad age range drives much of this association:
68\% of recordings are from 18--24-year-olds, and within-band rank correlations
are 0.08--0.26. Mean absolute error is 5.46 years versus 5.90 for a constant
training-median predictor, but the advantage depends on the oldest participants,
whose ages remain underestimated. Below 55, age ranking persists without lower
absolute error (Supplementary Table~\ref{tab:supp-age-bands}). Used without refitting
to classify whether a participant has reached a given age, the prediction reaches AUROC
0.655 [0.628, 0.681] at 20, 0.845 [0.825, 0.864] at 30 and 0.880 [0.849, 0.908] at
50 years, the highest point estimate of all models at 40 of 42 cutoffs from 19 to 60
(Supplementary Figure~\ref{fig:supp-age-cutoff-auroc}).

GLIMPSE exceeds the evaluated time-series models, OBF, an untrained encoder
($r=0.344$) and classical features ($r=0.358$; Figure~\ref{fig:rest-predicts-age}D;
Supplementary Table~\ref{tab:supp-rest-age-models}). For age, eyes-open embeddings reach $r=0.580$ versus $0.560$ for instruction-centred
embeddings, with no Holm-significant difference (Supplementary
Figure~\ref{fig:supp-rest-age-decomposition}).

In our data, raw eyes-open pupil mean and standard deviation correlate with age
($r=-0.45$ and $-0.31$, respectively), consistent with reported age-related pupil
changes~\cite{guillon2016pupil}.
As mentioned before, our within-recording standardisation removes the recording's absolute mean and scale,
although relative differences within rest can remain, making the age-prediction results non-obvious. 
That is especially the case for the pupil-only embeddings, which still predict age better than position-only embeddings ($r=0.535$ versus $0.442$).
Task gaze predicts age even better: on the same recordings, averaging predictions
across task windows exceeds the full-rest readout for Stroop, n-back, MOT and
P100 visual evoked potentials (VEP; $\Delta r=0.08$--$0.21$),
and a single Stroop minute already does ($\Delta r=0.17$; exploratory; Supplementary
Section~\ref{sec:supp-age-by-paradigm}).
Finally, we asked whether the error in the age prediction carries behavioural
information. Participants whose gaze looks older than expected for their age tend
to perform worse: after removing the expected prediction for each age, this
gaze-age gap correlates negatively with aggregated performance ($r=-0.112$
[$-0.173$, $-0.054$]) and most strongly with Stroop performance ($r=-0.159$
[$-0.230$, $-0.087$]); six of 20 screened behavioural scores show significant
associations after false-discovery-rate correction, all negative (Supplementary
Section~\ref{sec:supp-age-gap-associations}). These associations are small,
explaining at most about 3\% of score variance, and do not establish a biological
or clinical meaning of the gap.
The shared representation thus captures several forms of individual information;
we finally examine which signals and objectives support them.

\subsection{Ocular signals and learning objectives support different readouts}
\label{sec:results-input-and-objective-ablations}
Different readouts may draw on different aspects of the ocular signals. We
therefore compared models trained on different inputs and learning objectives.

Position is particularly informative about task stages and aggregated performance,
whereas pupil dynamics contribute more to response decoding and age. Missingness
alone also predicts performance ($r=0.330$); position and pupil variants retain
missing-sample tokens and therefore do not remove that information
(Methods, Section~\ref{sec:methods-ablation-variants}).

Adding latent prediction to reconstruction improves age prediction from $r=0.541$
to $0.604$ (Holm-adjusted $p\leq0.005$). Two further training seeds of each objective
reproduce this gain ($\Delta r=+0.060$ and $+0.060$; mean across the three seeds
$r=0.600$ versus $0.538$, $\Delta r=+0.061$ [0.046, 0.075]; Supplementary
Table~\ref{tab:supp-seed-replicates}).
Aggregated performance is similar under both objectives across the three seeds
(mean $r=0.468$ versus $0.456$). Latent prediction alone gives $r=0.581$ for age and
$0.412$ for aggregated performance.
Student-encoder controls preserve the age advantage (Supplementary
Tables~\ref{tab:supp-rest-age-models}, \ref{tab:supp-rest-aggregated-performance-models}
and~\ref{tab:supp-student-encoder-rest}; Section~\ref{sec:supp-main-site}).
Benefits vary by readout: reconstruction alone preserves post-stimulus
response decoding (AUROC 0.820 versus 0.641 for latent prediction alone),
and the combined objective's only supported gain in stage classification is a
small one for n-back stages (0.935 versus 0.932). Reconstruction alone also performs better on some pre-stimulus
readouts (Supplementary Section~\ref{sec:supp-prestimulus-benchmarks}). For upcoming tasks, no advantage of the combined objective over reconstruction
alone replicates across seeds
(Supplementary Tables~\ref{tab:supp-task-stage-classification},
\ref{tab:supp-nback-response-decoding}, \ref{tab:supp-upcoming-task-performance}
and~\ref{tab:supp-seed-replicates}).
The combined objective therefore improves age prediction; its other differences from
reconstruction alone are small and readout-specific.

Supervised training of the same architecture from random weights nearly matches
stage classification (within 0.006 balanced accuracy), but yields lower age
($r=0.502$), aggregated-performance ($r=0.423$) and n-back response readouts.
Matched rest readouts favour pretraining for age, performance and the age-adjusted
target (Holm-adjusted $p\leq0.004$; Supplementary
Tables~\ref{tab:supp-rest-age-models} and~\ref{tab:supp-rest-aggregated-performance-models}).
The full and reconstruction-only models were both trained for 100 epochs,
while several other variants differed in duration. The full and reconstruction-only rest readouts were
replicated with three training seeds each; all other variants, and all task readouts, rest
on single training runs, and the supervised comparisons are also conditional on the supervised
models' label-dependent training and validation selection (Methods, Sections~\ref{sec:methods-ablation-variants}
and~\ref{sec:methods-supervised-from-scratch}).
\FloatBarrier

\section{Discussion}
\label{sec:discussion}
We set out to explore what ocular dynamics can tell us about the tasks people
perform and the individuals performing them. To this end, we developed GLIMPSE,
learning a shared representation of gaze and pupil dynamics through self-supervised
pretraining on a large cohort. Evaluating the same frozen representation across
a range of readouts allowed us to examine task-related information, ongoing
behaviour and individual differences within a common framework.

Our central results show that a single pre-task ocular recording predicts both
aggregated performance across tasks and performance in the upcoming task. The
association with aggregated performance persists after age adjustment and when
the upcoming task is excluded from the aggregate target.
Although our original preprocessing used whole-recording statistics,
the aggregated-performance and age associations were largely preserved when
preprocessing excluded subsequent task data, supporting the
predictive value of pre-task ocular dynamics.

The in-task analyses distinguish recognising ongoing behaviour from predicting
upcoming responses. Although task stages
are readily distinguished, the classifier's preference for easier or harder
stages does not reliably track behavioural correlates of load. Individual
responses, by contrast, can be decoded within a recording. When predicting
upcoming responses, however, behavioural history is more informative, and
adding gaze yields no statistically supported improvement within sessions. Recognising a task or decoding a response therefore need not imply the ability
to anticipate changes in behaviour. Our strongest predictive findings concern
differences between participants.

The rest protocol offers a clue as to where this predictive information may
arise. In the exploratory decomposition, the brief instruction to close the
eyes was more informative about aggregated performance than either eyes-open
fixation or eyes-closed rest. A similar advantage was not observed for age,
raising the possibility that a prompted transition and passive fixation reveal
different aspects of an individual. The evaluated closure-latency and validity
controls do not fully account for the performance advantage, but they cannot
isolate the contributions of instruction processing, response initiation or
other physiological and technical factors.
The result motivates prospective investigation of simple prompted behaviours,
but does not identify the underlying mechanism.

Whether these pre-task recordings capture lasting characteristics or a
participant's state on the day of testing remains unresolved. Only 9 of the
1,223 test participants with aggregated-performance scores contributed rest
recordings on multiple days. Tasks were rarely repeated, and the aggregate score has moderate
cross-task reliability (split-half 0.69), counting genuine task differences as
error (Methods, Section~\ref{sec:methods-behavioural-performance-scores}).
A longitudinal cohort with repeated tasks and person-centred performance targets
would help distinguish stable differences from within-person fluctuations, while
broader recruitment would address the present cohort's almost entirely young male
composition. Finer sampling than
our 60~Hz recordings could also retain oculomotor information useful in
biometrics~\cite{prasse2020resolution}, though its value for cognitive prediction
remains unknown.

The differences between readouts also suggest that the learning objective should
be considered in relation to the information of interest. Latent prediction
complements reconstruction for age, consistently across training seeds, but not for
aggregated performance, and its benefits do not extend uniformly to trial-level readouts.
How best to preserve information across these timescales remains open. Our model
comparisons cover the smallest public general time-series models and one
released gaze-specific encoder, OBF, without adaptation or pupil input. Each
pretrained variant and supervised target used one training run, and supervised
models had no hyperparameter search. Replicated experiments varying masking,
window length, capacity and data volume could help establish when objectives
that combine temporal scales~\cite{li2025hitjepa} or remove the average
stimulus-evoked response~\cite{lehmann2019oneshot} offer advantages, particularly against
behavioural-history baselines.

Rather than relying solely on gaze during task execution, a brief
pre-task protocol offers a way to study behavioural differences across tasks.
Whether this information is sufficiently stable and generalisable for cognitive
assessment or screening remains to be established prospectively. More broadly,
our findings lay the groundwork for a unified approach to studying human
behaviour through ocular dynamics, linking moment-to-moment responses with
individual differences in cognitive performance.
\FloatBarrier

\section{Methods}\label{sec:methods}

\subsection{Dataset and recording selection}\label{sec:methods-dataset-recording-selection}
Eye movements were recorded at 60\,Hz with a Tobii Pro Spark eye tracker below the screen,
while participants wore an EEG cap; only eye-tracking data are analysed here.
Each session began with eye-tracker calibration. The inventory contains 25,237
recordings from 5,640 participants (5,660 hours). Quality filtering rejects
sampling rates outside 50--70\,Hz, $\leq50\%$ valid gaze outside eyes-closed
periods, mean fixation outside the central 0.3--0.7 screen range, and empty or
malformed files. It excluded 2,139 recordings (8.5\%; sampling rate: 1,072;
validity: 1,042; fixation: 167; 135 met multiple criteria). Another 1,832 arrived
after assessment and 106 passed filtering but lacked split assignments.

The final cohort contains 21,160 recordings from 4,886 participants, split into
11,379/\allowbreak{}2,641/\allowbreak{}7,140 recordings from 2,609/620/1,657 disjoint training/validation/test
participants. The later probe inventory adds 1,474 recordings from 425 participants
assigned to these splits (Supplementary Table~\ref{tab:supp-cohort}). Median age
is 23 years, 2.1\% are recorded as female and 86.6\% were recorded at the main site. Nonpositive
or non-finite self-reported ages are treated as missing.

Eligible pretraining recordings contain eyes-open/closed rest, n-back~\cite{kirchner1958nback},
Stroop~\cite{stroop1935interference}, MOT, MMST~\cite{reinhardt2012mmst} or
P100 VEP~\cite{hillyard1998erp}. Windows span the first through last annotated period,
including gaps (about 12\% of training windows). P3b~\cite{sutton1965evoked,squires1975p3} contributes only preceding
rest because its task is unannotated. Occasional annotated driving periods
(about 0.5\%) and nonstandard Flanker periods (below 0.02\%) also enter
(Section~\ref{sec:methods-common-evaluation}).

\subsection{Preprocessing}\label{sec:methods-preprocessing}
Per-eye signals are cleaned, pupil diameter is standardised over the whole
recording, and samples are resampled to 60\,Hz before eye averaging. Coordinates
are clipped at $\pm5$ screen units; an entirely invalid eye/channel excludes the
recording. Any missing feature invalidates its eye's sample. Three-standard-deviation
thresholds on valid within-eye sample differences and simultaneous inter-eye
differences remove suspect segments with a seven-sample hole radius; one- or
two-sample valid islands are discarded. Whole-recording thresholds are recomputed
until validity stabilises, without changing retained values.

A missing eye is filled from the other using an interpolated inter-eye offset,
leaving both eyes valid or both missing. The resampling grid starts at the first
raw row: valid bracketing samples are linearly interpolated; otherwise the nearest
raw sample is used (median look-ahead 8.5\,ms), preserving gaps. Non-affine input
BatchNorm uses valid samples, with batch statistics during pretraining and fixed
running estimates during export; other normalisations are LayerNorms.
Whole-recording preprocessing can make rest inputs depend on later task samples.
The sensitivity analysis instead uses eyes-open pupil statistics, fixed rejection
thresholds and past-only inter-eye filling, with frozen encoders and refitted
ridges (Supplementary Section~\ref{sec:supp-readout-encoder-pupil-controls}).

\subsection{GLIMPSE architecture and pretraining}\label{sec:methods-architecture-pretraining}
GLIMPSE is a convolutional--transformer encoder that turns a 60-second gaze window
into a sequence of about one-second embeddings. It is pretrained without labels by
masking parts of the window and predicting both the teacher's embeddings of the
hidden parts and the hidden signal and validity samples.

\paragraph{Encoder.}
Each 60-second window comprises 3,600 samples of horizontal position, vertical
position and pupil diameter. Two pointwise convolutions with a GELU activation
between them ($3\rightarrow256\rightarrow128$), equivalent to an MLP applied
independently to each sample, embed the inputs; invalid samples
receive a learned 128-dimensional missing token before LayerNorm (Supplementary
Figure~\ref{fig:supp-sample-tokenizer}). Each of three temporal stages applies
two kernel-3 ReLU convolutions (hidden width 256; output widths 128/256/512),
stride-1 kernel-3 max-pooling and LayerNorm, then a kernel-3 convolution and two
stride-2 kernel-3 convolutions, each with ReLU. There are no convolution biases
or residual connections; padding replicates edges. The resulting lengths are
900/225/57 tokens (about 1.05\,s per final token).

Learned positional embeddings precede a two-layer pre-norm transformer~\cite{xiong2020prenorm}: eight
heads, feed-forward width 1,024, GELU, dropout 0.1 and no final LayerNorm. Its
second layer mixes the preceding attention map through a learned per-head
sigmoid gate. This adapts HiT-JEPA~\cite{li2025hitjepa}, but only the final
convolutional level enters attention and latent prediction; there is no
cross-level prediction. The embedding path has 8.7 million parameters and
returns $57\times512$ raw embeddings.

\paragraph{Masking and prediction.}
Each batch draws a masking ratio from $\{0.3,0.4,0.5,0.6\}$ (17/22/28/34 of
57 tokens). Four independent masks per window are contiguous spans with
probability 0.5, otherwise random token sets. Linear interpolation expands masks
to 3,600 samples (roughly 63 per token). Before tokenisation, a learned
channel-wise mask token replaces all three channels, including originally missing
samples. It is distinct from the missing token and hides signal and validity;
the context encoder retains all 57 positions.

The teacher encodes the unmasked window once per four masks. Its tokenizer,
convolutions and transformer are an EMA of the student, with momentum increasing
from 0.996 to 0.9999 over approximately 20 epochs (325,500 steps). Teacher outputs
at masked positions receive parameter-free LayerNorm. A pre-norm cross-attention
predictor (eight heads; feed-forward width 1,024) attends to student outputs using
learned queries plus positional embeddings, followed by LayerNorm and a
$512\rightarrow512$ projection.

The input decoder linearly upsamples student outputs to 228 tokens, projects to
256 channels with a pointwise convolution, and applies two kernel-3 ReLU
convolutions and LayerNorm. It repeats this block at 128 channels after upsampling
to 3,600 samples; pointwise heads produce three signals and one validity logit.
The objective, averaged over the four masks, is
\begin{equation}\label{eq:objective}
\mathcal{L}=\mathcal{L}_{\mathrm{latent}}+\mathcal{L}_{\mathrm{signal}}
+0.01\mathcal{L}_{\mathrm{valid}}.
\end{equation}
Latent loss is smooth L1 error at masked tokens; signal loss is mean squared
error at valid masked samples; validity loss is binary cross-entropy (BCE) at all
masked samples, weighted by cumulative observed/missing counts (Supplementary
Figure~\ref{fig:supp-reconstruction-losses}).

\paragraph{Optimisation.}
Training uses 100 epochs, 60-second windows at a 3-second stride, and AdamW:
batch 128, weight decay 0.05, cosine warm-up over 2,000 steps from
$3\times10^{-5}$ to $3\times10^{-4}$, then constant learning rate. Other settings
are bfloat16, gradient clipping 1.0, \texttt{torch.compile} and seed 42. For the rest readouts, the full and
reconstruction-only models were also trained with seeds 43 and 44, with the same
settings, training split and 100 epochs (the seed-42 full model used the same split with
fewer training recordings for its first 54 epochs). The full
training model has 20.3 million parameters (11.8 million trainable) and used
91.2 H200 GPU-hours, including 16 hours of periodic probe evaluation.

\subsection{Component variants and evaluation procedures}\label{sec:methods-ablation-variants}
The variants in Table~\ref{tab:methods-ablation-encoder-definitions} were each
pretrained once, stopping when downstream validation results plateaued. Final
epochs were 100 for full/no-validity-BCE/reconstruction-only; 98 for pupils plus
velocity; 69 for pupil; 64 for latent only; 50 for position; 42 for pupils plus
eye distance; and 41 for validity only. Analyses use final checkpoints' EMA
embeddings on unmasked windows, except reconstruction-only, which has no EMA
copy. The full model's student-encoder sensitivity is in Supplementary
Table~\ref{tab:supp-student-encoder-rest}. Single runs and unequal durations limit
causal attribution; full and reconstruction-only durations match, and their rest readouts
have three training seeds each.

Position and pupil variants retain missing tokens. Pupils plus velocity replaces
position with gaze speed. Validity-only has a distinct tokenizer, an extra masked
state, no signal loss and validity-loss weight 1; missingness can reflect blinks,
closure, look-aways or tracking loss.
\begin{table}[!htbp]\centering\small
\begin{tabular}{@{}>{\raggedright\arraybackslash}p{.26\linewidth}>{\raggedright\arraybackslash}p{.32\linewidth}>{\raggedright\arraybackslash}p{.34\linewidth}@{}}\toprule
Variant & Inputs & Objectives\\\midrule
\textbf{Full} & Averaged $x,y$, relative pupil & Latent + reconstruction + validity\\
Position & Averaged $x,y$ & Full objectives\\
Pupil & Averaged relative pupil & Full objectives\\
Pupils + velocity & Pupil, gaze speed & Full objectives\\
Pupils + eye distance & Pupil, eye distance & Full objectives\\
Validity only & Recorded/missing indicator; dedicated tokenizer & Latent + validity reconstruction (BCE weight 1)\\
Reconstruction only & Full input & Reconstruction + validity\\
Latent only (JEPA) & Full input & Latent prediction\\
No validity BCE & Full input & Latent + reconstruction\\
\bottomrule
\end{tabular}
\caption{\textbf{Definitions of the pretrained ablation encoders.} The full-model
validity coefficient is 0.01. Validity-only also changes the tokenizer and target,
so it is not a pure channel removal. Completed epochs of each variant are given in
Section~\ref{sec:methods-ablation-variants}.}\label{tab:methods-ablation-encoder-definitions}
\end{table}

\subsection{Splits and downstream probes}\label{sec:methods-splits-and-probes}
\subsubsection{Common evaluation}\label{sec:methods-common-evaluation}
Unless specified otherwise, readouts use participant-disjoint pretraining splits,
validation selection and held-out scoring. Quality filtering applies except to
Stroop/Flanker response analyses (8--10\% fail it). Flanker~\cite{eriksen1974flanker} requires five-fold
cross-validation because 1,216 of 1,228 recordings belong to test participants.
All dual-oddball~\cite{yuan2008oddball} recordings, including standard Flanker sessions, are absent
from pretraining. Eight nonstandard training Flanker recordings entered at epoch
55 (below 0.02\% of windows), but their rest timing excludes them from scored
Flanker data. Descriptive maps apply training-fitted scaling, 50-component PCA
and t-SNE without refitting on evaluation embeddings.

\subsubsection{General time-series foundation model baselines}\label{sec:methods-tsfm-baselines}
MOMENT-1-small~\cite{goswami2024moment} and Moirai-1.1-R-small~\cite{woo2024moirai}
are evaluated before and after gaze adaptation, with a third Moirai variant below.
These smallest public checkpoints have 35.3 million parameters (MOMENT; 18.9 million
in the embedding path, plus an unused token-embedding table) and 13.8 million
(Moirai). They receive six per-eye channels, with cubic interpolation across gaps
up to 500\,ms~\cite{haag2026tsfmworkload}. Longer gaps remain missing. Left-padding
and eight consecutive 512-sample chunks cover each 60-second window; averaging
observed patch outputs per chunk/channel produces 48 tokens. Probes add learned
token-index embeddings identifying time and channel.

Adaptation uses random 512-sample crops from 10.5-second usable training windows,
for at most 25 epochs, selecting minimum validation loss. MOMENT independently
encodes each channel into 64 eight-sample patches after instance normalisation.
Steps missing in at least half the channels are masked; remaining missing values
take the chunk's channel mean. Reconstruction masks 30\% of patches and updates
only layer normalisations and relative attention biases (13,000 parameters).
Moirai jointly encodes 32-sample patches with time/channel indices, excludes
missing values from scaling, and mean-fills them. Its likelihood objective
forecasts the final 15--50\% of a crop, updating the last two layers (6.5 million
parameters). A third variant restores the pretrained top layer and final
normalisation, whose context outputs lack direct forecasting supervision.
Main figures select each family's variant by the relevant validation metric;
responses use pooled AUROC, with the same choice for within-session and
pre-/post-stimulus comparisons. Tables retain all variants.

\subsubsection{Gaze-specific pretrained baseline}\label{sec:methods-obf-baseline}
OBF~\cite{li2021obf}, the available compatible pretrained gaze encoder, is used
without adaptation or pupils. Input is eye-averaged, screen-centred position at
60\,Hz, converted at 38 pixels/degree. Cubic interpolation bridges gaps up to
500\,ms; longer gaps hold the last valid position. Each 60-second window yields
eight 256-dimensional tokens from the final hidden states of both recurrent
layers in eight 7.5-second segments. Other readout settings match, including
attentive positional embeddings; inputs and adaptation do not.

\subsubsection{Classical gaze-feature baselines}\label{sec:methods-classical-baselines}
Eye-averaged 60-Hz position and recording-standardised pupils yield 32 features
per second: validity; pupil mean/slope; onset count and mean duration/displacement/
speed of blinks, saccades and fixations; saccade amplitude/peak speed; fixation
RMS dispersion; mean/peak valid gaze speed; direction mean/standard deviation,
circular-mean sine/cosine and circular variance; closure count/duration;
horizontal/vertical means/standard deviations; and distance of mean position
from screen centre. Window-wide events are assigned to onset seconds. Detection
uses I-VT at 30$^\circ$/s (minimum one sample), I-DT horizontal-plus-vertical range $\leq1^\circ$ for
$\geq100$\,ms, and missing runs of two samples--500\,ms for blinks, longer for
closures; conversion is 38 pixels/degree (24-inch 1080p screen at about 60\,cm),
without smoothing. Finite position defines validity. Fully invalid seconds have
zero validity and saccade/fixation counts; other undefined values are imputed
as zero after training standardisation. The 60 tokens enter the matched attentive protocol without projection.

The classical n-back decoder instead uses pupil/vertical-position changes from
$[-0.5,0)$\,s and validity, binned at 100\,ms over $[0,3)$\,s (90 features).
Training-standardised, mean-imputed features enter one logistic regression
($C=1$) per level-by-target cell (Supplementary Table~\ref{tab:supp-nback-response-decoding}).

\subsubsection{Supervised training from scratch}\label{sec:methods-supervised-from-scratch}
The same architecture is trained end to end from random weights for each task's
stages, age, aggregated/age-adjusted performance and n-back response prediction and decoding.
Stages use task windows and age/performance use rest windows, with a single-query
attentive head; responses use the conditioned head below. Optimisation follows
pretraining except learning rate: $3\times10^{-4}$ for stages/age and
$3\times10^{-5}$ for performance/responses, where higher rates collapsed;
response-head weight decay is 1.0. Each target has one run, validation early
stopping and one test evaluation.

For rest comparisons, supervised heads are discarded, encoders frozen and the
same three-part ridge fitted as below; age-partial performance uses the
aggregate-performance encoder. These networks have already seen the ridge's
training labels and have no EMA teacher. They select larger penalties
(e.g.\ $10^6$ versus $10^4$--$10^{4.5}$ for performance). Rest comparisons enter
the 14-contrast Holm families; stage/response comparisons are descriptive.

\subsubsection{Task, stage and performance readouts}\label{sec:methods-task-stage-readouts}
A learned-query attentive probe classifies windows by the majority label in their
final second (Supplementary Section~\ref{sec:supp-task-stage-readouts}).
N-back/MMST/MOT include rest stages, so eyes-closed-labelled windows
can retain preceding fixation/instruction. The direct performance readout
(Figure~\ref{fig:task-stage-classification-and-performance}D) predicts performance
from gaze recorded during the scored task itself, not from the preceding rest block
(for the rest-to-performance readout, see Section~\ref{sec:methods-rest-readouts}).
It averages each recording's embeddings within the scored level and fits a ridge
regression with training standardisation and penalties selected by leave-one-out
training error, then scores held-out test recordings (Supplementary
Section~\ref{sec:supp-task-stage-readouts};
Table~\ref{tab:supp-within-task-performance-readout}). Targets are raw n-back
$d'$ and MOT partial credit. Neither task gives performance feedback; MOT includes
selection, while n-back stimuli recur every 3\,s independently of responses.

\paragraph{Stage preference.}\label{sec:methods-stage-preference}
For 2-back and low/medium MOT, preference is log probability of the easier minus
harder neighbour (1/3-back; very-low/medium MOT; low/high MOT), averaged within
blocks then recordings. Its correlation with raw stage performance and the direct
readout use the same held-out recordings and participant-bootstrap intervals;
they are not compared statistically because only the direct readout trains on
performance (Figure~\ref{fig:task-stage-classification-and-performance}D).

\subsubsection{Response readouts}\label{sec:methods-response-readouts}
One 60-second window per trial supplies L2-normalised frozen tokens (57 GLIMPSE,
48 generic). Two learned condition tokens encode n-back level/target status,
Stroop's six word/ink-colour classes, or Flanker congruency. GLIMPSE retains its
encoder positions; generic models add token-index embeddings. The probe has one
pre-norm self-attention block (eight heads, feed-forward ratio 4), learned-query
cross-attention, a residual feed-forward layer, and a head comprising LayerNorm,
$512\rightarrow1{,}024$, GELU, dropout 0.2 and a linear output (one press logit or
three outcome logits). AdamW uses learning rate $3\times10^{-4}$, weight decay 1,
batch 256 and seed 42, for up to 30 epochs; early stopping has patience 8 on
balanced accuracy in a random 10\% hold-out of training trials, not participants.
Validity-only n-back decoding instead stops on within-condition AUROC because
balanced accuracy selected epoch one. Unadapted MOMENT's Stroop/Flanker probes
also stop on within-condition AUROC.
N-back binary cross-entropy weights target-status/response cells equally;
Stroop/Flanker three-class cross-entropy weights condition/outcome cells.

\paragraph{N-back.}\label{sec:methods-nback-response-readouts}
Windows end at onset for prediction or five seconds after onset for decoding.
Probes are fitted on training recordings and scored on 120,940 trials
from 1,441 test recordings. AUROC averages six
level-by-target cells; within-session AUC compares outcomes within recording and
condition. The behavioural-history controls are specified in Supplementary
Section~\ref{sec:supp-prestimulus-response-prediction}.

\paragraph{Stroop and Flanker.}\label{sec:methods-stroop-flanker-response-prediction}
Pre-stimulus windows predict correct/wrong/timed-out outcomes. Recordings violating
the response rule are excluded. Stroop uses its training split and 658 test
recordings; Flanker uses five recording folds. Two held-out recordings sharing a
participant with a training fold are removed from every model/control, leaving
793 recordings/participants; existing fits are not retrained. Pooled scores
average condition-specific one-vs-rest AUROCs, recomputed from unrounded outcomes
within each bootstrap draw. Wrong/correct uses answered trials; timeout/answered
uses all trials. Matched inference
holds fitted probes and folds fixed.

\subsubsection{Behavioural performance scores}\label{sec:methods-behavioural-performance-scores}
Task performance is scored in three steps. First, for each condition of a task
(for example, each n-back level), we compute accuracy and response time on correct
trials, plus false-alarm rate, $d'$, omission rate or MOT partial credit where the
task defines them. Second, each metric is put on a common scale: response times
are log-transformed, metrics where lower is better (times, false alarms, omissions)
are sign-flipped so that higher always means better, and each metric is
standardised by the median and median absolute deviation of a reference cohort.
Third, the standardised metrics are combined into a weighted mean per condition,
and the condition scores are averaged into the recording's task performance. The reference comprises 15,174 recordings from
3,341 participants, excludes gaze-validation/test participants, is not used to
train gaze models, and sets metric
weights, aggregate location/scale and age trend. Ceiling/zero-spread exclusions
are 1-back $d'$; P3b accuracy/$d'$; 1-back, 2-back and P3b false alarms; and
very-low-MOT accuracy/partial credit. P3b hit rate is omitted by design, leaving
response speed alone.

\emph{Aggregated performance} averages participant task medians across available
Stroop, MOT, P3b, n-back and MMST tasks (at least two), then reference-standardises.
\emph{Age-adjusted performance} removes a reference-fitted LOWESS age trend
(span 0.35) before re-standardisation; this differs from age-partial correlation,
which removes quadratic age trends from prediction and target. Test-cohort age
correlations are $-0.37$/$-0.04$, and the targets correlate at 0.93. Reliability
uses participants with all four Stroop/MOT/P3b/n-back scores: Cronbach's $\alpha$
and mean Spearman--Brown-corrected correlations over all two-task splits, with
2,000 participant draws. The aggregate describes this battery; single-visit
recordings do not establish temporal stability or general cognitive ability.

Each recording receives its participant's aggregate label, weighted inversely
by their number of scored recordings; predictions are not averaged across
sessions. \emph{Upcoming-task performance} uses the immediately following task's
score, training-standardised within task. Flanker/dual-oddball scores use fold-specific references
augmented only with other-fold participants and do not enter the aggregate
(Supplementary Section~\ref{sec:supp-heldout-paradigm-transfer}). Accuracy-only
and response-time-only sensitivity scores retain the same reference and gates;
P3b has no eligible accuracy metric (Table~\ref{tab:supp-split-scores}).

\subsubsection{Rest-block readouts}\label{sec:methods-rest-readouts}
\paragraph{Input and readout.}\label{sec:methods-rest-probes-behaviour-targets}
Rest comprises 120\,s eyes-open fixation, a 5\,s instruction to close the eyes
and reopen them at a tone, and 120\,s blank screen ending at that tone.
Nonstandard protocols/timing exclude 178 of 25,227 rest recordings; eight other
inventoried recordings have only 35\,s rest and two have none. Encoders process
60-second windows at a 6-second stride. Eyes-open/closed means use windows wholly
within their periods; instruction means select token centres in the five-second
screen across overlapping windows, retaining 60-second context. Their concatenation
gives 1,536 GLIMPSE features. Training-standardised features are clipped at
$\pm5$; ridge selects one of 27 penalties from $10^{-3}$ to $10^{10}$ by validation
MSE, with no train--validation refit. Performance targets outside $[-3.5,3.5]$
are excluded in every split.

All encoders, frozen supervised networks and targets use this recipe. Classical
inputs average 32 features per part (96 values); random GLIMPSE and OBF are
additional references. OBF/generic tokens are assigned by segment/chunk centre,
so instruction features also retain neighbouring samples. Aggregate targets
weight participants equally; age and upcoming-task scores weight recordings
equally.

\paragraph{Upcoming-task performance.}\label{sec:methods-upcoming-task-performance}
A separate ridge per task uses 876/870 recordings/people for Stroop, 677/672 for
MOT, 920/914 for P3b, 1,103/1,099 for n-back and 239/239 for MMST. Age-partial
correlations remove quadratic age trends from predictions and targets on test
recordings, refitted within each participant draw; the age-only reference fits
a quadratic on training recordings.

\paragraph{Age.}\label{sec:methods-rest-age-prediction}
Age has no target-range exclusion and uses 7,262 recordings from 1,727 participants.
Generic model selection maximises validation correlation. The t-SNE is descriptive,
not a ridge input. Task-window age readouts use a separate attentive probe
(Supplementary Section~\ref{sec:supp-age-by-paradigm}).

\paragraph{Exploratory readouts.}\label{sec:methods-exploratory-transfer}
Rest-component and closure/validity protocols accompany their
results in Supplementary Section~\ref{sec:supp-rest-decomposition}; transfer and
age-residual protocols are in Sections~\ref{sec:supp-heldout-paradigm-transfer}
and~\ref{sec:supp-age-gap-associations}. Instruction-centred tokens retain 60-second
context; the five-second encoder receives only 300 preprocessed samples, but both
retain whole-recording preprocessing. These rest comparisons reuse the test set;
Holm correction covers six decomposition or seven control contrasts per outcome
and metric.

\subsection{Statistics and interpretation}\label{sec:methods-statistics}
Metrics are Pearson $r$, AUROC, balanced accuracy and age MAE. Held-out rest
$R^2=1-\sum_iw_i(y_i-\hat y_i)^2/\sum_iw_i(y_i-\bar y_w)^2$, where $\bar y_w$ is
the weighted test mean; it is distinct from $r^2$. Within-session AUC weights
recording/condition cells by positive--negative trial-pair counts. All 95\%
intervals resample participants, keeping their recordings/windows/trials together;
paired comparisons recompute score differences on shared draws, accounting for
dependence between scores. The intervals and tests condition on fitted encoders/probes and
exclude training variability. Rest readouts use 9,999 draws; classification and
response readouts use 2,000; task-versus-rest age comparisons use 1,000.
Rest seeds are 42 for aggregate weighting, 0 for age
and age-partial draws, and 20261120 for upcoming/transfer outcomes.

\subsubsection{Multiple comparisons}\label{sec:methods-multiple-comparisons}
Model comparisons use Holm correction within each readout/metric's declared
family; the 20 age-residual targets use Benjamini--Hochberg
FDR~\cite{benjamini1995fdr}. Families include non-significant and unplotted models
(Supplementary Table~\ref{tab:supp-statistics-summary}). Tests compare full GLIMPSE against other
models plus specified pupil/position, reconstruction/latent and classical/validity
contrasts, rather than all pairs. Rest families contain 14 comparisons for age
and aggregate/age-adjusted targets (including supervised encoders), and 13 for
upcoming/transfer tasks. The history family contains 14 contrasts: GLIMPSE versus
history, history stacks with versus without GLIMPSE, and n-back decoded history
versus GLIMPSE. Preprocessing has separate families of eight correlation outcomes
per encoder and two age-MAE contrasts.

Paired tests are two-sided, except improvement of history stacks when adding
GLIMPSE: $p=(1+k)/(B+1)$ for $k$ non-improving bootstrap draws out of $B$.
Upcoming-task and age-residual tests use centred distributions. With no tail
reversals, reported upper bounds are $2/(B+1)$, or $1/(B+1)$ for centred/one-sided
tests, with adjusted bounds rounded upwards. Stars denote Holm-adjusted $p<0.05$ or, where stated,
Benjamini--Hochberg-adjusted $q<0.05$ (false discovery rate); bold marks highest point estimates. Marginal interval overlap and
non-significance do not establish equivalence.

\section*{Ethics statement}
Data were collected at the main site and at additional sites in different
countries across Europe and Asia. Hospital cohorts included both patients and
volunteers. All participants provided written informed consent and received
compensation for their participation. Participation was voluntary, and
participants could discontinue sessions at any time without penalty. The consent
process explained the experimental procedures, potential discomfort, the
collection and use of physiological and demographic data for research and AI
development, and privacy protections. Session records were assigned random
identifiers, and direct personal identifiers are not disclosed in this paper.
\section*{Data, code and model availability}
The eye-tracking recordings, behavioural scores and participant metadata are proprietary and
cannot be shared. The code and the trained model weights cannot be released either. The paper
therefore describes the architecture, pretraining, preprocessing, splits, readouts and statistical
procedures in enough detail to reimplement them (Methods and Supplementary Material,
including the statistical procedures in Supplementary Table~\ref{tab:supp-statistics-summary}),
but the reported results cannot be independently reproduced on the same data.
\section*{Author contributions}
Roy Urbach conceived the study, designed the methodology, conducted the experiments,
and wrote the manuscript. Roy Segal developed the data loading and evaluation pipelines.
Tomer Fekete extracted classical features, computed performance labels, and supervised
the project. All authors reviewed, edited, and approved the final manuscript.
\section*{Acknowledgements}
This work was supported by the Israel Innovation Authority (IIA). We also thank the rest
of the brain.space research group for their insights.
\bibliographystyle{unsrtnat}
\bibliography{references}

\clearpage
\newgeometry{margin=0.82in}
\setcounter{page}{1}
\setcounter{equation}{0}
\setlength{\LTcapwidth}{\textwidth}
\renewcommand{\suppfigure}[3]{%
  \begin{figure}[!htbp]\centering
  \includegraphics[width=\linewidth,height=0.29\textheight,keepaspectratio]{#1}
  \caption{#2}\label{#3}\end{figure}}
\addtocontents{toc}{\protect\setcounter{tocdepth}{3}}

\makeatletter
\gdef\@title{\fontsize{16}{20}\selectfont GLIMPSE: Supplementary Material}
\gdef\@author{Roy Urbach, Roy Segal and Tomer Fekete\\brain.space}
\gdef\@date{}
\let\@maketitle\glimpseInnerTitle
\glimpseMakeTitle
\makeatother
\noindent Supplement to \emph{GLIMPSE: Representations of gaze and pupil size for decoding and predicting behaviour and individual differences}. The tables and figures below are numbered continuously; references to the main paper retain its numbering.
\setcounter{tocdepth}{3}
\tableofcontents
\clearpage
\appendix
\renewcommand{\thetable}{S\arabic{table}}
\renewcommand{\thefigure}{S\arabic{figure}}
\renewcommand{\theequation}{S\arabic{equation}}
\renewcommand{\theHequation}{S\arabic{equation}}
\renewcommand{\theHtable}{S\arabic{table}}
\renewcommand{\theHfigure}{S\arabic{figure}}
\setcounter{table}{0}
\setcounter{figure}{0}
\section{Supplementary Material}
\label{sec:supplement}
The tables report model comparisons, controls, extended benchmarks, sensitivity analyses and detailed statistical comparisons. Unless stated otherwise,
brackets are marginal 95\% participant-bootstrap intervals, EO/EC denote eyes
open/closed, and BA balanced accuracy. Bold marks the highest eligible point
estimate; asterisks mark differences from full GLIMPSE at Holm-adjusted $p<0.05$.
An absent asterisk does not establish equivalence. The symbol $^{\S}$ identifies
the MOMENT or Moirai variant selected on validation for that readout and shown
in the main figures (Section~\ref{sec:methods-tsfm-baselines}). Captions specify
exceptions and comparison families; Section~\ref{sec:supp-significance-tests}
summarises the statistical procedures.

\subsection{Cohort composition}
\label{sec:supp-cohort}
\begin{table}[htbp]
\centering\small
\resizebox{\linewidth}{!}{%
\begin{tabular}{@{}lcccc@{}}
\toprule
 & Train & Validation & Test & Total \\
\midrule
Recordings & 11,379 & 2,641 & 7,140 & 21,160 \\
Participants & 2,609 & 620 & 1,657 & 4,886 \\
\quad Probe inventory, rec.\ (part.) & 12,362 (2,900) & 2,865 (684) & 7,407 (1,727) & 22,634 (5,311) \\
Recordings/participant, median (IQR) & 5 (4--5) & 5 (4--5) & 5 (4--5) & 5 (4--5) \\
Recording hours & 2,480 & 572 & 1,698 & 4,750 \\
Duration, min, median (IQR) & 12.5 (10.6--15.2) & 12.4 (10.6--15.1) & 13.3 (11.0--17.0) & 12.7 (10.7--16.0) \\
\addlinespace
Age, y, median (IQR) & 23 (20--31) & 23 (20--32) & 22 (20--28) & 23 (20--30) \\
Age, y, mean $\pm$ SD & 27.9 $\pm$ 11.6 & 27.8 $\pm$ 11.1$^a$ & 26.7 $\pm$ 10.7 & 27.5 $\pm$ 11.2 \\
Age range, y & 18--81 & 18--78$^a$ & 18--78 & 18--81 \\
\quad 18--24 / 25--34 / 35--49 (\%) & 59.1 / 19.8 / 13.5 & 59.0 / 20.5 / 13.1$^a$ & 65.0 / 17.1 / 12.1 & 61.1 / 19.0 / 13.0 \\
\quad 50--64 / $\geq$65 (\%) & 6.0 / 1.6 & 6.5 / 1.0 & 4.4 / 1.3 & 5.5 / 1.4 \\
Female, $n$ (\%) & 48 (1.8) & 10 (1.6) & 43 (2.6) & 101 (2.1) \\
Left- or mixed-handed (\%) & 11.4 & 11.1 & 12.1 & 11.6 \\
Wears glasses (\%) & 18.3 & 19.8 & 18.6 & 18.6 \\
Education: high school / bachelor (\%) & 72.0 / 16.7 & 72.7 / 15.6 & 75.5 / 14.4 & 73.3 / 15.8 \\
\quad graduate / missing (\%) & 7.6 / 3.8 & 7.9 / 3.7 & 6.9 / 3.3 & 7.4 / 3.6 \\
Main site (\%) & 84.5 & 87.1 & 89.6 & 86.6 \\
Recording period & 2025-02--2026-06 & 2025-03--2026-06 & 2025-02--2026-06 & 2025-02--2026-06 \\
\addlinespace
Recordings containing: n-back & 2,299 & 549 & 1,487 & 4,335 \\
\quad Stroop / P100 VEP & 2,112 / 2,153 & 490 / 512 & 1,150 / 875 & 3,752 / 3,540 \\
\quad MOT / MMST & 1,901 / 598 & 416 / 137 & 864 / 306 & 3,181 / 1,041 \\
\quad Flanker (not a pretraining paradigm) & 8 & 4 & 1,216 & 1,228 \\
\quad P3b$^b$ & 2,202 & 497 & 1,173 & 3,872 \\
\quad dual oddball$^b$ & 0 & 0 & 1,322 & 1,322 \\
\bottomrule
\end{tabular}}
\caption{Final quality-filtered pretraining cohort (epochs 55--100), with participant-disjoint
splits. At epoch 55, the manifest grew from 20,626 to 21,160 recordings; no recording
or participant changed split, and no validation or test participant entered training.
All recordings contain the eyes-open/closed baseline. Self-reported demographics
refer to each participant's first recording. The later probe inventory includes
1,474 additional recordings not used in pretraining. Outside the main site,
four sites account for 3.4\%, 2.9\%, 2.5\% and 2.4\% of participants, with
2.2\% across smaller sites. The hospital site contributing 2.5\% is concentrated in test
(5.9\% of test participants).
$^a$Excludes one participant (four recordings) with an erroneous age of 0;
including them, validation age is 27.8 $\pm$ 11.2 years.
$^b$Task periods not used for pretraining.}
\label{tab:supp-cohort}
\end{table}

\FloatBarrier
\subsection{Task structure and direct performance readouts}
\label{sec:supp-task-stage-readouts}
\begin{figure}[!htbp]\centering
\includegraphics[width=\linewidth]{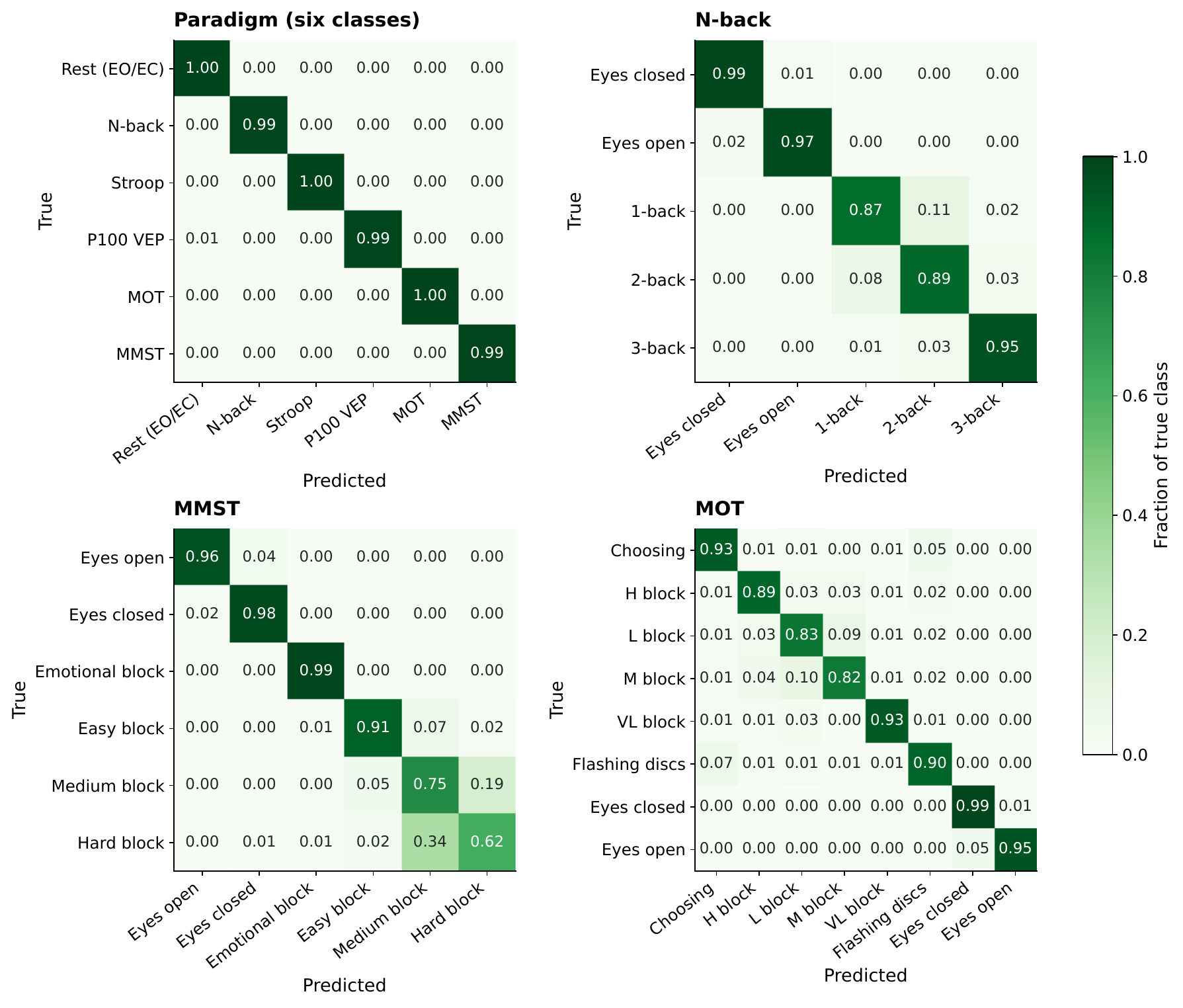}
\caption{Confusion matrices on the test split for six-class paradigm classification
(driving and Flanker logits masked; 1,076,781 windows from 7,405 recordings) and for n-back,
MMST and MOT stages, from the same test windows as the balanced accuracies in
Section~\ref{sec:results-task-stage-classification} and
Table~\ref{tab:supp-task-stage-classification}. The stage matrices include rest labels.}\label{fig:supp-stage-confusion-matrices}
\end{figure}

Task and stage classification test whether the representation captures the
structure of the recording (Table~\ref{tab:supp-task-stage-classification}).
The confusion matrices in Figure~\ref{fig:supp-stage-confusion-matrices} show
which stages are confused. Direct performance readouts ask a different question: whether
the same task recordings contain information about measured behaviour.
The positive n-back and MOT correlations in
Table~\ref{tab:supp-within-task-performance-readout} show that behavioural
information is recoverable even where stage preference is an inadequate proxy
for performance (Section~\ref{sec:results-stage-preference-vs-performance}).

Classification probes use 60-second windows at a three-second stride. A learned
summary token and one pre-norm self-attention block precede learned-query
cross-attention, a residual feed-forward layer and a linear head. GLIMPSE uses
eight attention heads; the feed-forward ratio is 4 and dropout is 0.1. Adam uses
learning rate $3\times10^{-4}$, batch size 2,048 and no weight decay, for at most
30 epochs (seed 42). Cross-entropy weights classes inversely by training
frequency. Early stopping monitors accuracy with patience five on a deterministic
10\% participant hold-out within the training split (split seed 0).

\begingroup\scriptsize\setlength{\tabcolsep}{2pt}
\begin{longtable}{@{}@{\extracolsep{\fill}}>{\raggedright\arraybackslash}p{.11\linewidth}>{\raggedright\arraybackslash}p{.16\linewidth}*{4}{>{\centering\arraybackslash}p{.163\linewidth}}@{}}
\caption{\textbf{Task and stage classification.} Balanced accuracy on held-out test windows, with
marginal 95\% participant-cluster intervals. Frozen encoders and the untrained
GLIMPSE use the same probe. Bold: highest estimate. $^{*}$: differs from full
GLIMPSE at Holm-adjusted $p<0.05$ (32 contrasts for GLIMPSE variants; 28 for other
models, including seven paradigm contrasts; four two-sided classical-feature
contrasts). Paradigm: six-paradigm classification on 7,405 test recordings
(1,076,781 windows), with driving and Flanker logits masked and the entire
driving recording excluded from every comparison.
Supervised GLIMPSE is trained end
to end from random weights on stage labels
(Section~\ref{sec:methods-supervised-from-scratch}), excluded from bold ranking
and Holm families. Its matched-window differences from full GLIMPSE are
$-0.003$ [$-0.004$, $-0.001$] for paradigm, 0.000 [$-0.003$, 0.002] for n-back, +0.002 [$-0.007$, 0.010] for MMST and
$-0.006$ [$-0.009$, $-0.003$] for MOT (uncorrected 95\% intervals). $^{\S}$: validation-selected variant (common conventions, Section~\ref{sec:supplement}).}\label{tab:supp-task-stage-classification}\\
\toprule Model family & Model & Paradigm & N-back & MMST & MOT\\\midrule\endfirsthead
\toprule Model family & Model & Paradigm & N-back & MMST & MOT\\\midrule\endhead
GLIMPSE & Full model & \begin{tabular}[t]{@{}c@{}}\textbf{0.995}\\{[0.993, 0.996]}\end{tabular} & \begin{tabular}[t]{@{}c@{}}\textbf{0.935}\\{[0.931, 0.938]}\end{tabular} & \begin{tabular}[t]{@{}c@{}}0.868\\{[0.859, 0.878]}\end{tabular} & \begin{tabular}[t]{@{}c@{}}0.906\\{[0.900, 0.910]}\end{tabular}\\\addlinespace[3pt]
GLIMPSE & Position & \begin{tabular}[t]{@{}c@{}}0.978$^{*}$\\{[0.975, 0.980]}\end{tabular} & \begin{tabular}[t]{@{}c@{}}0.900$^{*}$\\{[0.896, 0.904]}\end{tabular} & \begin{tabular}[t]{@{}c@{}}0.870\\{[0.860, 0.879]}\end{tabular} & \begin{tabular}[t]{@{}c@{}}0.892$^{*}$\\{[0.886, 0.897]}\end{tabular}\\\addlinespace[3pt]
GLIMPSE & Pupils + velocity & \begin{tabular}[t]{@{}c@{}}0.990$^{*}$\\{[0.988, 0.992]}\end{tabular} & \begin{tabular}[t]{@{}c@{}}0.917$^{*}$\\{[0.912, 0.921]}\end{tabular} & \begin{tabular}[t]{@{}c@{}}0.810$^{*}$\\{[0.799, 0.819]}\end{tabular} & \begin{tabular}[t]{@{}c@{}}0.843$^{*}$\\{[0.837, 0.849]}\end{tabular}\\\addlinespace[3pt]
GLIMPSE & Pupil & \begin{tabular}[t]{@{}c@{}}0.970$^{*}$\\{[0.967, 0.973]}\end{tabular} & \begin{tabular}[t]{@{}c@{}}0.861$^{*}$\\{[0.855, 0.867]}\end{tabular} & \begin{tabular}[t]{@{}c@{}}0.704$^{*}$\\{[0.693, 0.714]}\end{tabular} & \begin{tabular}[t]{@{}c@{}}0.720$^{*}$\\{[0.713, 0.727]}\end{tabular}\\\addlinespace[3pt]
GLIMPSE & Validity only & \begin{tabular}[t]{@{}c@{}}0.648$^{*}$\\{[0.641, 0.655]}\end{tabular} & \begin{tabular}[t]{@{}c@{}}0.710$^{*}$\\{[0.703, 0.716]}\end{tabular} & \begin{tabular}[t]{@{}c@{}}0.443$^{*}$\\{[0.436, 0.451]}\end{tabular} & \begin{tabular}[t]{@{}c@{}}0.480$^{*}$\\{[0.473, 0.487]}\end{tabular}\\\addlinespace[3pt]
GLIMPSE & Pupils + eye distance & \begin{tabular}[t]{@{}c@{}}0.977$^{*}$\\{[0.974, 0.980]}\end{tabular} & \begin{tabular}[t]{@{}c@{}}0.875$^{*}$\\{[0.870, 0.881]}\end{tabular} & \begin{tabular}[t]{@{}c@{}}0.729$^{*}$\\{[0.719, 0.739]}\end{tabular} & \begin{tabular}[t]{@{}c@{}}0.750$^{*}$\\{[0.742, 0.757]}\end{tabular}\\\addlinespace[3pt]
GLIMPSE & No validity BCE & \begin{tabular}[t]{@{}c@{}}\textbf{0.995}\\{[0.993, 0.996]}\end{tabular} & \begin{tabular}[t]{@{}c@{}}0.934\\{[0.930, 0.938]}\end{tabular} & \begin{tabular}[t]{@{}c@{}}0.868\\{[0.859, 0.877]}\end{tabular} & \begin{tabular}[t]{@{}c@{}}0.906\\{[0.901, 0.911]}\end{tabular}\\\addlinespace[3pt]
GLIMPSE & Reconstruction only & \begin{tabular}[t]{@{}c@{}}\textbf{0.995}\\{[0.993, 0.996]}\end{tabular} & \begin{tabular}[t]{@{}c@{}}0.932$^{*}$\\{[0.928, 0.935]}\end{tabular} & \begin{tabular}[t]{@{}c@{}}\textbf{0.875}\\{[0.866, 0.884]}\end{tabular} & \begin{tabular}[t]{@{}c@{}}\textbf{0.907}\\{[0.902, 0.912]}\end{tabular}\\\addlinespace[3pt]
GLIMPSE & Latent only (JEPA) & \begin{tabular}[t]{@{}c@{}}0.993$^{*}$\\{[0.991, 0.995]}\end{tabular} & \begin{tabular}[t]{@{}c@{}}0.865$^{*}$\\{[0.861, 0.870]}\end{tabular} & \begin{tabular}[t]{@{}c@{}}0.858\\{[0.848, 0.867]}\end{tabular} & \begin{tabular}[t]{@{}c@{}}0.885$^{*}$\\{[0.879, 0.891]}\end{tabular}\\\addlinespace[3pt]
GLIMPSE & Random initialisation & \begin{tabular}[t]{@{}c@{}}0.959$^{*}$\\{[0.956, 0.962]}\end{tabular} & \begin{tabular}[t]{@{}c@{}}0.711$^{*}$\\{[0.706, 0.715]}\end{tabular} & \begin{tabular}[t]{@{}c@{}}0.742$^{*}$\\{[0.733, 0.752]}\end{tabular} & \begin{tabular}[t]{@{}c@{}}0.533$^{*}$\\{[0.528, 0.538]}\end{tabular}\\\addlinespace[3pt]
\midrule
MOMENT & Unadapted & \begin{tabular}[t]{@{}c@{}}0.976$^{*\S}$\\{[0.974, 0.978]}\end{tabular} & \begin{tabular}[t]{@{}c@{}}0.825$^{*\S}$\\{[0.820, 0.829]}\end{tabular} & \begin{tabular}[t]{@{}c@{}}0.775$^{*}$\\{[0.764, 0.786]}\end{tabular} & \begin{tabular}[t]{@{}c@{}}0.705$^{*}$\\{[0.700, 0.710]}\end{tabular}\\\addlinespace[3pt]
MOMENT & Adapted & \begin{tabular}[t]{@{}c@{}}0.973$^{*}$\\{[0.971, 0.975]}\end{tabular} & \begin{tabular}[t]{@{}c@{}}0.823$^{*}$\\{[0.818, 0.828]}\end{tabular} & \begin{tabular}[t]{@{}c@{}}0.776$^{*\S}$\\{[0.766, 0.786]}\end{tabular} & \begin{tabular}[t]{@{}c@{}}0.725$^{*\S}$\\{[0.719, 0.731]}\end{tabular}\\\addlinespace[3pt]
\midrule
Moirai & Unadapted & \begin{tabular}[t]{@{}c@{}}0.965$^{*\S}$\\{[0.963, 0.968]}\end{tabular} & \begin{tabular}[t]{@{}c@{}}0.812$^{*}$\\{[0.808, 0.817]}\end{tabular} & \begin{tabular}[t]{@{}c@{}}0.756$^{*}$\\{[0.747, 0.765]}\end{tabular} & \begin{tabular}[t]{@{}c@{}}0.688$^{*\S}$\\{[0.683, 0.693]}\end{tabular}\\\addlinespace[3pt]
Moirai & Adapted & \begin{tabular}[t]{@{}c@{}}0.964$^{*}$\\{[0.961, 0.966]}\end{tabular} & \begin{tabular}[t]{@{}c@{}}0.824$^{*}$\\{[0.820, 0.829]}\end{tabular} & \begin{tabular}[t]{@{}c@{}}0.756$^{*}$\\{[0.747, 0.765]}\end{tabular} & \begin{tabular}[t]{@{}c@{}}0.646$^{*}$\\{[0.641, 0.651]}\end{tabular}\\\addlinespace[3pt]
Moirai & Adapted + pretrained top & \begin{tabular}[t]{@{}c@{}}0.975$^{*}$\\{[0.973, 0.977]}\end{tabular} & \begin{tabular}[t]{@{}c@{}}0.842$^{*\S}$\\{[0.838, 0.846]}\end{tabular} & \begin{tabular}[t]{@{}c@{}}0.784$^{*\S}$\\{[0.775, 0.793]}\end{tabular} & \begin{tabular}[t]{@{}c@{}}0.677$^{*}$\\{[0.671, 0.682]}\end{tabular}\\\addlinespace[3pt]
\midrule
OBF & Unadapted & \begin{tabular}[t]{@{}c@{}}0.946$^{*}$\\{[0.942, 0.949]}\end{tabular} & \begin{tabular}[t]{@{}c@{}}0.810$^{*}$\\{[0.805, 0.814]}\end{tabular} & \begin{tabular}[t]{@{}c@{}}0.774$^{*}$\\{[0.766, 0.782]}\end{tabular} & \begin{tabular}[t]{@{}c@{}}0.687$^{*}$\\{[0.681, 0.693]}\end{tabular}\\\addlinespace[3pt]
\midrule
Classical & 32 features & \begin{tabular}[t]{@{}c@{}}0.974$^{*}$\\{[0.972, 0.976]}\end{tabular} & \begin{tabular}[t]{@{}c@{}}0.734$^{*}$\\{[0.729, 0.739]}\end{tabular} & \begin{tabular}[t]{@{}c@{}}0.724$^{*}$\\{[0.714, 0.734]}\end{tabular} & \begin{tabular}[t]{@{}c@{}}0.524$^{*}$\\{[0.519, 0.528]}\end{tabular}\\\addlinespace[3pt]
\midrule
Supervised & Same architecture, from scratch & \begin{tabular}[t]{@{}c@{}}0.992\\{[0.991, 0.993]}\end{tabular} & \begin{tabular}[t]{@{}c@{}}0.935\\{[0.930, 0.938]}\end{tabular} & \begin{tabular}[t]{@{}c@{}}0.870\\{[0.860, 0.880]}\end{tabular} & \begin{tabular}[t]{@{}c@{}}0.900\\{[0.894, 0.905]}\end{tabular}\\\addlinespace[3pt]
\bottomrule

\end{longtable}\endgroup

\begin{table}[htbp]\centering\small\setlength{\tabcolsep}{3pt}
\begin{tabular*}{\linewidth}{@{\extracolsep{\fill}}lc@{}}
\toprule Target score & Pearson correlation [95\% CI]\\\midrule
1-back $d\prime$ & 0.419 [0.369, 0.466]\\
2-back $d\prime$ & 0.411 [0.369, 0.456]\\
3-back $d\prime$ & 0.456 [0.413, 0.497]\\
MOT very low partial-credit accuracy & 0.673 [0.569, 0.755]\\
MOT low partial-credit accuracy & 0.701 [0.643, 0.753]\\
MOT medium partial-credit accuracy & 0.717 [0.681, 0.752]\\
MOT high partial-credit accuracy & 0.667 [0.623, 0.710]\\
\bottomrule\end{tabular*}
\caption{\textbf{Within-task performance readout.} Each row predicts the named behavioural
score from the mean GLIMPSE embedding of the windows within the scored level of
the same recording, with a ridge readout fitted on training-split
recordings and evaluated on held-out test recordings (1,317 n-back recordings from
1,300 participants; 792 MOT recordings from 782 participants). The 95\%
participant-bootstrap intervals are conditional on the fitted readout.}\label{tab:supp-within-task-performance-readout}
\end{table}

\FloatBarrier
\subsection{Response decoding and off-screen gaze controls}
\label{sec:supp-response-decoding-and-prediction}
\begin{figure}[!htbp]\centering
\includegraphics[width=\linewidth]{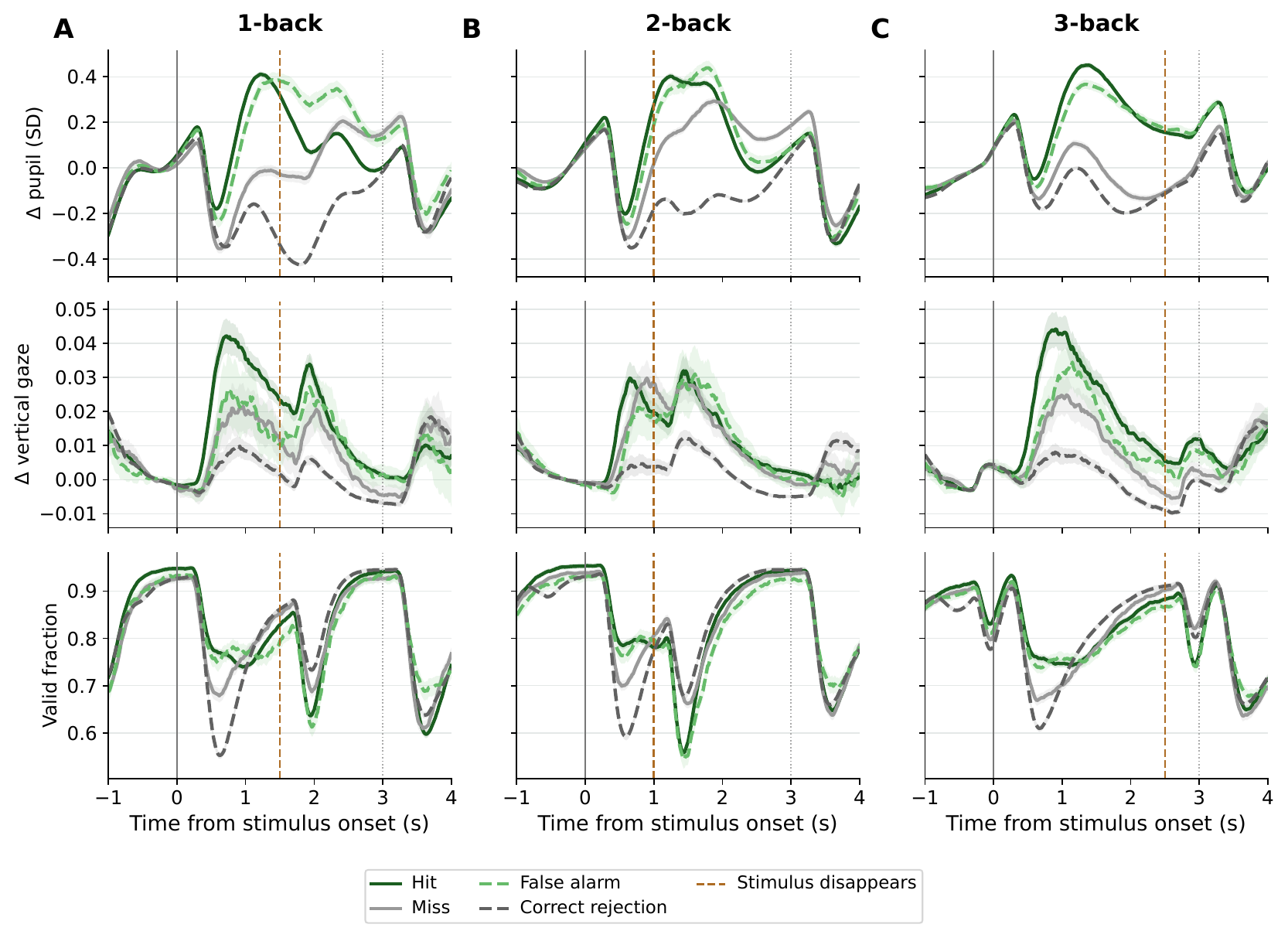}
\caption{\textbf{Stimulus-aligned gaze across all n-back levels.} The full measured
trace panel corresponding to Figure~\ref{fig:nback-response-decoding}B. Columns A--C show
1-, 2-, and
3-back. Orange lines mark stimulus
disappearance at 1.5, 1.0, and 2.5 seconds for 1-, 2-, and 3-back, respectively.
Traces are averaged within then across recordings; shading denotes $\pm$1.96
standard errors of the mean. Figure~\ref{fig:nback-response-decoding}B shows the
2-back subset.}\label{fig:supp-pupil-traces-all-nback-levels}
\end{figure}

These analyses test whether gaze contains a trace of a response after it occurs.
Table~\ref{tab:supp-nback-response-decoding} compares decoding models, and
Figure~\ref{fig:supp-pupil-traces-all-nback-levels} shows the measured traces at
all n-back levels. The off-screen control tests one possible explanation for
this signal: looking down at the keyboard to press the space bar.

\begingroup\footnotesize\setlength{\tabcolsep}{2pt}
\begin{longtable}{@{}@{\extracolsep{\fill}}>{\raggedright\arraybackslash}p{.16\linewidth}>{\raggedright\arraybackslash}p{.26\linewidth}>{\centering\arraybackslash}p{.26\linewidth}>{\centering\arraybackslash}p{.26\linewidth}@{}}
\caption{\textbf{N-back response decoding.} Embedding windows span $[-55,+5]$ seconds
around onset; test includes 120,940 trials from 1,441 recordings per model, excluding pressed
trials with a logged response latency above 5\,s (implausible for a 3\,s trial). Marginal
95\% intervals and two-sided paired tests use 2,000 participant-cluster draws.
The classical decoder fits training-only logistic regressions per level$\times$target
cell to three traces in 100\,ms bins over 0--3\,s, relative to the preceding 0.5\,s.
Extracted separately from the raw recordings with the same latency exclusion, it is
scored on the same 120,940 trials; its comparison with full GLIMPSE forms a separate
two-metric Holm family. Bold: highest estimate. $^{*}$: differs from full GLIMPSE at Holm-adjusted $p<0.05$ within
each metric's full-GLIMPSE contrasts. Supervised GLIMPSE trains the same architecture
and head end to end from random weights, and is excluded from ranking and Holm
families. Its differences from full GLIMPSE are $-0.053$ [$-0.059$, $-0.047$]
pooled and $-0.045$ [$-0.051$, $-0.039$] within sessions (uncorrected 95\% paired
intervals on the same trials). Absence of a corrected difference does not establish
equivalence. $^{\S}$: validation-selected variant (common conventions, Section~\ref{sec:supplement}).}\label{tab:supp-nback-response-decoding}\\
\toprule Model family & Model & Pooled AUROC [95\% CI] & Within session [95\% CI]\\\midrule\endfirsthead
\toprule Model family & Model & Pooled AUROC [95\% CI] & Within session [95\% CI]\\\midrule\endhead
GLIMPSE & Full model & \textbf{0.823} [0.817, 0.829] & 0.803 [0.796, 0.811]\\
GLIMPSE & Position & 0.705$^{*}$ [0.696, 0.714] & 0.680$^{*}$ [0.671, 0.688]\\
GLIMPSE & Pupils + velocity & 0.806$^{*}$ [0.800, 0.812] & 0.785$^{*}$ [0.778, 0.793]\\
GLIMPSE & Pupil & 0.779$^{*}$ [0.772, 0.786] & 0.771$^{*}$ [0.763, 0.779]\\
GLIMPSE & Validity only & 0.650$^{*}$ [0.642, 0.658] & 0.635$^{*}$ [0.627, 0.643]\\
GLIMPSE & Pupils + eye distance & 0.818 [0.812, 0.825] & 0.802 [0.794, 0.810]\\
GLIMPSE & No validity BCE & 0.813$^{*}$ [0.805, 0.819] & 0.794$^{*}$ [0.786, 0.801]\\
GLIMPSE & Reconstruction only & 0.820 [0.813, 0.826] & \textbf{0.804} [0.797, 0.811]\\
GLIMPSE & Latent only (JEPA) & 0.641$^{*}$ [0.631, 0.650] & 0.602$^{*}$ [0.593, 0.610]\\
GLIMPSE & Random initialisation & 0.585$^{*}$ [0.575, 0.595] & 0.538$^{*}$ [0.530, 0.546]\\
\midrule
MOMENT & Unadapted & 0.521$^{*}$ [0.514, 0.529] & 0.518$^{*}$ [0.510, 0.527]\\
MOMENT & Adapted & 0.530$^{*\S}$ [0.522, 0.538] & 0.526$^{*\S}$ [0.519, 0.534]\\
\midrule
Moirai & Unadapted & 0.590$^{*}$ [0.581, 0.600] & 0.569$^{*}$ [0.561, 0.577]\\
Moirai & Adapted & 0.599$^{*}$ [0.591, 0.608] & 0.592$^{*}$ [0.583, 0.600]\\
Moirai & Adapted + pretrained top & 0.645$^{*\S}$ [0.636, 0.654] & 0.632$^{*\S}$ [0.625, 0.640]\\
\midrule
Classical & 3 binned traces (90) & 0.743$^{*}$ [0.736, 0.751] & 0.750$^{*}$ [0.743, 0.759]\\
\midrule
Supervised & Same architecture, from scratch & 0.770 [0.763, 0.777] & 0.758 [0.750, 0.766]\\
\bottomrule

\end{longtable}\endgroup

\FloatBarrier
\FloatBarrier
\subsubsection{Off-screen gaze during n-back presses}\label{sec:supp-offscreen-gaze-control}
Because n-back responses are space-bar presses, GLIMPSE could in principle decode
them from glances at the keyboard. In the first 2 and 3\,s after letter onset, we
flagged gaze more than 0.05 beyond a screen edge (off-screen) or below the screen,
including tracking loss starting near the bottom edge. Logistic models fitted on
training recordings, per level $\times$ target cell, reach across-session AUROC
0.520 with flags alone and 0.552 with sample counts and maximum vertical position
added; their within-session AUCs are 0.518 and 0.554. GLIMPSE reaches 0.823 across
sessions and 0.803 within sessions on the same 120,940 trials (both control
comparisons, Holm $p\leq0.004$). On trials without off-screen samples in the first
two seconds, GLIMPSE reaches 0.825 across sessions and 0.810 within sessions
(111,282 trials); on fully valid, on-screen trials, the corresponding values are
0.818 and 0.806 (21,708 trials). These subset scores are descriptive and concern
different cohorts. Together, the controls argue against keyboard glances as the
main explanation for GLIMPSE's response decoding.

\FloatBarrier
\subsection{Pre-stimulus prediction of the next response}
\label{sec:supp-prestimulus-response-prediction}
\begin{figure}[!htbp]\centering
\includegraphics[width=\linewidth]{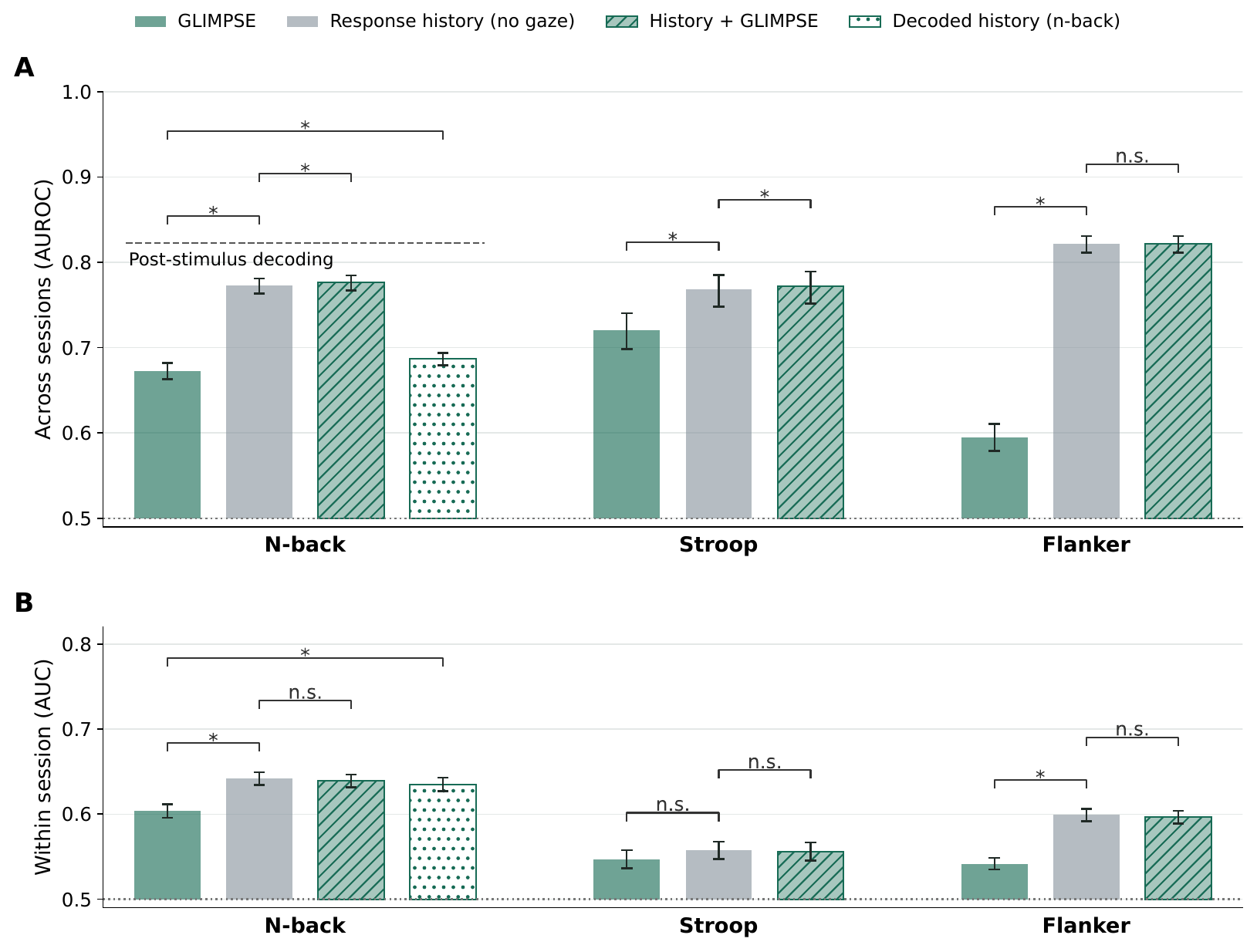}
\caption{\textbf{Pre-stimulus prediction of the next response.} GLIMPSE reads 60 seconds
before onset to predict n-back presses or Stroop/Flanker outcomes (correct, wrong,
timeout). (A) Across sessions: n-back AUROC within level$\times$target cells;
Stroop/Flanker condition-averaged macro AUROC. (B) Within sessions: n-back pair AUC;
Stroop/Flanker macro AUC within session and condition. Response history is a
no-gaze gradient-boosted model using all history features in A and other-cell or
other-condition features in B. History + GLIMPSE (hatched) stacks out-of-sample
predictions. Decoded history (dotted, n-back only) uses earlier trials from the
preceding 60 seconds, excluding the previous trial; decoder windows can extend
115 seconds back. The dashed line marks post-stimulus n-back decoding. Marginal
95\% intervals use 2,000 participant-bootstrap draws. Brackets use paired bootstrap
tests with Holm correction over 14 contrasts: two-sided for GLIMPSE and decoded history;
one-sided for adding GLIMPSE to the same history stack. *: adjusted $p<0.05$;
n.s.: not significant. Procedures are in
Section~\ref{sec:supp-prestimulus-response-prediction}.}
\label{fig:supp-prestimulus-response-prediction}
\end{figure}

We tested whether 60 seconds of pre-stimulus gaze predicts n-back presses and
Stroop/Flanker outcomes (correct, wrong or timeout) beyond behavioural history.
These windows can contain earlier responses, so prediction may reflect
behavioural persistence. We compared GLIMPSE with a gaze-free model using
preceding responses, timing and condition. Across-session scores compare trials
across recordings within condition; within-session scores compare trials within
the same recording and condition (Figure~\ref{fig:supp-prestimulus-response-prediction}).

\paragraph{Does gaze add to response history?}
Response history exceeded GLIMPSE across all three tasks and scoring schemes,
except that the within-session Stroop difference was not significant after Holm
correction ($p=0.23$). Adding GLIMPSE to a matched history stack improved
across-session AUROC by 0.0036 [0.0028, 0.0045] for n-back and 0.0038
[0.0017, 0.0060] for Stroop (Holm-adjusted $p\leq0.007$), with no supported gain
for Flanker or within sessions. All within-session changes were below 0.001 in
magnitude, with intervals spanning zero.

\paragraph{Response history decoded from gaze.}
We supplied earlier n-back responses decoded from gaze to the history model.
Using trials from the preceding 60 seconds, excluding the immediately previous
trial, decoded history reached AUROC 0.687 across sessions and 0.635 within
sessions. These exceeded direct GLIMPSE prediction by 0.014 [0.007, 0.020] and
0.031 [0.023, 0.038], respectively (Holm-adjusted $p\leq0.012$). However, decoder
windows extend earlier than GLIMPSE's prediction window, so this comparison
does not establish that decoded history fully accounts for its predictions.

\paragraph{Evaluation and history models.}
Reported comparisons use the real response order and whole-recording
preprocessing. N-back and Stroop use training/test splits. Flanker uses five
recording folds, excluding two held-out recordings sharing a participant with
a training fold from every model/control (359 trials); the remaining 793
recordings represent distinct participants, and existing probes are not retrained.

History features use only responses made and timeouts elapsed before stimulus
onset. For n-back, 34 features encode level and target status; trial indices,
block order and elapsed recording/block time; time since the last press; trial
and press counts and press/hit/false-alarm rates over the preceding 60 seconds;
press rates over the last one, three and five trials; the previous trial's
response, target status, correctness, response time and same-block indicator;
cumulative press/hit/false-alarm/accuracy rates, target/non-target counts and
response-time mean, standard deviation and latest value; and cumulative
within-block press/accuracy rates and same-level-by-target press rate.
A training-derived trial-index/condition prior is added.

The 35 Stroop/Flanker features encode condition, trial indices, block order,
elapsed recording/block time, preceding-60-second trial count, previous-trial
same-condition/same-block indicators and cumulative total/same-condition counts.
Response features comprise time since the last response; the number of resolved
trials and wrong/timeout rates over 60 seconds; wrong/timeout indicators or rates
over the last one, three and five resolved trials; previous response time;
cumulative wrong/timeout/accuracy rates; response-time mean, standard deviation,
latest value and correct-response mean; and within-block and same-condition
wrong/timeout rates. Cumulative rates use $(k+1)/(n+2)$ smoothing; recent-window
rates are unsmoothed, with undefined values treated as missing. Wrong-response
rates over 60 seconds and cumulative histories use answered trials as their
denominator; last-three/five rates use all resolved trials.

Histogram gradient boosting predicts binary n-back or three-class Stroop/Flanker
outcomes. Learning rate (0.05 or 0.1) and maximum leaf count (15 or 63) are
selected on validation (n-back, Stroop) or a 20\% participant hold-out of training
folds (Flanker).

In a separate diagnostic, we shuffled responses within recording and condition
(three seeds), rebuilt history features and refitted the pipeline. Preserving
outcome totals produced a counting artefact: within-session scores were
0.32--0.44 with all history features, versus 0.49--0.51 using other-condition
history. We therefore use history from other cells/conditions within sessions
and all history features across sessions.

The logistic stack uses history log-odds, the trial-index/condition prior,
optionally GLIMPSE output, and their interactions with condition. It is fitted
on validation (n-back, Stroop) or cross-fitted over five participant folds of
out-of-fold predictions (Flanker), using trials withheld from probe and
history-model fitting. Added-value comparisons use the same stack without GLIMPSE.
For decoded history, validation-calibrated press probabilities generate 200
Bernoulli histories; predictions are averaged from a history model refitted
without response-time features. Earlier trials outside the window are drawn
from their condition's training press rate.

Paired inference uses 2,000 participant-cluster draws. The 14 history contrasts
receive Holm correction; tests are two-sided except the one-sided tests of
adding GLIMPSE to the matched stack. Benchmark correction families are specified
in the table captions and Section~\ref{sec:supp-significance-tests}.

Overall, these analyses are consistent with response-history information in gaze,
without demonstrating additional gaze-specific prediction of within-session changes.

\paragraph{Full model benchmarks.}
\label{sec:supp-prestimulus-benchmarks}
Tables~\ref{tab:supp-nback-response-prediction},
\ref{tab:supp-stroop-response-prediction} and
\ref{tab:supp-flanker-response-prediction} retain all model comparisons, including
non-significant results, with task-specific cohorts and metrics in their captions.

\begingroup\footnotesize\setlength{\tabcolsep}{2pt}
\begin{longtable}{@{}@{\extracolsep{\fill}}>{\raggedright\arraybackslash}p{.16\linewidth}>{\raggedright\arraybackslash}p{.26\linewidth}>{\centering\arraybackslash}p{.26\linewidth}>{\centering\arraybackslash}p{.26\linewidth}@{}}
\caption{\textbf{N-back response prediction.} Windows span $[-60,0]$ seconds around
stimulus onset; test includes 120,940 trials from 1,441 recordings per model.
Marginal 95\% intervals and two-sided paired tests use 2,000 participant-cluster
draws. Bold: highest estimate among the encoder and classical-feature comparisons. $^{*}$: differs from full GLIMPSE at Holm-adjusted
$p<0.05$ within each metric's full-GLIMPSE contrasts; absence of a star does not
establish equivalence. The 32 classical per-second features use the same probe
(Section~\ref{sec:methods-classical-baselines}). Supervised GLIMPSE trains the same
architecture and response head end to end from random weights, and is excluded
from ranking and Holm families. Its differences from full GLIMPSE are $-0.036$
[$-0.046$, $-0.027$] pooled and $-0.019$ [$-0.027$, $-0.010$] within sessions
(uncorrected 95\% paired intervals on the same trials). Response history (no gaze) and history decoded from GLIMPSE (Section~\ref{sec:supp-prestimulus-response-prediction}) are shown for reference: they are not ranked and not in these Holm families; their paired tests against GLIMPSE are in Figure~\ref{fig:supp-prestimulus-response-prediction}, Table~\ref{tab:supp-figure-tests} and the text. $^{\S}$: validation-selected variant (common conventions, Section~\ref{sec:supplement}).}\label{tab:supp-nback-response-prediction}\\
\toprule Model family & Model & Pooled AUROC [95\% CI] & Within session [95\% CI]\\\midrule\endfirsthead
\toprule Model family & Model & Pooled AUROC [95\% CI] & Within session [95\% CI]\\\midrule\endhead
History & Recorded responses & 0.773 [0.763, 0.781] & 0.642 [0.634, 0.649]\\
History & Decoded by GLIMPSE & 0.687 [0.679, 0.694] & 0.635 [0.627, 0.643]\\
\midrule\midrule
GLIMPSE & Full model & 0.673 [0.663, 0.682] & 0.604 [0.595, 0.612]\\
GLIMPSE & Position & 0.648$^{*}$ [0.638, 0.656] & 0.598 [0.590, 0.606]\\
GLIMPSE & Pupils + velocity & 0.667 [0.658, 0.676] & 0.601 [0.593, 0.609]\\
GLIMPSE & Pupil & 0.642$^{*}$ [0.633, 0.651] & 0.592 [0.584, 0.601]\\
GLIMPSE & Validity only & 0.575$^{*}$ [0.566, 0.584] & 0.564$^{*}$ [0.556, 0.573]\\
GLIMPSE & Pupils + eye distance & 0.650$^{*}$ [0.641, 0.659] & 0.600 [0.592, 0.608]\\
GLIMPSE & No validity BCE & 0.672 [0.663, 0.681] & 0.605 [0.597, 0.614]\\
GLIMPSE & Reconstruction only & \textbf{0.681} [0.672, 0.689] & \textbf{0.608} [0.600, 0.616]\\
GLIMPSE & Latent only (JEPA) & 0.635$^{*}$ [0.625, 0.644] & 0.599 [0.590, 0.607]\\
GLIMPSE & Random initialisation & 0.572$^{*}$ [0.561, 0.582] & 0.526$^{*}$ [0.518, 0.535]\\
\midrule
MOMENT & Unadapted & 0.521$^{*}$ [0.512, 0.530] & 0.527$^{*}$ [0.519, 0.535]\\
MOMENT & Adapted & 0.546$^{*\S}$ [0.538, 0.552] & 0.558$^{*\S}$ [0.549, 0.565]\\
\midrule
Moirai & Unadapted & 0.611$^{*}$ [0.602, 0.620] & 0.588$^{*}$ [0.579, 0.595]\\
Moirai & Adapted & 0.611$^{*}$ [0.602, 0.620] & 0.592 [0.584, 0.599]\\
Moirai & Adapted + pretrained top & 0.629$^{*\S}$ [0.620, 0.638] & 0.598$^{\S}$ [0.590, 0.606]\\
\midrule
Classical & 32 features & 0.554$^{*}$ [0.543, 0.564] & 0.541$^{*}$ [0.532, 0.549]\\
\midrule
Supervised & Same architecture, from scratch & 0.637 [0.627, 0.646] & 0.585 [0.577, 0.593]\\
\bottomrule

\end{longtable}\endgroup

\FloatBarrier
\begingroup\footnotesize\setlength{\tabcolsep}{2pt}
\begin{longtable}{@{}@{\extracolsep{\fill}}>{\raggedright\arraybackslash}p{.10\linewidth}>{\raggedright\arraybackslash}p{.20\linewidth}*{3}{>{\centering\arraybackslash}p{.22\linewidth}}@{}}
\caption{\textbf{Stroop pre-stimulus three-outcome prediction.} Attentive readouts of
60-second windows ending at stimulus onset: 78,869 trials from 658 held-out
recordings. Cells give condition-averaged pooled AUROC / pair-weighted AUROC within
session and condition, with marginal 95\% intervals (2,000 paired participant-cluster
draws). Macro averages the three one-vs-rest outcomes; wrong/correct uses answered
trials, timeout/answered all trials. Bold ranks encoders and classical features. $^{*}$: differs from full GLIMPSE at Holm-adjusted
$p<0.05$ (14 two-sided comparisons per metric); absence of
a star does not establish equivalence. The 32 classical per-second features use
the same probe (Section~\ref{sec:methods-classical-baselines}). The response-history model (Section~\ref{sec:supp-prestimulus-response-prediction}; no gaze) is shown for reference: it is not ranked and not in these Holm families; its paired tests against GLIMPSE are in Figure~\ref{fig:supp-prestimulus-response-prediction} and Table~\ref{tab:supp-figure-tests}. $^{\S}$: validation-selected variant (common conventions, Section~\ref{sec:supplement}).}\label{tab:supp-stroop-response-prediction}\\
\toprule \shortstack[l]{Model\\family} & Model & \shortstack[l]{Macro AUROC\\{[95\% CI]}} & \shortstack[l]{Wrong vs. correct\\{[95\% CI]}} & \shortstack[l]{Timeout vs. answered\\{[95\% CI]}}\\\midrule\endfirsthead
\toprule \shortstack[l]{Model\\family} & Model & \shortstack[l]{Macro AUROC\\{[95\% CI]}} & \shortstack[l]{Wrong vs. correct\\{[95\% CI]}} & \shortstack[l]{Timeout vs. answered\\{[95\% CI]}}\\\midrule\endhead
History & Recorded responses & \begin{tabular}[t]{@{}l@{}}0.768 [0.748, 0.785]\\/ 0.557 [0.547, 0.568]\end{tabular} & \begin{tabular}[t]{@{}l@{}}0.810 [0.787, 0.830]\\/ 0.567 [0.552, 0.582]\end{tabular} & \begin{tabular}[t]{@{}l@{}}0.725 [0.692, 0.754]\\/ 0.549 [0.535, 0.563]\end{tabular}\\\addlinespace[3pt]
\midrule\midrule
GLIMPSE & Full & \begin{tabular}[t]{@{}l@{}}0.720 [0.698, 0.740]\\/ 0.547 [0.536, 0.558]\end{tabular} & \begin{tabular}[t]{@{}l@{}}0.744 [0.718, 0.767]\\/ 0.561 [0.547, 0.576]\end{tabular} & \begin{tabular}[t]{@{}l@{}}0.697 [0.663, 0.729]\\/ 0.530 [0.515, 0.546]\end{tabular}\\\addlinespace[3pt]
GLIMPSE & Position & \begin{tabular}[t]{@{}l@{}}\textbf{0.726} [0.704, 0.747]\\/ \textbf{0.550} [0.540, 0.561]\end{tabular} & \begin{tabular}[t]{@{}l@{}}\textbf{0.752} [0.726, 0.775]\\/ 0.567 [0.552, 0.582]\end{tabular} & \begin{tabular}[t]{@{}l@{}}\textbf{0.700} [0.666, 0.733]\\/ 0.535 [0.519, 0.550]\end{tabular}\\\addlinespace[3pt]
GLIMPSE & Pupils + velocity & \begin{tabular}[t]{@{}l@{}}0.701$^{*}$ [0.678, 0.722]\\/ 0.540 [0.529, 0.550]\end{tabular} & \begin{tabular}[t]{@{}l@{}}0.722$^{*}$ [0.694, 0.748]\\/ 0.551 [0.535, 0.567]\end{tabular} & \begin{tabular}[t]{@{}l@{}}0.688$^{*}$ [0.654, 0.720]\\/ 0.530 [0.516, 0.545]\end{tabular}\\\addlinespace[3pt]
GLIMPSE & Pupil & \begin{tabular}[t]{@{}l@{}}0.624$^{*}$ [0.604, 0.643]\\/ 0.528$^{*}$ [0.519, 0.537]\end{tabular} & \begin{tabular}[t]{@{}l@{}}0.636$^{*}$ [0.613, 0.655]\\/ 0.536$^{*}$ [0.521, 0.550]\end{tabular} & \begin{tabular}[t]{@{}l@{}}0.622$^{*}$ [0.590, 0.652]\\/ 0.520 [0.507, 0.534]\end{tabular}\\\addlinespace[3pt]
GLIMPSE & Validity only & \begin{tabular}[t]{@{}l@{}}0.579$^{*}$ [0.559, 0.599]\\/ 0.512$^{*}$ [0.505, 0.519]\end{tabular} & \begin{tabular}[t]{@{}l@{}}0.577$^{*}$ [0.552, 0.602]\\/ 0.512$^{*}$ [0.499, 0.525]\end{tabular} & \begin{tabular}[t]{@{}l@{}}0.595$^{*}$ [0.562, 0.628]\\/ 0.516 [0.506, 0.526]\end{tabular}\\\addlinespace[3pt]
GLIMPSE & Pupils + eye distance & \begin{tabular}[t]{@{}l@{}}0.656$^{*}$ [0.636, 0.675]\\/ 0.537 [0.528, 0.547]\end{tabular} & \begin{tabular}[t]{@{}l@{}}0.667$^{*}$ [0.642, 0.690]\\/ 0.548 [0.534, 0.561]\end{tabular} & \begin{tabular}[t]{@{}l@{}}0.659$^{*}$ [0.628, 0.686]\\/ 0.527 [0.513, 0.542]\end{tabular}\\\addlinespace[3pt]
GLIMPSE & No validity BCE & \begin{tabular}[t]{@{}l@{}}0.720 [0.698, 0.738]\\/ 0.549 [0.538, 0.559]\end{tabular} & \begin{tabular}[t]{@{}l@{}}0.748 [0.723, 0.772]\\/ 0.568 [0.553, 0.583]\end{tabular} & \begin{tabular}[t]{@{}l@{}}0.696 [0.662, 0.727]\\/ 0.533 [0.517, 0.549]\end{tabular}\\\addlinespace[3pt]
GLIMPSE & Reconstruction only & \begin{tabular}[t]{@{}l@{}}0.716 [0.696, 0.734]\\/ 0.547 [0.537, 0.558]\end{tabular} & \begin{tabular}[t]{@{}l@{}}\textbf{0.752} [0.727, 0.776]\\/ \textbf{0.572} [0.556, 0.586]\end{tabular} & \begin{tabular}[t]{@{}l@{}}0.690 [0.656, 0.721]\\/ 0.523 [0.507, 0.539]\end{tabular}\\\addlinespace[3pt]
GLIMPSE & Latent only (JEPA) & \begin{tabular}[t]{@{}l@{}}0.657$^{*}$ [0.633, 0.680]\\/ 0.533 [0.524, 0.542]\end{tabular} & \begin{tabular}[t]{@{}l@{}}0.656$^{*}$ [0.623, 0.687]\\/ 0.523$^{*}$ [0.509, 0.537]\end{tabular} & \begin{tabular}[t]{@{}l@{}}0.664$^{*}$ [0.629, 0.698]\\/ \textbf{0.547} [0.535, 0.559]\end{tabular}\\\addlinespace[3pt]
\midrule
MOMENT & Unadapted & \begin{tabular}[t]{@{}l@{}}0.641$^{*\S}$ [0.619, 0.662]\\/ 0.541 [0.532, 0.550]\end{tabular} & \begin{tabular}[t]{@{}l@{}}0.650$^{*\S}$ [0.623, 0.675]\\/ 0.545 [0.531, 0.558]\end{tabular} & \begin{tabular}[t]{@{}l@{}}0.657$^{*\S}$ [0.620, 0.690]\\/ 0.539 [0.526, 0.553]\end{tabular}\\\addlinespace[3pt]
MOMENT & Adapted & \begin{tabular}[t]{@{}l@{}}0.650$^{*}$ [0.629, 0.670]\\/ 0.544 [0.534, 0.554]\end{tabular} & \begin{tabular}[t]{@{}l@{}}0.660$^{*}$ [0.638, 0.680]\\/ 0.543 [0.529, 0.556]\end{tabular} & \begin{tabular}[t]{@{}l@{}}0.656$^{*}$ [0.619, 0.689]\\/ 0.544 [0.530, 0.558]\end{tabular}\\\addlinespace[3pt]
\midrule
Moirai & Unadapted & \begin{tabular}[t]{@{}l@{}}0.613$^{*}$ [0.590, 0.635]\\/ 0.522$^{*}$ [0.513, 0.530]\end{tabular} & \begin{tabular}[t]{@{}l@{}}0.613$^{*}$ [0.586, 0.639]\\/ 0.517$^{*}$ [0.503, 0.530]\end{tabular} & \begin{tabular}[t]{@{}l@{}}0.636$^{*}$ [0.597, 0.672]\\/ 0.527 [0.515, 0.540]\end{tabular}\\\addlinespace[3pt]
Moirai & Adapted & \begin{tabular}[t]{@{}l@{}}0.629$^{*}$ [0.608, 0.649]\\/ 0.535 [0.527, 0.542]\end{tabular} & \begin{tabular}[t]{@{}l@{}}0.640$^{*}$ [0.616, 0.662]\\/ 0.543 [0.530, 0.556]\end{tabular} & \begin{tabular}[t]{@{}l@{}}0.628$^{*}$ [0.593, 0.662]\\/ 0.527 [0.515, 0.541]\end{tabular}\\\addlinespace[3pt]
Moirai & Adapted + pretrained top & \begin{tabular}[t]{@{}l@{}}0.652$^{*\S}$ [0.631, 0.672]\\/ 0.535 [0.527, 0.544]\end{tabular} & \begin{tabular}[t]{@{}l@{}}0.668$^{*\S}$ [0.644, 0.690]\\/ 0.549 [0.536, 0.562]\end{tabular} & \begin{tabular}[t]{@{}l@{}}0.640$^{*\S}$ [0.605, 0.675]\\/ 0.518 [0.506, 0.531]\end{tabular}\\\addlinespace[3pt]
\midrule
Classical & 32 features & \begin{tabular}[t]{@{}l@{}}0.598$^{*}$ [0.576, 0.620]\\/ 0.527$^{*}$ [0.518, 0.535]\end{tabular} & \begin{tabular}[t]{@{}l@{}}0.602$^{*}$ [0.573, 0.629]\\/ 0.527$^{*}$ [0.514, 0.541]\end{tabular} & \begin{tabular}[t]{@{}l@{}}0.623$^{*}$ [0.586, 0.658]\\/ 0.534 [0.521, 0.548]\end{tabular}\\\addlinespace[3pt]
\bottomrule

\end{longtable}\endgroup

\FloatBarrier
\begingroup\footnotesize\setlength{\tabcolsep}{2pt}
\begin{longtable}{@{}@{\extracolsep{\fill}}>{\raggedright\arraybackslash}p{.10\linewidth}>{\raggedright\arraybackslash}p{.20\linewidth}*{3}{>{\centering\arraybackslash}p{.22\linewidth}}@{}}
\caption{\textbf{Flanker pre-stimulus three-outcome prediction.} The metrics, intervals,
ranking and testing conventions of Table~\ref{tab:supp-stroop-response-prediction},
on 142,577 trials from 793 out-of-fold recordings, each from a distinct participant;
two overlapping recordings are excluded. An attentive probe reads the preceding
60 seconds, with 32 per-second classical features evaluated by the same probe.
Cells give pooled / within-session-and-condition AUROC; marginal 95\% intervals
use 2,000 paired participant-cluster draws. $^{*}$: differs from full GLIMPSE at
Holm-adjusted $p<0.05$ (14 two-sided comparisons per metric); absence of a star does not establish equivalence. The response-history model (Section~\ref{sec:supp-prestimulus-response-prediction}; no gaze) is shown for reference: it is not ranked and not in these Holm families; its paired tests against GLIMPSE are in Figure~\ref{fig:supp-prestimulus-response-prediction} and Table~\ref{tab:supp-figure-tests}. $^{\S}$: validation-selected variant (common conventions, Section~\ref{sec:supplement}).}\label{tab:supp-flanker-response-prediction}\\
\toprule \shortstack[l]{Model\\family} & Model & \shortstack[l]{Macro AUROC\\{[95\% CI]}} & \shortstack[l]{Wrong vs. correct\\{[95\% CI]}} & \shortstack[l]{Timeout vs. answered\\{[95\% CI]}}\\\midrule\endfirsthead
\toprule \shortstack[l]{Model\\family} & Model & \shortstack[l]{Macro AUROC\\{[95\% CI]}} & \shortstack[l]{Wrong vs. correct\\{[95\% CI]}} & \shortstack[l]{Timeout vs. answered\\{[95\% CI]}}\\\midrule\endhead
History & Recorded responses & \begin{tabular}[t]{@{}l@{}}0.822 [0.811, 0.831]\\/ 0.599 [0.592, 0.606]\end{tabular} & \begin{tabular}[t]{@{}l@{}}0.793 [0.779, 0.805]\\/ 0.580 [0.573, 0.587]\end{tabular} & \begin{tabular}[t]{@{}l@{}}0.877 [0.863, 0.889]\\/ 0.634 [0.620, 0.648]\end{tabular}\\\addlinespace[3pt]
\midrule\midrule
GLIMPSE & Full & \begin{tabular}[t]{@{}l@{}}0.595 [0.579, 0.611]\\/ 0.541 [0.535, 0.549]\end{tabular} & \begin{tabular}[t]{@{}l@{}}0.563 [0.541, 0.587]\\/ 0.521 [0.514, 0.528]\end{tabular} & \begin{tabular}[t]{@{}l@{}}0.651 [0.626, 0.677]\\/ 0.576 [0.563, 0.590]\end{tabular}\\\addlinespace[3pt]
GLIMPSE & Position & \begin{tabular}[t]{@{}l@{}}0.597 [0.583, 0.612]\\/ 0.544 [0.538, 0.551]\end{tabular} & \begin{tabular}[t]{@{}l@{}}0.579 [0.555, 0.602]\\/ 0.521 [0.514, 0.528]\end{tabular} & \begin{tabular}[t]{@{}l@{}}0.643 [0.619, 0.666]\\/ 0.579 [0.567, 0.592]\end{tabular}\\\addlinespace[3pt]
GLIMPSE & Pupils + velocity & \begin{tabular}[t]{@{}l@{}}0.592 [0.578, 0.606]\\/ 0.544 [0.538, 0.551]\end{tabular} & \begin{tabular}[t]{@{}l@{}}0.581 [0.561, 0.601]\\/ 0.520 [0.513, 0.527]\end{tabular} & \begin{tabular}[t]{@{}l@{}}0.622 [0.599, 0.645]\\/ 0.579 [0.567, 0.592]\end{tabular}\\\addlinespace[3pt]
GLIMPSE & Pupil & \begin{tabular}[t]{@{}l@{}}0.571 [0.559, 0.584]\\/ 0.539 [0.534, 0.546]\end{tabular} & \begin{tabular}[t]{@{}l@{}}0.554 [0.537, 0.570]\\/ 0.515 [0.508, 0.522]\end{tabular} & \begin{tabular}[t]{@{}l@{}}0.612 [0.591, 0.634]\\/ 0.576 [0.564, 0.588]\end{tabular}\\\addlinespace[3pt]
GLIMPSE & Validity only & \begin{tabular}[t]{@{}l@{}}0.574 [0.563, 0.585]\\/ 0.536 [0.531, 0.542]\end{tabular} & \begin{tabular}[t]{@{}l@{}}0.539 [0.526, 0.553]\\/ 0.520 [0.514, 0.526]\end{tabular} & \begin{tabular}[t]{@{}l@{}}0.629 [0.610, 0.648]\\/ 0.565 [0.555, 0.576]\end{tabular}\\\addlinespace[3pt]
GLIMPSE & Pupils + eye distance & \begin{tabular}[t]{@{}l@{}}0.590 [0.578, 0.604]\\/ 0.548 [0.542, 0.555]\end{tabular} & \begin{tabular}[t]{@{}l@{}}0.553 [0.534, 0.571]\\/ \textbf{0.527} [0.521, 0.533]\end{tabular} & \begin{tabular}[t]{@{}l@{}}0.651 [0.628, 0.672]\\/ \textbf{0.587} [0.574, 0.600]\end{tabular}\\\addlinespace[3pt]
GLIMPSE & No validity BCE & \begin{tabular}[t]{@{}l@{}}0.604 [0.589, 0.619]\\/ \textbf{0.551}$^{*}$ [0.545, 0.557]\end{tabular} & \begin{tabular}[t]{@{}l@{}}0.572 [0.551, 0.593]\\/ \textbf{0.527} [0.519, 0.533]\end{tabular} & \begin{tabular}[t]{@{}l@{}}0.663 [0.640, 0.686]\\/ 0.586 [0.573, 0.599]\end{tabular}\\\addlinespace[3pt]
GLIMPSE & Reconstruction only & \begin{tabular}[t]{@{}l@{}}\textbf{0.637}$^{*}$ [0.621, 0.651]\\/ 0.548 [0.541, 0.555]\end{tabular} & \begin{tabular}[t]{@{}l@{}}\textbf{0.611}$^{*}$ [0.588, 0.633]\\/ 0.526 [0.519, 0.532]\end{tabular} & \begin{tabular}[t]{@{}l@{}}\textbf{0.695}$^{*}$ [0.672, 0.718]\\/ 0.586 [0.572, 0.599]\end{tabular}\\\addlinespace[3pt]
GLIMPSE & Latent only (JEPA) & \begin{tabular}[t]{@{}l@{}}0.578 [0.562, 0.594]\\/ 0.543 [0.537, 0.549]\end{tabular} & \begin{tabular}[t]{@{}l@{}}0.556 [0.535, 0.576]\\/ 0.519 [0.513, 0.526]\end{tabular} & \begin{tabular}[t]{@{}l@{}}0.619 [0.592, 0.646]\\/ 0.580 [0.567, 0.593]\end{tabular}\\\addlinespace[3pt]
\midrule
MOMENT & Unadapted & \begin{tabular}[t]{@{}l@{}}0.578 [0.562, 0.596]\\/ 0.537 [0.531, 0.544]\end{tabular} & \begin{tabular}[t]{@{}l@{}}0.579 [0.556, 0.601]\\/ 0.520 [0.513, 0.527]\end{tabular} & \begin{tabular}[t]{@{}l@{}}0.625 [0.597, 0.653]\\/ 0.572 [0.558, 0.586]\end{tabular}\\\addlinespace[3pt]
MOMENT & Adapted & \begin{tabular}[t]{@{}l@{}}0.556$^{*\S}$ [0.540, 0.572]\\/ 0.535 [0.529, 0.542]\end{tabular} & \begin{tabular}[t]{@{}l@{}}0.561$^{\S}$ [0.539, 0.583]\\/ 0.520 [0.514, 0.526]\end{tabular} & \begin{tabular}[t]{@{}l@{}}0.600$^{*\S}$ [0.574, 0.626]\\/ 0.574 [0.560, 0.589]\end{tabular}\\\addlinespace[3pt]
\midrule
Moirai & Unadapted & \begin{tabular}[t]{@{}l@{}}0.571 [0.555, 0.587]\\/ 0.537 [0.530, 0.544]\end{tabular} & \begin{tabular}[t]{@{}l@{}}0.561 [0.538, 0.582]\\/ 0.517 [0.511, 0.524]\end{tabular} & \begin{tabular}[t]{@{}l@{}}0.616 [0.587, 0.643]\\/ 0.567 [0.553, 0.581]\end{tabular}\\\addlinespace[3pt]
Moirai & Adapted & \begin{tabular}[t]{@{}l@{}}0.575$^{\S}$ [0.558, 0.593]\\/ 0.536 [0.529, 0.543]\end{tabular} & \begin{tabular}[t]{@{}l@{}}0.578$^{\S}$ [0.558, 0.597]\\/ 0.520 [0.514, 0.527]\end{tabular} & \begin{tabular}[t]{@{}l@{}}0.592$^{*\S}$ [0.561, 0.622]\\/ 0.561 [0.547, 0.575]\end{tabular}\\\addlinespace[3pt]
Moirai & Adapted + pretrained top & \begin{tabular}[t]{@{}l@{}}0.590 [0.576, 0.604]\\/ 0.547 [0.541, 0.554]\end{tabular} & \begin{tabular}[t]{@{}l@{}}0.577 [0.553, 0.599]\\/ 0.525 [0.518, 0.533]\end{tabular} & \begin{tabular}[t]{@{}l@{}}0.630 [0.609, 0.651]\\/ 0.582 [0.570, 0.594]\end{tabular}\\\addlinespace[3pt]
\midrule
Classical & 32 features & \begin{tabular}[t]{@{}l@{}}0.587 [0.573, 0.602]\\/ 0.538 [0.532, 0.544]\end{tabular} & \begin{tabular}[t]{@{}l@{}}0.565 [0.543, 0.587]\\/ 0.517 [0.510, 0.524]\end{tabular} & \begin{tabular}[t]{@{}l@{}}0.646 [0.623, 0.669]\\/ 0.572 [0.559, 0.585]\end{tabular}\\\addlinespace[3pt]
\bottomrule

\end{longtable}\endgroup

\FloatBarrier
\subsection{Behaviour and age predicted from resting gaze}
\label{sec:supp-rest-predicts-behaviour-and-age}
\begin{figure}[!htbp]\centering
\includegraphics[width=\linewidth]{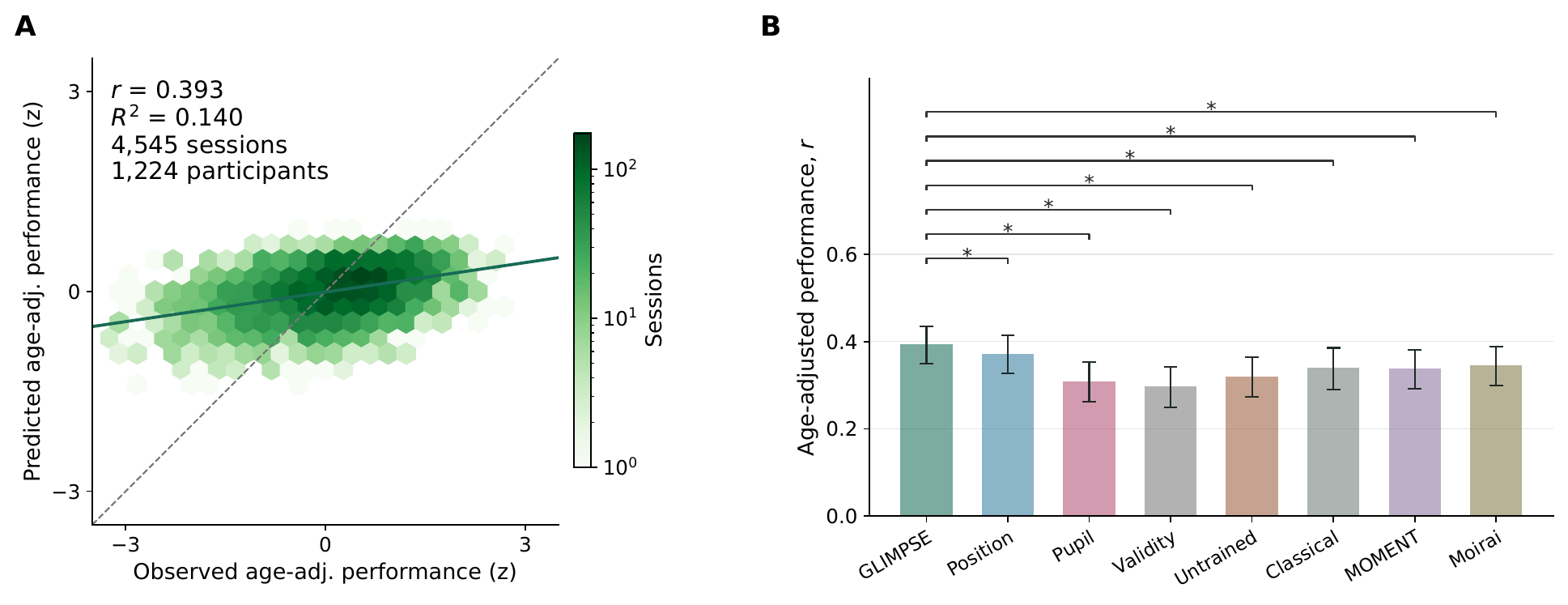}
\caption{\textbf{Age-adjusted aggregated-performance prediction.} The target removes the
expected age trend from aggregated performance; this differs from partial
correlation of predictions. GLIMPSE reaches $r=0.393$ [0.349, 0.435]
(age-partial $r=0.397$), with equal participant weights across 4,545 sessions
from 1,224 participants. (A) Observed versus predicted scores, one point per
session; $R^2$ is out-of-sample. (B) Model and input comparisons. Validity-only
changes the tokenizer and reconstruction target; untrained uses random weights;
classical averages 32 per-second features within each rest part. Marginal 95\%
intervals resample participants; brackets: paired bootstrap tests against GLIMPSE
(Holm-adjusted $p<0.05$).}
\label{fig:supp-age-adjusted-performance}
\end{figure}

Figure~\ref{fig:supp-age-adjusted-performance} and
Table~\ref{tab:supp-rest-aggregated-performance-models} provide the age-adjusted
results and full model comparisons. The analyses below examine where predictive
information lies within rest and how the results depend on task, preprocessing
and recording characteristics.

\begingroup\footnotesize\setlength{\tabcolsep}{2pt}
\begin{longtable}{@{}@{\extracolsep{\fill}}>{\raggedright\arraybackslash}p{.12\linewidth}>{\raggedright\arraybackslash}p{.24\linewidth}>{\centering\arraybackslash}p{.30\linewidth}>{\centering\arraybackslash}p{.30\linewidth}@{}}
\caption{\textbf{Aggregated performance from a single rest session.} Three-part ridge
readouts (Section~\ref{sec:methods-rest-probes-behaviour-targets}) predict targets
aggregated across each participant's tasks and sessions
(Section~\ref{sec:methods-behavioural-performance-scores}). Session weights $1/n_p$
give participants equal weight. Age-partial $r$ removes a weighted quadratic age
trend from prediction and target, refitted in each draw; it differs from the
age-adjusted target. For full GLIMPSE these values are 0.382 (unadjusted target),
0.397 (age-adjusted target) and Pearson $r=0.393$ for the age-adjusted target.
The reconstruction-only differences do not replicate across training seeds
(Section~\ref{sec:supp-seed-replicates}).
Bold: highest estimate. $^{*}$: differs from full GLIMPSE at Holm-adjusted $p<0.05$
(two-sided tests; 14 comparisons per target and column, including supervised).
Marginal 95\% intervals and paired tests use 9,999 participant-cluster draws.
The supervised encoder, trained from scratch on each label, is frozen and evaluated
with the identical ridge, validation selection and scoring protocol; its window
predictions are not averaged. Supervised minus GLIMPSE differences are
$-0.057$ [$-0.079$, $-0.035$] (Holm $p=0.003$) in $r$ and
$-0.037$ [$-0.061$, $-0.014$] ($p=0.005$) in age-partial $r$ for aggregated
performance; for the age-adjusted target they are $-0.037$ [$-0.059$, $-0.015$]
($p=0.003$) and $-0.040$ [$-0.063$, $-0.017$] ($p=0.003$). Difference intervals
are uncorrected. Upcoming-task performance is a separate outcome
(Table~\ref{tab:supp-upcoming-task-performance}). $^{\S}$: validation-selected variant (common conventions, Section~\ref{sec:supplement}).}\label{tab:supp-rest-aggregated-performance-models}\\
\toprule Model family & Model & Pearson $r$ [95\% CI] & Age-partial $r$ [95\% CI]\\\midrule\endfirsthead
\toprule Model family & Model & Pearson $r$ [95\% CI] & Age-partial $r$ [95\% CI]\\\midrule\endhead
\multicolumn{4}{l}{\textbf{Aggregated performance} (4,541 sessions from 1,223 participants)}\\
GLIMPSE & Full & \textbf{0.480} [0.439, 0.519] & \textbf{0.382} [0.338, 0.423]\\
GLIMPSE & Position & 0.437$^{*}$ [0.394, 0.477] & 0.357$^{*}$ [0.313, 0.399]\\
GLIMPSE & Pupil & 0.374$^{*}$ [0.329, 0.417] & 0.276$^{*}$ [0.230, 0.322]\\
GLIMPSE & Latent only (JEPA) & 0.412$^{*}$ [0.367, 0.455] & 0.297$^{*}$ [0.249, 0.342]\\
GLIMPSE & Reconstruction only & 0.450$^{*}$ [0.407, 0.490] & 0.351$^{*}$ [0.305, 0.393]\\
GLIMPSE & Validity only & 0.330$^{*}$ [0.284, 0.376] & 0.282$^{*}$ [0.234, 0.328]\\
GLIMPSE & Random initialisation & 0.383$^{*}$ [0.336, 0.427] & 0.320$^{*}$ [0.272, 0.366]\\
\midrule
MOMENT & Unadapted & 0.411$^{*\S}$ [0.368, 0.451] & 0.336$^{*\S}$ [0.292, 0.378]\\
MOMENT & Adapted & 0.411$^{*}$ [0.369, 0.450] & 0.341$^{*}$ [0.297, 0.382]\\
\midrule
Moirai & Unadapted & 0.422$^{*}$ [0.380, 0.463] & 0.335$^{*}$ [0.290, 0.378]\\
Moirai & Adapted & 0.423$^{*}$ [0.379, 0.464] & 0.334$^{*}$ [0.289, 0.377]\\
Moirai & Adapted + pretrained top & 0.429$^{*\S}$ [0.385, 0.469] & 0.341$^{*\S}$ [0.296, 0.384]\\
\midrule
OBF & Unadapted & 0.368$^{*}$ [0.326, 0.407] & 0.303$^{*}$ [0.258, 0.346]\\
\midrule
Classical & 32 features & 0.379$^{*}$ [0.332, 0.423] & 0.314$^{*}$ [0.264, 0.360]\\
\midrule
Supervised & Same architecture trained on this label, then frozen & 0.423$^{*}$ [0.381, 0.464] & 0.345$^{*}$ [0.300, 0.388]\\
\midrule
\multicolumn{4}{l}{\textbf{Aggregated performance, age-adjusted} (4,545 sessions from 1,224 participants)}\\
GLIMPSE & Full & \textbf{0.393} [0.349, 0.435] & \textbf{0.397} [0.354, 0.438]\\
GLIMPSE & Position & 0.371$^{*}$ [0.327, 0.414] & 0.374$^{*}$ [0.330, 0.416]\\
GLIMPSE & Pupil & 0.309$^{*}$ [0.262, 0.353] & 0.307$^{*}$ [0.260, 0.351]\\
GLIMPSE & Latent only (JEPA) & 0.306$^{*}$ [0.260, 0.350] & 0.307$^{*}$ [0.262, 0.349]\\
GLIMPSE & Reconstruction only & 0.365$^{*}$ [0.320, 0.408] & 0.370$^{*}$ [0.326, 0.412]\\
GLIMPSE & Validity only & 0.297$^{*}$ [0.250, 0.342] & 0.295$^{*}$ [0.248, 0.340]\\
GLIMPSE & Random initialisation & 0.320$^{*}$ [0.274, 0.364] & 0.319$^{*}$ [0.273, 0.363]\\
\midrule
MOMENT & Unadapted & 0.338$^{*\S}$ [0.292, 0.381] & 0.336$^{*\S}$ [0.290, 0.380]\\
MOMENT & Adapted & 0.336$^{*}$ [0.290, 0.379] & 0.334$^{*}$ [0.289, 0.378]\\
\midrule
Moirai & Unadapted & 0.339$^{*}$ [0.294, 0.382] & 0.338$^{*}$ [0.293, 0.381]\\
Moirai & Adapted & 0.338$^{*}$ [0.293, 0.381] & 0.337$^{*}$ [0.292, 0.380]\\
Moirai & Adapted + pretrained top & 0.345$^{*\S}$ [0.300, 0.388] & 0.345$^{*\S}$ [0.300, 0.388]\\
\midrule
OBF & Unadapted & 0.312$^{*}$ [0.264, 0.358] & 0.311$^{*}$ [0.264, 0.355]\\
\midrule
Classical & 32 features & 0.340$^{*}$ [0.291, 0.385] & 0.339$^{*}$ [0.290, 0.385]\\
\midrule
Supervised & Same architecture trained on this label, then frozen & 0.357$^{*}$ [0.312, 0.399] & 0.358$^{*}$ [0.314, 0.399]\\
\midrule
\bottomrule

\end{longtable}\endgroup

\subsubsection{Exploratory rest-block decomposition and closure/validity controls}
\label{sec:supp-rest-decomposition}
The rest block has three parts: two minutes of eyes-open fixation, a five-second
instruction to close the eyes, and two minutes with the eyes closed. To see where
its predictive information lies, we fitted the same ridge readout to the mean
GLIMPSE embedding of each part and to concatenations of these part means
(Table~\ref{tab:supp-rest-decomp-scores}). Instruction tokens are centred within
the instruction but see 60 seconds of surrounding gaze; a second version encodes
only the five instruction seconds. This shorter input contains 300 preprocessed
samples; its five output tokens use the first five learned positional embeddings
without interpolation and are averaged for the readout. Both versions retain
whole-recording preprocessing.

\begin{figure}[!tbp]\centering
\includegraphics[width=.85\linewidth]{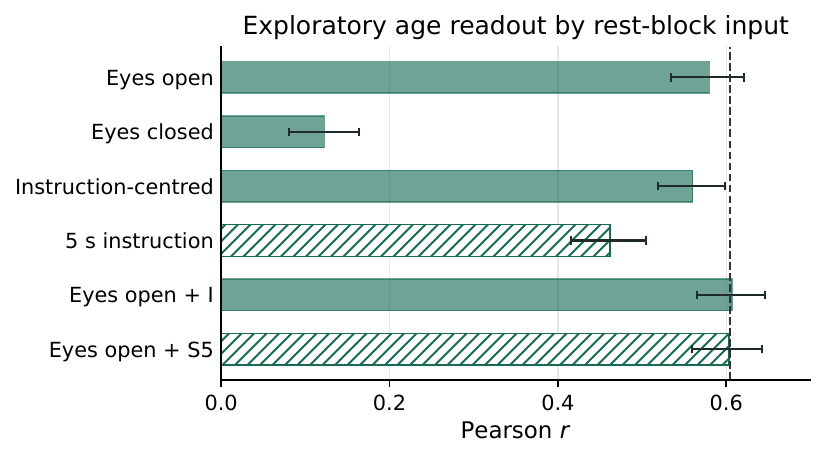}
\caption{\textbf{Exploratory age readout by rest-block input.}
The nine rest-input combinations are in Table~\ref{tab:supp-rest-decomp-scores}.
I retains 60-second context; S5 encodes five preprocessed instruction seconds
(hatched). The dashed reference is the full block ($r=0.604$); bars show marginal
95\% participant-cluster intervals (9,999 draws). The paired I--EO bootstrap test is not significant after Holm correction ($p=0.14$).}
\label{fig:supp-rest-age-decomposition}
\end{figure}

Instruction-centred embeddings exceed eyes-open fixation for aggregated
performance ($\Delta r=0.108$ [0.076, 0.141]) and age-adjusted performance
(0.135 [0.095, 0.175]; both Holm $p=0.0012$). With five-second input, the
respective gains are 0.075 [0.033, 0.118] ($p=0.003$) and 0.098 [0.049, 0.148]
($p=0.0012$). Eyes open plus instruction nearly matches the full block
(Table~\ref{tab:supp-rest-decomp-scores}). For age, instruction versus eyes open
is not significant after Holm correction ($p=0.14$); combining them improves
on eyes open by 0.027 [0.016, 0.039] ($p=0.0012$)
(Figure~\ref{fig:supp-rest-age-decomposition}).

\paragraph{Closure and validity controls.}
The instruction period contains an obvious behaviour: participants close their eyes.
We therefore built controls that describe closure and tracking validity without
using the full-model embedding. Closure latency is the time from instruction
onset to eye closure, detected as the first invalid sample followed by at least
90\% invalid samples over the next three seconds (searching up to 30 seconds after
onset). Six closure features describe it: the latency and its logarithm,
$\log(\mathrm{latency}+1/60\,\mathrm{s})$; the latency from a simpler detector that
requires one second of continuously invalid samples; whether the eyes never
closed; the fraction of invalid samples before the instruction; and whether the
latency could not be measured (no closure detected, or at least 80\% of the two
seconds before it already invalid). Unmeasured latencies are set to the training
median.

The 18 explicit validity features comprise valid fractions during eyes open,
the preceding two and ten seconds, and instruction-to-closure; a missing
indicator for the last; eyes-open drift (valid fraction in the last minus first
60 seconds); five missing-run summaries; and seven log transforms.
The run summaries are rates per minute of gaps lasting 5--30, 31--119 and
at least 120 samples (at 60\,Hz), the fraction of eyes-open samples in the last
category, and maximum gap length in seconds. The seven $\log(x+10^{-3})$
transforms apply to those five summaries and to eyes-open and preceding-ten-second
invalid fractions. Instruction-to-closure validity is missing when closure is
detected at onset or its latency is unreliable. A separate learned control
uses the instruction-centred embedding from the validity-only GLIMPSE variant.
Joint invalidation of both eyes means these features cannot distinguish blinks,
looking away, technical loss and instructed closure. Some control intervals extend
past the five-second instruction but none enters the cognitive task.

\begin{figure}[!tbp]\centering
\includegraphics[width=\linewidth]{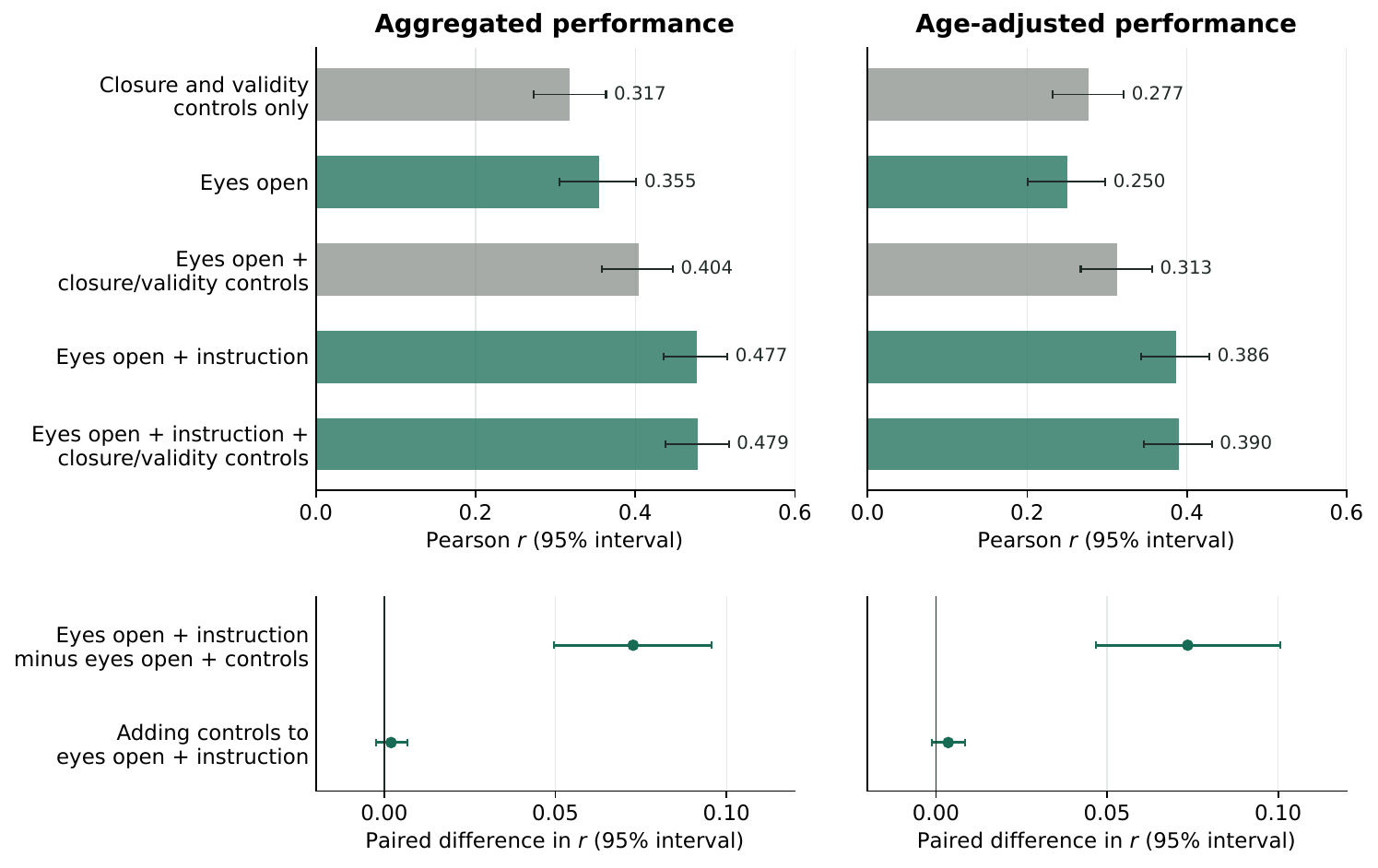}
\caption{\textbf{Closure and validity controls (exploratory).}
Top: Pearson $r$ of ridge readouts of aggregated and age-adjusted performance from
eyes-open embeddings, eyes-open plus instruction embeddings, the closure/validity
controls, and their combinations. Bottom: paired differences in $r$ for eyes open +
instruction versus eyes open + controls, and for adding the controls to eyes open +
instruction. All intervals are
marginal 95\% participant-cluster intervals (9,999 shared draws).}
\label{fig:supp-rest-closure-validity}
\end{figure}

Together with eyes-open embeddings these controls
reach $r=0.404$, below eyes open plus instruction ($\Delta r=0.073$
[0.049, 0.096], Holm $p=0.0014$); the age-adjusted difference is 0.074
[0.047, 0.101] ($p=0.0014$). Adding controls to eyes open plus instruction
changes little: 0.002 [$-0.003$, 0.007] for aggregated and 0.004
[$-0.001$, 0.008] for age-adjusted performance (Holm $p=0.38$ and 0.15;
Figure~\ref{fig:supp-rest-closure-validity}). The instruction advantage over
controls is supported for upcoming Stroop ($\Delta r=0.124$ [0.089, 0.162]) and
n-back (0.089 [0.056, 0.122]; both Holm $p=0.0007$), but not P3b
(0.049 [0.009, 0.089], $p=0.060$), MOT (0.038 [0.008, 0.069], $p=0.091$)
or MMST (0.065 [$-0.052$, 0.186], $p=0.58$).
These analyses show that information about performance is concentrated around the
eye-closing instruction and is not reproduced entirely by the closure and validity
features we tested. Correction families are defined in
Section~\ref{sec:supp-significance-tests}.

\FloatBarrier
\begingroup\footnotesize\setlength{\tabcolsep}{4pt}
\begin{longtable}{@{}>{\raggedright\arraybackslash}p{.31\linewidth}*{3}{>{\centering\arraybackslash}p{.2\linewidth}}@{}}
\caption{\textbf{Rest-block inputs and closure/validity controls.} Pearson $r$ [95\% participant-cluster interval, 9,999 draws] of ridge readouts from parts of the rest block. Instruction tokens are centred in the five-second eye-closing instruction but see 60 seconds of context; the 5-s input encodes only those five seconds. Controls combine eye-closure latency features, explicit validity summaries and a validity-only instruction embedding; they were fitted for the performance targets only. Sessions/participants: 4,541/1,223 (aggregated), 4,545/1,224 (age-adjusted), 7,262/1,727 (age).}\label{tab:supp-rest-decomp-scores}\\
\toprule Input & Aggregated performance & Age-adjusted performance & Age\\\midrule\endfirsthead
\toprule Input & Aggregated performance & Age-adjusted performance & Age\\\midrule\endhead
\bottomrule\endlastfoot
Eyes open & 0.355 [0.306, 0.401] & 0.250 [0.201, 0.298] & 0.580 [0.534, 0.621]\\
Instruction (60-s context) & 0.463 [0.422, 0.502] & 0.385 [0.342, 0.427] & 0.560 [0.519, 0.598]\\
Eyes closed & 0.185 [0.138, 0.232] & 0.178 [0.131, 0.224] & 0.123 [0.081, 0.164]\\
Eyes open + instruction & 0.477 [0.436, 0.515] & 0.386 [0.343, 0.428] & 0.607 [0.565, 0.645]\\
Eyes open + eyes closed & 0.373 [0.324, 0.419] & 0.278 [0.228, 0.326] & 0.576 [0.530, 0.617]\\
Instruction + eyes closed & 0.466 [0.426, 0.504] & 0.388 [0.344, 0.429] & 0.557 [0.516, 0.595]\\
Full rest block & 0.480 [0.439, 0.519] & 0.393 [0.349, 0.435] & 0.604 [0.563, 0.643]\\
Instruction, 5-s input only & 0.430 [0.390, 0.468] & 0.348 [0.306, 0.389] & 0.462 [0.416, 0.505]\\
Eyes open + 5-s instruction & 0.472 [0.432, 0.510] & 0.381 [0.337, 0.422] & 0.603 [0.559, 0.643]\\
\addlinespace
Closure/validity controls & 0.317 [0.272, 0.363] & 0.277 [0.232, 0.321] & --\\
Eyes open + controls & 0.404 [0.358, 0.447] & 0.313 [0.267, 0.356] & --\\
Eyes open + instruction + controls & 0.479 [0.438, 0.517] & 0.390 [0.346, 0.431] & --\\
\end{longtable}\endgroup

\FloatBarrier

\subsubsection{Upcoming-task performance scored by recording}
\label{sec:supp-upcoming-task-performance}
Tables~\ref{tab:supp-upcoming-task-performance}
and~\ref{tab:supp-upcoming-task-performance-age-partial} report full model
comparisons before and after age adjustment. Full GLIMPSE significantly exceeds
reconstruction-only training only for upcoming Stroop (Holm $p=0.040$); this
difference is not significant after age adjustment ($p=0.19$) and is not reproduced
by two further training seeds (Section~\ref{sec:supp-seed-replicates}).

\begingroup\scriptsize\setlength{\tabcolsep}{2pt}
\begin{longtable}{@{}@{\extracolsep{\fill}}>{\raggedright\arraybackslash}p{.09\linewidth}>{\raggedright\arraybackslash}p{.15\linewidth}*{5}{>{\centering\arraybackslash}p{.14\linewidth}}@{}}
\caption{\textbf{Performance in the task following the rest block.} Three-part ridge
readouts of frozen encoders (Section~\ref{sec:methods-rest-probes-behaviour-targets}).
Targets are task-performance scores standardised using training recordings;
recordings have equal weight. Cells show Pearson $r$ with marginal 95\%
participant-cluster intervals (9,999 draws). The age-only reference is a quadratic
model fitted on training recordings. Bold: highest estimate. $^{*}$: differs from
full GLIMPSE at Holm-adjusted $p<0.05$ (13 centred two-sided paired comparisons
per task; Section~\ref{sec:supp-significance-tests}). $^{\S}$: validation-selected variant (common conventions, Section~\ref{sec:supplement}).}\label{tab:supp-upcoming-task-performance}\\
\toprule Model family & Model & Stroop & MOT & P3b & N-back & MMST\\\midrule\endfirsthead
\toprule Model family & Model & Stroop & MOT & P3b & N-back & MMST\\\midrule\endhead
\multicolumn{2}{l}{\textit{Test recordings / participants}} & 876 / 870 & 677 / 672 & 920 / 914 & 1,103 / 1,099 & 239 / 239\\\midrule
GLIMPSE & Full & \begin{tabular}[t]{@{}c@{}}\textbf{0.496}\\\mbox{[0.442, 0.548]}\end{tabular} & \begin{tabular}[t]{@{}c@{}}0.362\\\mbox{[0.291, 0.426]}\end{tabular} & \begin{tabular}[t]{@{}c@{}}\textbf{0.340}\\\mbox{[0.281, 0.396]}\end{tabular} & \begin{tabular}[t]{@{}c@{}}\textbf{0.366}\\\mbox{[0.312, 0.419]}\end{tabular} & \begin{tabular}[t]{@{}c@{}}0.225\\\mbox{[0.111, 0.335]}\end{tabular}\\
GLIMPSE & Position & \begin{tabular}[t]{@{}c@{}}0.437$^{*}$\\\mbox{[0.382, 0.491]}\end{tabular} & \begin{tabular}[t]{@{}c@{}}0.328\\\mbox{[0.252, 0.400]}\end{tabular} & \begin{tabular}[t]{@{}c@{}}0.268$^{*}$\\\mbox{[0.205, 0.328]}\end{tabular} & \begin{tabular}[t]{@{}c@{}}0.312$^{*}$\\\mbox{[0.256, 0.366]}\end{tabular} & \begin{tabular}[t]{@{}c@{}}\textbf{0.234}\\\mbox{[0.106, 0.355]}\end{tabular}\\
GLIMPSE & Pupil & \begin{tabular}[t]{@{}c@{}}0.343$^{*}$\\\mbox{[0.275, 0.408]}\end{tabular} & \begin{tabular}[t]{@{}c@{}}0.313\\\mbox{[0.240, 0.381]}\end{tabular} & \begin{tabular}[t]{@{}c@{}}0.244$^{*}$\\\mbox{[0.176, 0.309]}\end{tabular} & \begin{tabular}[t]{@{}c@{}}0.302$^{*}$\\\mbox{[0.248, 0.356]}\end{tabular} & \begin{tabular}[t]{@{}c@{}}0.132\\\mbox{[0.006, 0.254]}\end{tabular}\\
GLIMPSE & Latent only (JEPA) & \begin{tabular}[t]{@{}c@{}}0.398$^{*}$\\\mbox{[0.333, 0.461]}\end{tabular} & \begin{tabular}[t]{@{}c@{}}0.322\\\mbox{[0.245, 0.396]}\end{tabular} & \begin{tabular}[t]{@{}c@{}}0.307\\\mbox{[0.247, 0.364]}\end{tabular} & \begin{tabular}[t]{@{}c@{}}0.307$^{*}$\\\mbox{[0.247, 0.366]}\end{tabular} & \begin{tabular}[t]{@{}c@{}}0.145\\\mbox{[0.023, 0.263]}\end{tabular}\\
GLIMPSE & Reconstruction only & \begin{tabular}[t]{@{}c@{}}0.467$^{*}$\\\mbox{[0.409, 0.523]}\end{tabular} & \begin{tabular}[t]{@{}c@{}}\textbf{0.373}\\\mbox{[0.303, 0.436]}\end{tabular} & \begin{tabular}[t]{@{}c@{}}0.319\\\mbox{[0.259, 0.376]}\end{tabular} & \begin{tabular}[t]{@{}c@{}}0.347\\\mbox{[0.296, 0.397]}\end{tabular} & \begin{tabular}[t]{@{}c@{}}0.216\\\mbox{[0.095, 0.332]}\end{tabular}\\
GLIMPSE & Validity only & \begin{tabular}[t]{@{}c@{}}0.290$^{*}$\\\mbox{[0.225, 0.353]}\end{tabular} & \begin{tabular}[t]{@{}c@{}}0.228$^{*}$\\\mbox{[0.151, 0.301]}\end{tabular} & \begin{tabular}[t]{@{}c@{}}0.231$^{*}$\\\mbox{[0.168, 0.292]}\end{tabular} & \begin{tabular}[t]{@{}c@{}}0.200$^{*}$\\\mbox{[0.140, 0.259]}\end{tabular} & \begin{tabular}[t]{@{}c@{}}0.183\\\mbox{[0.049, 0.311]}\end{tabular}\\
GLIMPSE & Random initialisation & \begin{tabular}[t]{@{}c@{}}0.342$^{*}$\\\mbox{[0.279, 0.404]}\end{tabular} & \begin{tabular}[t]{@{}c@{}}0.276$^{*}$\\\mbox{[0.205, 0.343]}\end{tabular} & \begin{tabular}[t]{@{}c@{}}0.212$^{*}$\\\mbox{[0.142, 0.279]}\end{tabular} & \begin{tabular}[t]{@{}c@{}}0.260$^{*}$\\\mbox{[0.207, 0.313]}\end{tabular} & \begin{tabular}[t]{@{}c@{}}0.115\\\mbox{[0.006, 0.231]}\end{tabular}\\
\midrule
MOMENT & Unadapted & \begin{tabular}[t]{@{}c@{}}0.366$^{*\S}$\\\mbox{[0.306, 0.427]}\end{tabular} & \begin{tabular}[t]{@{}c@{}}0.284$^{\S}$\\\mbox{[0.214, 0.351]}\end{tabular} & \begin{tabular}[t]{@{}c@{}}0.299$^{\S}$\\\mbox{[0.237, 0.358]}\end{tabular} & \begin{tabular}[t]{@{}c@{}}0.234$^{*}$\\\mbox{[0.177, 0.290]}\end{tabular} & \begin{tabular}[t]{@{}c@{}}0.120$^{\S}$\\\mbox{[-0.009, 0.246]}\end{tabular}\\
MOMENT & Adapted & \begin{tabular}[t]{@{}c@{}}0.359$^{*}$\\\mbox{[0.298, 0.419]}\end{tabular} & \begin{tabular}[t]{@{}c@{}}0.299\\\mbox{[0.229, 0.365]}\end{tabular} & \begin{tabular}[t]{@{}c@{}}0.282\\\mbox{[0.221, 0.342]}\end{tabular} & \begin{tabular}[t]{@{}c@{}}0.236$^{*\S}$\\\mbox{[0.179, 0.293]}\end{tabular} & \begin{tabular}[t]{@{}c@{}}0.126\\\mbox{[-0.003, 0.249]}\end{tabular}\\
\midrule
Moirai & Unadapted & \begin{tabular}[t]{@{}c@{}}0.390$^{*}$\\\mbox{[0.325, 0.452]}\end{tabular} & \begin{tabular}[t]{@{}c@{}}0.283$^{*\S}$\\\mbox{[0.213, 0.348]}\end{tabular} & \begin{tabular}[t]{@{}c@{}}0.310$^{\S}$\\\mbox{[0.247, 0.369]}\end{tabular} & \begin{tabular}[t]{@{}c@{}}0.241$^{*}$\\\mbox{[0.184, 0.297]}\end{tabular} & \begin{tabular}[t]{@{}c@{}}0.208\\\mbox{[0.100, 0.309]}\end{tabular}\\
Moirai & Adapted & \begin{tabular}[t]{@{}c@{}}0.380$^{*}$\\\mbox{[0.315, 0.443]}\end{tabular} & \begin{tabular}[t]{@{}c@{}}0.300$^{*}$\\\mbox{[0.234, 0.364]}\end{tabular} & \begin{tabular}[t]{@{}c@{}}0.270$^{*}$\\\mbox{[0.200, 0.335]}\end{tabular} & \begin{tabular}[t]{@{}c@{}}0.237$^{*\S}$\\\mbox{[0.181, 0.292]}\end{tabular} & \begin{tabular}[t]{@{}c@{}}0.186\\\mbox{[0.061, 0.301]}\end{tabular}\\
Moirai & Adapted + pretrained top & \begin{tabular}[t]{@{}c@{}}0.412$^{*\S}$\\\mbox{[0.351, 0.473]}\end{tabular} & \begin{tabular}[t]{@{}c@{}}0.296\\\mbox{[0.228, 0.360]}\end{tabular} & \begin{tabular}[t]{@{}c@{}}0.298\\\mbox{[0.236, 0.358]}\end{tabular} & \begin{tabular}[t]{@{}c@{}}0.246$^{*}$\\\mbox{[0.190, 0.302]}\end{tabular} & \begin{tabular}[t]{@{}c@{}}0.204$^{\S}$\\\mbox{[0.095, 0.311]}\end{tabular}\\
\midrule
OBF & Unadapted & \begin{tabular}[t]{@{}c@{}}0.336$^{*}$\\\mbox{[0.273, 0.396]}\end{tabular} & \begin{tabular}[t]{@{}c@{}}0.297\\\mbox{[0.222, 0.369]}\end{tabular} & \begin{tabular}[t]{@{}c@{}}0.225$^{*}$\\\mbox{[0.163, 0.287]}\end{tabular} & \begin{tabular}[t]{@{}c@{}}0.244$^{*}$\\\mbox{[0.185, 0.306]}\end{tabular} & \begin{tabular}[t]{@{}c@{}}0.125\\\mbox{[0.008, 0.244]}\end{tabular}\\
\midrule
Classical & 32 features & \begin{tabular}[t]{@{}c@{}}0.372$^{*}$\\\mbox{[0.310, 0.430]}\end{tabular} & \begin{tabular}[t]{@{}c@{}}0.302\\\mbox{[0.227, 0.373]}\end{tabular} & \begin{tabular}[t]{@{}c@{}}0.247$^{*}$\\\mbox{[0.182, 0.311]}\end{tabular} & \begin{tabular}[t]{@{}c@{}}0.276$^{*}$\\\mbox{[0.218, 0.334]}\end{tabular} & \begin{tabular}[t]{@{}c@{}}0.200\\\mbox{[0.078, 0.314]}\end{tabular}\\
\midrule
No gaze & Quadratic age & \begin{tabular}[t]{@{}c@{}}0.438\\\mbox{[0.375, 0.500]}\end{tabular} & \begin{tabular}[t]{@{}c@{}}0.274\\\mbox{[0.209, 0.343]}\end{tabular} & \begin{tabular}[t]{@{}c@{}}0.268\\\mbox{[0.209, 0.328]}\end{tabular} & \begin{tabular}[t]{@{}c@{}}0.191\\\mbox{[0.133, 0.249]}\end{tabular} & \begin{tabular}[t]{@{}c@{}}0.059\\\mbox{[-0.053, 0.170]}\end{tabular}\\
\bottomrule

\end{longtable}\endgroup
\begingroup\scriptsize\setlength{\tabcolsep}{2pt}
\begin{longtable}{@{}@{\extracolsep{\fill}}>{\raggedright\arraybackslash}p{.09\linewidth}>{\raggedright\arraybackslash}p{.15\linewidth}*{5}{>{\centering\arraybackslash}p{.14\linewidth}}@{}}
\caption{\textbf{Upcoming-task performance after removing age.} The readouts, targets and
recording weights of Table~\ref{tab:supp-upcoming-task-performance}, after removing
quadratic age trends from predictions and targets. Cells show age-partial $r$ with
marginal 95\% intervals; the age model is refitted in each of 9,999
participant-cluster draws. Bold: highest estimate. $^{*}$: differs from full GLIMPSE
at Holm-adjusted $p<0.05$ (13 centred two-sided paired comparisons per task;
Section~\ref{sec:supp-significance-tests}). $^{\S}$: validation-selected variant (common conventions, Section~\ref{sec:supplement}).}\label{tab:supp-upcoming-task-performance-age-partial}\\
\toprule Model family & Model & Stroop & MOT & P3b & N-back & MMST\\\midrule\endfirsthead
\toprule Model family & Model & Stroop & MOT & P3b & N-back & MMST\\\midrule\endhead
\multicolumn{2}{l}{\textit{Test recordings / participants}} & 876 / 870 & 677 / 672 & 920 / 914 & 1,103 / 1,099 & 239 / 239\\\midrule
GLIMPSE & Full & \begin{tabular}[t]{@{}c@{}}\textbf{0.373}\\\mbox{[0.312, 0.431]}\end{tabular} & \begin{tabular}[t]{@{}c@{}}0.279\\\mbox{[0.203, 0.354]}\end{tabular} & \begin{tabular}[t]{@{}c@{}}\textbf{0.256}\\\mbox{[0.195, 0.316]}\end{tabular} & \begin{tabular}[t]{@{}c@{}}\textbf{0.332}\\\mbox{[0.277, 0.385]}\end{tabular} & \begin{tabular}[t]{@{}c@{}}0.221\\\mbox{[0.104, 0.335]}\end{tabular}\\
GLIMPSE & Position & \begin{tabular}[t]{@{}c@{}}0.340\\\mbox{[0.278, 0.399]}\end{tabular} & \begin{tabular}[t]{@{}c@{}}0.257\\\mbox{[0.178, 0.336]}\end{tabular} & \begin{tabular}[t]{@{}c@{}}0.202\\\mbox{[0.141, 0.262]}\end{tabular} & \begin{tabular}[t]{@{}c@{}}0.284$^{*}$\\\mbox{[0.230, 0.336]}\end{tabular} & \begin{tabular}[t]{@{}c@{}}\textbf{0.231}\\\mbox{[0.100, 0.353]}\end{tabular}\\
GLIMPSE & Pupil & \begin{tabular}[t]{@{}c@{}}0.210$^{*}$\\\mbox{[0.142, 0.275]}\end{tabular} & \begin{tabular}[t]{@{}c@{}}0.232\\\mbox{[0.155, 0.307]}\end{tabular} & \begin{tabular}[t]{@{}c@{}}0.169$^{*}$\\\mbox{[0.099, 0.238]}\end{tabular} & \begin{tabular}[t]{@{}c@{}}0.275$^{*}$\\\mbox{[0.220, 0.327]}\end{tabular} & \begin{tabular}[t]{@{}c@{}}0.127\\\mbox{[-0.002, 0.246]}\end{tabular}\\
GLIMPSE & Latent only (JEPA) & \begin{tabular}[t]{@{}c@{}}0.241$^{*}$\\\mbox{[0.173, 0.306]}\end{tabular} & \begin{tabular}[t]{@{}c@{}}0.238\\\mbox{[0.156, 0.320]}\end{tabular} & \begin{tabular}[t]{@{}c@{}}0.219\\\mbox{[0.156, 0.281]}\end{tabular} & \begin{tabular}[t]{@{}c@{}}0.268$^{*}$\\\mbox{[0.209, 0.326]}\end{tabular} & \begin{tabular}[t]{@{}c@{}}0.135\\\mbox{[0.012, 0.249]}\end{tabular}\\
GLIMPSE & Reconstruction only & \begin{tabular}[t]{@{}c@{}}0.351\\\mbox{[0.286, 0.414]}\end{tabular} & \begin{tabular}[t]{@{}c@{}}\textbf{0.296}\\\mbox{[0.223, 0.370]}\end{tabular} & \begin{tabular}[t]{@{}c@{}}0.242\\\mbox{[0.181, 0.303]}\end{tabular} & \begin{tabular}[t]{@{}c@{}}0.317\\\mbox{[0.265, 0.366]}\end{tabular} & \begin{tabular}[t]{@{}c@{}}0.210\\\mbox{[0.088, 0.321]}\end{tabular}\\
GLIMPSE & Validity only & \begin{tabular}[t]{@{}c@{}}0.225$^{*}$\\\mbox{[0.160, 0.289]}\end{tabular} & \begin{tabular}[t]{@{}c@{}}0.194$^{*}$\\\mbox{[0.115, 0.268]}\end{tabular} & \begin{tabular}[t]{@{}c@{}}0.180\\\mbox{[0.118, 0.243]}\end{tabular} & \begin{tabular}[t]{@{}c@{}}0.187$^{*}$\\\mbox{[0.128, 0.245]}\end{tabular} & \begin{tabular}[t]{@{}c@{}}0.181\\\mbox{[0.042, 0.310]}\end{tabular}\\
GLIMPSE & Random initialisation & \begin{tabular}[t]{@{}c@{}}0.262$^{*}$\\\mbox{[0.198, 0.327]}\end{tabular} & \begin{tabular}[t]{@{}c@{}}0.230\\\mbox{[0.154, 0.302]}\end{tabular} & \begin{tabular}[t]{@{}c@{}}0.155$^{*}$\\\mbox{[0.084, 0.225]}\end{tabular} & \begin{tabular}[t]{@{}c@{}}0.244$^{*}$\\\mbox{[0.189, 0.297]}\end{tabular} & \begin{tabular}[t]{@{}c@{}}0.113\\\mbox{[0.001, 0.230]}\end{tabular}\\
\midrule
MOMENT & Unadapted & \begin{tabular}[t]{@{}c@{}}0.281$^{*\S}$\\\mbox{[0.220, 0.342]}\end{tabular} & \begin{tabular}[t]{@{}c@{}}0.218$^{\S}$\\\mbox{[0.145, 0.294]}\end{tabular} & \begin{tabular}[t]{@{}c@{}}0.246$^{\S}$\\\mbox{[0.181, 0.308]}\end{tabular} & \begin{tabular}[t]{@{}c@{}}0.213$^{*}$\\\mbox{[0.155, 0.268]}\end{tabular} & \begin{tabular}[t]{@{}c@{}}0.120$^{\S}$\\\mbox{[-0.011, 0.245]}\end{tabular}\\
MOMENT & Adapted & \begin{tabular}[t]{@{}c@{}}0.276$^{*}$\\\mbox{[0.214, 0.338]}\end{tabular} & \begin{tabular}[t]{@{}c@{}}0.239\\\mbox{[0.166, 0.312]}\end{tabular} & \begin{tabular}[t]{@{}c@{}}0.226\\\mbox{[0.162, 0.290]}\end{tabular} & \begin{tabular}[t]{@{}c@{}}0.216$^{*\S}$\\\mbox{[0.159, 0.270]}\end{tabular} & \begin{tabular}[t]{@{}c@{}}0.126\\\mbox{[-0.004, 0.246]}\end{tabular}\\
\midrule
Moirai & Unadapted & \begin{tabular}[t]{@{}c@{}}0.292$^{*}$\\\mbox{[0.226, 0.359]}\end{tabular} & \begin{tabular}[t]{@{}c@{}}0.203$^{*\S}$\\\mbox{[0.128, 0.279]}\end{tabular} & \begin{tabular}[t]{@{}c@{}}0.244$^{\S}$\\\mbox{[0.179, 0.307]}\end{tabular} & \begin{tabular}[t]{@{}c@{}}0.217$^{*}$\\\mbox{[0.160, 0.271]}\end{tabular} & \begin{tabular}[t]{@{}c@{}}0.210\\\mbox{[0.104, 0.316]}\end{tabular}\\
Moirai & Adapted & \begin{tabular}[t]{@{}c@{}}0.274$^{*}$\\\mbox{[0.207, 0.341]}\end{tabular} & \begin{tabular}[t]{@{}c@{}}0.231\\\mbox{[0.159, 0.301]}\end{tabular} & \begin{tabular}[t]{@{}c@{}}0.208\\\mbox{[0.137, 0.277]}\end{tabular} & \begin{tabular}[t]{@{}c@{}}0.210$^{*\S}$\\\mbox{[0.155, 0.263]}\end{tabular} & \begin{tabular}[t]{@{}c@{}}0.190\\\mbox{[0.069, 0.308]}\end{tabular}\\
Moirai & Adapted + pretrained top & \begin{tabular}[t]{@{}c@{}}0.314$^{*\S}$\\\mbox{[0.250, 0.377]}\end{tabular} & \begin{tabular}[t]{@{}c@{}}0.218\\\mbox{[0.145, 0.291]}\end{tabular} & \begin{tabular}[t]{@{}c@{}}0.232\\\mbox{[0.169, 0.295]}\end{tabular} & \begin{tabular}[t]{@{}c@{}}0.222$^{*}$\\\mbox{[0.167, 0.275]}\end{tabular} & \begin{tabular}[t]{@{}c@{}}0.206$^{\S}$\\\mbox{[0.099, 0.313]}\end{tabular}\\
\midrule
OBF & Unadapted & \begin{tabular}[t]{@{}c@{}}0.258$^{*}$\\\mbox{[0.195, 0.322]}\end{tabular} & \begin{tabular}[t]{@{}c@{}}0.249\\\mbox{[0.173, 0.326]}\end{tabular} & \begin{tabular}[t]{@{}c@{}}0.180\\\mbox{[0.118, 0.243]}\end{tabular} & \begin{tabular}[t]{@{}c@{}}0.221$^{*}$\\\mbox{[0.160, 0.280]}\end{tabular} & \begin{tabular}[t]{@{}c@{}}0.125\\\mbox{[0.005, 0.238]}\end{tabular}\\
\midrule
Classical & 32 features & \begin{tabular}[t]{@{}c@{}}0.279$^{*}$\\\mbox{[0.214, 0.340]}\end{tabular} & \begin{tabular}[t]{@{}c@{}}0.239\\\mbox{[0.158, 0.317]}\end{tabular} & \begin{tabular}[t]{@{}c@{}}0.190\\\mbox{[0.124, 0.257]}\end{tabular} & \begin{tabular}[t]{@{}c@{}}0.254$^{*}$\\\mbox{[0.195, 0.311]}\end{tabular} & \begin{tabular}[t]{@{}c@{}}0.197\\\mbox{[0.075, 0.315]}\end{tabular}\\
\bottomrule

\end{longtable}\endgroup

Rebuilding outcomes from accuracy or response time alone shows that upcoming
n-back prediction is carried mainly by accuracy ($r=0.334$ versus 0.187), and
Flanker mainly by speed (0.206 versus 0.048; accuracy is near ceiling).

\begingroup\scriptsize\setlength{\tabcolsep}{.8pt}
\begin{longtable}{@{}>{\raggedright\arraybackslash}p{.13\linewidth}*{2}{*{3}{c}c}@{}}
\caption{\textbf{Accuracy-type and response-time components of performance.} Post-hoc
targets retain the original reference participants, gates and aggregation, using
only accuracy-type metrics (accuracy, $d^\prime$, false-alarm/omission rates,
MOT partial credit) or response-time metrics
(Section~\ref{sec:methods-behavioural-performance-scores}). Readouts are refitted
with the protocols of Tables~\ref{tab:supp-rest-aggregated-performance-models},
\ref{tab:supp-upcoming-task-performance}, \ref{tab:supp-flanker-performance-transfer}
and~\ref{tab:supp-dual-oddball-performance-transfer}; small lines give test
sessions/participants per target. Cells show Pearson $r$ and marginal 95\%
participant-cluster intervals (9,999 draws). Recon.\ only: reconstruction only.
$^{*}$: differs from full GLIMPSE at Holm-adjusted $p<0.05$ over 13 comparisons;
Models outperformed (of 13): number of comparison models with significantly
lower correlations than full GLIMPSE under the same correction. Age only: training-fitted
quadratic model, unavailable for aggregate targets. $^{\ddagger}$: five-fold
participant cross-validation. P3b has no accuracy score: accuracy and $d^\prime$
are at ceiling, false-alarm rate lacks spread and hit rate is excluded; its
response-time score therefore equals the main score. After age removal, full
minus reconstruction-only aggregate correlations (main training seed; see
Section~\ref{sec:supp-seed-replicates}) are 0.024 [0.006, 0.042]
(raw two-sided $p=0.009$, Holm $p=0.047$ over 13 age-partial comparisons) for
accuracy and 0.043 [0.020, 0.066] ($p<0.001$, Holm $p=0.003$) for response time.}\label{tab:supp-split-scores}\\
\toprule & \multicolumn{4}{c}{Accuracy-type (success) score} & \multicolumn{4}{c}{Response-time score}\\\cmidrule(lr){2-5}\cmidrule(lr){6-9}Readout & GLIMPSE & Recon.\ only & Age only & \begin{tabular}[t]{@{}c@{}}Models\\outperformed\\(of 13)\end{tabular} & GLIMPSE & Recon.\ only & Age only & \begin{tabular}[t]{@{}c@{}}Models\\outperformed\\(of 13)\end{tabular}\\\midrule\endfirsthead
\toprule & \multicolumn{4}{c}{Accuracy-type (success) score} & \multicolumn{4}{c}{Response-time score}\\\cmidrule(lr){2-5}\cmidrule(lr){6-9}Readout & GLIMPSE & Recon.\ only & Age only & \begin{tabular}[t]{@{}c@{}}Models\\outperformed\\(of 13)\end{tabular} & GLIMPSE & Recon.\ only & Age only & \begin{tabular}[t]{@{}c@{}}Models\\outperformed\\(of 13)\end{tabular}\\\midrule\endhead
Aggregated performance\newline{\tiny 4,271 / 1,132; 4,526 / 1,217} & \begin{tabular}[t]{@{}c@{}}0.421\\\mbox{[0.376, 0.463]}\end{tabular} & \begin{tabular}[t]{@{}c@{}}0.398$^{*}$\\\mbox{[0.353, 0.442]}\end{tabular} & -- & 13 & \begin{tabular}[t]{@{}c@{}}0.403\\\mbox{[0.357, 0.447]}\end{tabular} & \begin{tabular}[t]{@{}c@{}}0.365$^{*}$\\\mbox{[0.315, 0.412]}\end{tabular} & -- & 13\\[2pt]
Age-adjusted aggregated performance\newline{\tiny 4,263 / 1,129; 4,523 / 1,216} & \begin{tabular}[t]{@{}c@{}}0.338\\\mbox{[0.291, 0.382]}\end{tabular} & \begin{tabular}[t]{@{}c@{}}0.320\\\mbox{[0.273, 0.366]}\end{tabular} & -- & 12 & \begin{tabular}[t]{@{}c@{}}0.291\\\mbox{[0.244, 0.337]}\end{tabular} & \begin{tabular}[t]{@{}c@{}}0.256$^{*}$\\\mbox{[0.207, 0.304]}\end{tabular} & -- & 12\\[2pt]
\midrule
Upcoming Stroop\newline{\tiny 875 / 869; 876 / 870} & \begin{tabular}[t]{@{}c@{}}0.429\\\mbox{[0.369, 0.485]}\end{tabular} & \begin{tabular}[t]{@{}c@{}}0.424\\\mbox{[0.362, 0.482]}\end{tabular} & \begin{tabular}[t]{@{}c@{}}0.367\\\mbox{[0.297, 0.433]}\end{tabular} & 9 & \begin{tabular}[t]{@{}c@{}}0.364\\\mbox{[0.298, 0.425]}\end{tabular} & \begin{tabular}[t]{@{}c@{}}0.324$^{*}$\\\mbox{[0.255, 0.389]}\end{tabular} & \begin{tabular}[t]{@{}c@{}}0.332\\\mbox{[0.258, 0.403]}\end{tabular} & 13\\[2pt]
Upcoming MOT\newline{\tiny 677 / 672; 680 / 675} & \begin{tabular}[t]{@{}c@{}}0.347\\\mbox{[0.276, 0.412]}\end{tabular} & \begin{tabular}[t]{@{}c@{}}0.360\\\mbox{[0.290, 0.423]}\end{tabular} & \begin{tabular}[t]{@{}c@{}}0.255\\\mbox{[0.189, 0.325]}\end{tabular} & 5 & \begin{tabular}[t]{@{}c@{}}0.285\\\mbox{[0.206, 0.360]}\end{tabular} & \begin{tabular}[t]{@{}c@{}}0.276\\\mbox{[0.199, 0.348]}\end{tabular} & \begin{tabular}[t]{@{}c@{}}0.296\\\mbox{[0.235, 0.367]}\end{tabular} & 4\\[2pt]
Upcoming P3b\newline{\tiny n/a; 920 / 914} & n/a & n/a & n/a & -- & \begin{tabular}[t]{@{}c@{}}0.340\\\mbox{[0.281, 0.396]}\end{tabular} & \begin{tabular}[t]{@{}c@{}}0.319\\\mbox{[0.259, 0.376]}\end{tabular} & \begin{tabular}[t]{@{}c@{}}0.268\\\mbox{[0.209, 0.328]}\end{tabular} & 7\\[2pt]
Upcoming n-back\newline{\tiny 1,100 / 1,096; 1,096 / 1,092} & \begin{tabular}[t]{@{}c@{}}0.334\\\mbox{[0.278, 0.389]}\end{tabular} & \begin{tabular}[t]{@{}c@{}}0.331\\\mbox{[0.277, 0.383]}\end{tabular} & \begin{tabular}[t]{@{}c@{}}0.183\\\mbox{[0.124, 0.245]}\end{tabular} & 10 & \begin{tabular}[t]{@{}c@{}}0.187\\\mbox{[0.132, 0.238]}\end{tabular} & \begin{tabular}[t]{@{}c@{}}0.175\\\mbox{[0.116, 0.231]}\end{tabular} & \begin{tabular}[t]{@{}c@{}}0.093\\\mbox{[0.032, 0.153]}\end{tabular} & 8\\[2pt]
Upcoming MMST\newline{\tiny 239 / 239; 231 / 231} & \begin{tabular}[t]{@{}c@{}}0.191\\\mbox{[0.073, 0.305]}\end{tabular} & \begin{tabular}[t]{@{}c@{}}0.212\\\mbox{[0.085, 0.333]}\end{tabular} & \begin{tabular}[t]{@{}c@{}}0.091\\\mbox{[-0.017, 0.198]}\end{tabular} & 0 & \begin{tabular}[t]{@{}c@{}}0.264\\\mbox{[0.137, 0.383]}\end{tabular} & \begin{tabular}[t]{@{}c@{}}0.162\\\mbox{[0.027, 0.290]}\end{tabular} & \begin{tabular}[t]{@{}c@{}}0.046\\\mbox{[-0.102, 0.164]}\end{tabular} & 7\\[2pt]
\midrule
Flanker$^{\ddagger}$\newline{\tiny 874 / 873; 969 / 968} & \begin{tabular}[t]{@{}c@{}}0.048\\\mbox{[-0.015, 0.113]}\end{tabular} & \begin{tabular}[t]{@{}c@{}}0.038\\\mbox{[-0.026, 0.110]}\end{tabular} & \begin{tabular}[t]{@{}c@{}}-0.003\\\mbox{[-0.069, 0.064]}\end{tabular} & 0 & \begin{tabular}[t]{@{}c@{}}0.206\\\mbox{[0.138, 0.272]}\end{tabular} & \begin{tabular}[t]{@{}c@{}}0.200\\\mbox{[0.131, 0.266]}\end{tabular} & \begin{tabular}[t]{@{}c@{}}0.222\\\mbox{[0.141, 0.301]}\end{tabular} & 8\\[2pt]
Dual oddball$^{\ddagger}$\newline{\tiny 851 / 850; 968 / 967} & \begin{tabular}[t]{@{}c@{}}0.162\\\mbox{[0.096, 0.227]}\end{tabular} & \begin{tabular}[t]{@{}c@{}}0.165\\\mbox{[0.103, 0.227]}\end{tabular} & \begin{tabular}[t]{@{}c@{}}0.057\\\mbox{[-0.001, 0.119]}\end{tabular} & 0 & \begin{tabular}[t]{@{}c@{}}0.227\\\mbox{[0.165, 0.288]}\end{tabular} & \begin{tabular}[t]{@{}c@{}}0.213\\\mbox{[0.147, 0.277]}\end{tabular} & \begin{tabular}[t]{@{}c@{}}0.113\\\mbox{[0.048, 0.174]}\end{tabular} & 12\\[2pt]
\bottomrule

\end{longtable}\endgroup

\subsubsection{Held-out-paradigm transfer: Flanker and dual oddball}
\label{sec:supp-heldout-paradigm-transfer}
All dual-oddball and standard Flanker sessions, including rest, were withheld
from pretraining; eight nonstandard Flanker training recordings are the small
exception (Section~\ref{sec:methods-common-evaluation}). The same ridge protocol
uses five participant-disjoint folds: three for fitting, one for penalty selection
and one for testing. Excluding scores outside $[-3.5,3.5]$ leaves 955 Flanker
sessions/954 participants and 894 dual-oddball sessions/893 participants.
This tests transfer of familiar rest representations to new behavioural outcomes.

Full GLIMPSE achieves the highest Pearson correlation for both held-out tasks:
$r=0.236$ [0.176, 0.296] for Flanker and 0.235 [0.175, 0.295] for dual oddball.
Its advantages over the generic time-series models are not statistically
significant. Selecting one MOMENT and one Moirai variant by validation correlation
within each outer fold, then pooling their test predictions, gives 0.185/0.196
for Flanker and 0.187/0.198 for dual oddball; GLIMPSE's paired advantages over
these (0.037--0.051) are not significant (Holm-adjusted $p\geq0.11$).
Tables~\ref{tab:supp-flanker-performance-transfer}
and~\ref{tab:supp-dual-oddball-performance-transfer} report every model, before
and after age adjustment.

\begin{table}[!htbp]\centering\footnotesize\setlength{\tabcolsep}{3pt}
\begin{tabular*}{\linewidth}{@{}@{\extracolsep{\fill}}>{\raggedright\arraybackslash}p{.12\linewidth}>{\raggedright\arraybackslash}p{.26\linewidth}>{\centering\arraybackslash}p{.28\linewidth}>{\centering\arraybackslash}p{.28\linewidth}@{}}
\toprule Model family & Model & Pearson $r$ [95\% CI] & Age-partial $r$ [95\% CI]\\\midrule
GLIMPSE & Full & \textbf{0.236} [0.176, 0.296] & 0.182 [0.122, 0.243]\\
GLIMPSE & Position & 0.208 [0.146, 0.272] & 0.170 [0.107, 0.233]\\
GLIMPSE & Pupil & 0.229 [0.166, 0.290] & \textbf{0.183} [0.122, 0.245]\\
GLIMPSE & Latent only (JEPA) & 0.212 [0.152, 0.274] & 0.155 [0.093, 0.218]\\
GLIMPSE & Reconstruction only & 0.233 [0.172, 0.295] & 0.181 [0.120, 0.244]\\
GLIMPSE & Validity only & 0.148$^{*}$ [0.078, 0.218] & 0.121 [0.051, 0.193]\\
GLIMPSE & Random initialisation & 0.156$^{*}$ [0.088, 0.225] & 0.121 [0.054, 0.190]\\
\midrule
MOMENT & Unadapted & 0.173 [0.109, 0.238] & 0.143 [0.079, 0.210]\\
MOMENT & Adapted & 0.187 [0.123, 0.253] & 0.159 [0.095, 0.227]\\
\midrule
Moirai & Unadapted & 0.181 [0.117, 0.246] & 0.148 [0.085, 0.212]\\
Moirai & Adapted & 0.197 [0.132, 0.263] & 0.159 [0.096, 0.224]\\
Moirai & Adapted + pretrained top & 0.191 [0.125, 0.259] & 0.153 [0.090, 0.220]\\
\midrule
OBF & Unadapted & 0.179 [0.105, 0.251] & 0.131 [0.058, 0.206]\\
\midrule
Classical & 32 features & 0.183 [0.113, 0.253] & 0.152 [0.083, 0.220]\\
\bottomrule
\end{tabular*}
\caption{\textbf{Flanker performance from resting gaze.} Frozen-encoder three-part ridge
readouts on 955 sessions from 954 participants; participant-disjoint five-fold
predictions are pooled. Flanker was withheld from pretraining except eight
non-standard recordings from other participants (below 0.02\% of windows).
The transfer protocol is in Section~\ref{sec:supp-heldout-paradigm-transfer}.
Partial $r$ removes a quadratic age trend. Bold: highest estimate. $^{*}$: differs
from full GLIMPSE at Holm-adjusted $p<0.05$ (13 centred two-sided paired comparisons
per column). Intervals are marginal 95\% participant-cluster intervals.}\label{tab:supp-flanker-performance-transfer}
\end{table}

\begin{table}[!htbp]\centering\footnotesize\setlength{\tabcolsep}{3pt}
\begin{tabular*}{\linewidth}{@{}@{\extracolsep{\fill}}>{\raggedright\arraybackslash}p{.12\linewidth}>{\raggedright\arraybackslash}p{.26\linewidth}>{\centering\arraybackslash}p{.28\linewidth}>{\centering\arraybackslash}p{.28\linewidth}@{}}
\toprule Model family & Model & Pearson $r$ [95\% CI] & Age-partial $r$ [95\% CI]\\\midrule
GLIMPSE & Full & \textbf{0.235} [0.175, 0.295] & \textbf{0.214} [0.153, 0.274]\\
GLIMPSE & Position & 0.184 [0.118, 0.249] & 0.165 [0.100, 0.229]\\
GLIMPSE & Pupil & 0.193 [0.130, 0.254] & 0.171 [0.110, 0.231]\\
GLIMPSE & Latent only (JEPA) & 0.228 [0.167, 0.289] & 0.204 [0.142, 0.268]\\
GLIMPSE & Reconstruction only & 0.229 [0.162, 0.295] & 0.206 [0.141, 0.271]\\
GLIMPSE & Validity only & 0.186 [0.114, 0.255] & 0.167 [0.097, 0.236]\\
GLIMPSE & Random initialisation & 0.176 [0.102, 0.247] & 0.162 [0.090, 0.234]\\
\midrule
MOMENT & Unadapted & 0.175 [0.108, 0.242] & 0.160 [0.095, 0.227]\\
MOMENT & Adapted & 0.194 [0.127, 0.262] & 0.182 [0.116, 0.249]\\
\midrule
Moirai & Unadapted & 0.206 [0.140, 0.269] & 0.187 [0.124, 0.251]\\
Moirai & Adapted & 0.199 [0.136, 0.262] & 0.179 [0.117, 0.241]\\
Moirai & Adapted + pretrained top & 0.198 [0.132, 0.260] & 0.178 [0.114, 0.242]\\
\midrule
OBF & Unadapted & 0.140$^{*}$ [0.063, 0.216] & 0.120$^{*}$ [0.047, 0.195]\\
\midrule
Classical & 32 features & 0.188 [0.119, 0.255] & 0.174 [0.104, 0.243]\\
\bottomrule
\end{tabular*}
\caption{\textbf{Dual-oddball performance from resting gaze.} Frozen-encoder three-part
ridge readouts on 894 sessions from 893 participants, excluded from pretraining.
The Flanker folds and transfer protocol are reused
(Section~\ref{sec:supp-heldout-paradigm-transfer}); held-out predictions are pooled.
Partial $r$ removes a quadratic age trend. Bold: highest estimate. $^{*}$: differs
from full GLIMPSE at Holm-adjusted $p<0.05$ (13 centred two-sided paired comparisons
per column). Intervals are marginal 95\% participant-cluster intervals.}\label{tab:supp-dual-oddball-performance-transfer}
\end{table}

\FloatBarrier
\clearpage
\subsubsection{Age prediction from the full rest block}
\label{sec:supp-rest-age-models}
\begin{figure}[!htbp]\centering
\includegraphics[width=\linewidth]{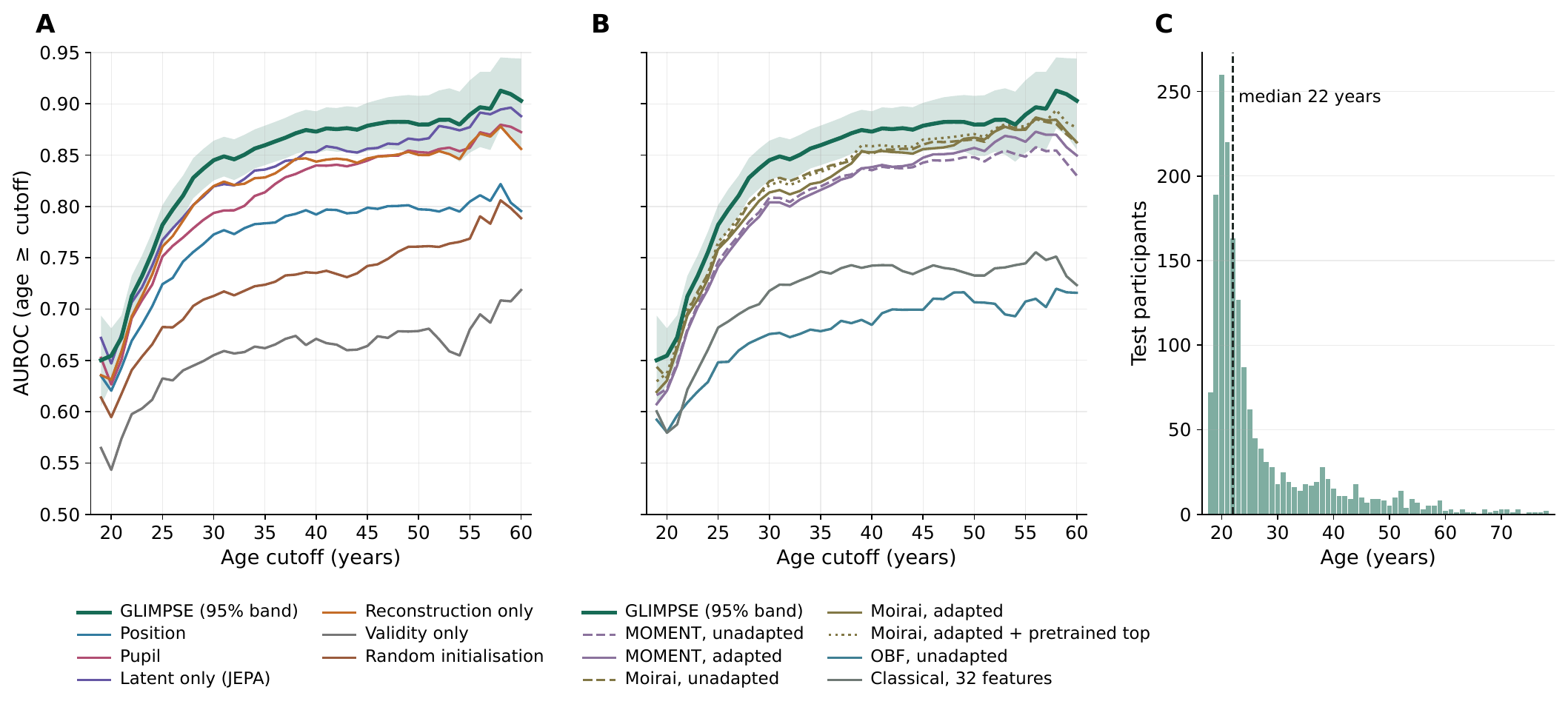}
\caption{\textbf{Age-cutoff classification.} Rest-age predictions from 7,262 sessions/1,727 participants serve without refitting as scores for whether observed age reaches each cutoff. (A,B) AUROC versus GLIMPSE variants and other models, weighting each participant equally. Cutoffs 19--60 require at least 30 participants per class; shading is GLIMPSE's pointwise 95\% participant-bootstrap interval (9,999 draws), without cutoff tests. (C) Participant ages (median 22). High cutoffs mainly separate a small older group from a young majority. Main-site AUROC is 0.813 at 30 and 0.884 at 50 years (6,818 sessions).}
\label{fig:supp-age-cutoff-auroc}
\end{figure}

The full-rest readout captures broad age differences ($r=0.604$, MAE 5.46 years;
Table~\ref{tab:supp-rest-age-models}), but this overall score does not describe
accuracy equally well across ages. Within narrow age bands, rank correlations
are modest and the all-ages model has larger absolute errors than a band-specific
constant, especially for older participants. The excess MAE is 2.76 [2.58, 2.95]
years at ages 18--24 and 16.00 [13.16, 18.83] years at ages 55 and over.
Across recordings below age 55, its MAE advantage over the corresponding
training-median predictor is unresolved (model minus constant: 0.13
[$-0.14$, 0.40] years; 9,999 paired participant-bootstrap draws).
Even ridges fitted within each band offer little absolute-error improvement over
that constant (Table~\ref{tab:supp-age-bands}). Figure~\ref{fig:supp-age-cutoff-auroc} shows a complementary use
of the same predictions: ranking people above or below an age threshold. Strong
cutoff discrimination can coexist with poor age calibration, particularly when
a small older group is compared with a predominantly young cohort.

\begingroup\footnotesize\setlength{\tabcolsep}{2pt}
\begin{longtable}{@{}@{\extracolsep{\fill}}>{\raggedright\arraybackslash}p{.13\linewidth}>{\raggedright\arraybackslash}p{.29\linewidth}>{\centering\arraybackslash}p{.27\linewidth}>{\centering\arraybackslash}p{.27\linewidth}@{}}
\caption{\textbf{Age prediction from resting gaze.} Three-part ridge readouts
(Section~\ref{sec:methods-rest-probes-behaviour-targets}) on 7,262 test recordings
from 1,727 participants. Bold: best estimate. $^{*}$: differs from full GLIMPSE at
Holm-adjusted $p<0.05$ (14 two-sided paired comparisons per column, including
supervised). Marginal 95\% intervals and tests use 9,999 participant-bootstrap draws.
The supervised encoder, trained from scratch on age, is frozen and evaluated with
GLIMPSE's ridge, validation selection and scoring protocol; its window predictions
are not averaged (Section~\ref{sec:methods-supervised-from-scratch}). Supervised
minus GLIMPSE differences are $-0.102$ [$-0.125$, $-0.079$] in $r$ and
+0.36 [0.23, 0.48] years in MAE (uncorrected 95\% intervals; Holm $p=0.003$ for
both). $^{\S}$: validation-selected variant (common conventions, Section~\ref{sec:supplement}).}\label{tab:supp-rest-age-models}\\
\toprule Model family & Model & Age $r$ [95\% CI] & MAE, years [95\% CI]\\\midrule\endfirsthead
\toprule Model family & Model & Age $r$ [95\% CI] & MAE, years [95\% CI]\\\midrule\endhead
GLIMPSE & Full & \textbf{0.604} [0.563, 0.643] & 5.46 [5.23, 5.69]\\
GLIMPSE & Position & 0.442$^{*}$ [0.402, 0.479] & 6.33$^{*}$ [6.07, 6.59]\\
GLIMPSE & Pupil & 0.535$^{*}$ [0.491, 0.574] & 5.79$^{*}$ [5.54, 6.05]\\
GLIMPSE & Latent only (JEPA) & 0.581$^{*}$ [0.537, 0.623] & \textbf{5.46} [5.21, 5.71]\\
GLIMPSE & Reconstruction only & 0.541$^{*}$ [0.500, 0.579] & 5.90$^{*}$ [5.66, 6.14]\\
GLIMPSE & Validity only & 0.284$^{*}$ [0.235, 0.332] & 7.02$^{*}$ [6.74, 7.30]\\
GLIMPSE & Random initialisation & 0.344$^{*}$ [0.307, 0.378] & 6.90$^{*}$ [6.63, 7.16]\\
\midrule
MOMENT & Unadapted & 0.484$^{*\S}$ [0.447, 0.518] & 6.24$^{*\S}$ [5.99, 6.48]\\
MOMENT & Adapted & 0.476$^{*}$ [0.440, 0.510] & 6.27$^{*}$ [6.03, 6.52]\\
\midrule
Moirai & Unadapted & 0.528$^{*}$ [0.490, 0.564] & 6.04$^{*}$ [5.80, 6.28]\\
Moirai & Adapted & 0.535$^{*}$ [0.494, 0.572] & 5.95$^{*}$ [5.71, 6.19]\\
Moirai & Adapted + pretrained top & 0.545$^{*\S}$ [0.505, 0.582] & 5.94$^{*\S}$ [5.71, 6.18]\\
\midrule
OBF & Unadapted & 0.282$^{*}$ [0.245, 0.319] & 7.03$^{*}$ [6.75, 7.30]\\
\midrule
Classical & 32 features & 0.358$^{*}$ [0.320, 0.397] & 6.72$^{*}$ [6.45, 6.99]\\
\midrule
Supervised & Same architecture trained on this label, then frozen & 0.502$^{*}$ [0.457, 0.543] & 5.82$^{*}$ [5.56, 6.07]\\
\bottomrule

\end{longtable}\endgroup

\begin{table}[p]\centering\small\setlength{\tabcolsep}{3pt}
\textbf{A. All-ages readout, evaluated within each band}\par\medskip
\begin{tabular*}{\linewidth}{@{\extracolsep{\fill}}lrrrc@{}}\toprule
Age band & Rec. / part. & Const. & MAE$_\mathrm{const}$ & Spearman $\rho$\\\midrule
18--24 & 4,940 / 1,118 & 21 & 1.37 & 0.084 [0.038, 0.129]\\
25--34 & 1,199 / 297 & 28 & 2.28 & 0.204 [0.108, 0.297]\\
35--44 & 644 / 169 & 39 & 2.32 & 0.221 [0.088, 0.343]\\
45--54 & 302 / 86 & 49 & 2.46 & 0.224 [0.023, 0.404]\\
55 and over & 177 / 61 & 60 & 5.20 & 0.260 [$-$0.035, 0.532]\\
Under 55 & 7,085 / 1,668 & 22 & 4.94 & 0.398 [0.360, 0.434]\\
All ages & 7,262 / 1,727 & 23 & 5.90 & 0.432 [0.394, 0.467]\\
\bottomrule\end{tabular*}
\par\bigskip
\textbf{B. Readouts fitted within each band}\par\medskip
\begin{tabular*}{\linewidth}{@{\extracolsep{\fill}}lcc@{}}\toprule
Age band & Spearman $\rho$ & MAE $-$ MAE$_\mathrm{const}$\\\midrule
18--24 & 0.107 [0.061, 0.151] & 0.01 [$-$0.01, 0.03]\\
25--34 & 0.154 [0.058, 0.243] & $-$0.00 [$-$0.08, 0.07]\\
35--44 & 0.098 [$-$0.026, 0.217] & 0.00 [$-$0.00, 0.01]\\
45--54 & 0.299 [0.132, 0.449] & $-$0.01 [$-$0.02, $-$0.00]\\
55 and over & 0.323 [0.087, 0.523] & 0.13 [$-$0.92, 1.11]\\
Under 55 & 0.405 [0.367, 0.442] & $-$0.15 [$-$0.38, 0.08]\\
\bottomrule\end{tabular*}
\caption{\textbf{Age prediction within age bands.} Test recordings grouped by true age. Panel A evaluates the all-ages readout; panel B evaluates readouts fitted separately within each band. All-ages readout: the ridge readout of full GLIMPSE used in the main text, scored within each band. Ridge fitted within the band: a separate ridge fitted and tuned on training and validation recordings of that band only; it assumes the band is known and asks whether there is age information within it. Const.: the band-constant predictor, the median training age of the band (23 years for all ages); MAE$_\mathrm{const}$: its mean absolute error in years. Brackets are 95\% participant-cluster bootstrap intervals (9,999 draws). Bands are of the age of each recording; ``Under 55'' keeps recordings made before age 55.}\label{tab:supp-age-bands}

\end{table}

\FloatBarrier

\subsubsection{Age prediction during tasks}\label{sec:supp-age-by-paradigm}
We asked whether gaze during cognitive tasks predicts age more accurately than
resting gaze. An attentive probe predicts age from one-minute task windows, and
we compared its recording-level predictions with the full-rest ridge readout on
the same recordings (Table~\ref{tab:supp-age-by-paradigm}). Task windows predict
age better than the full rest block for n-back, P100 VEP, Stroop and MOT
($\Delta r=0.08$--$0.21$); the MMST interval touches zero. The advantage is
unchanged when the recording's own task performance is partialled out of age and
prediction, so it is not explained by performance differences that track age.
To check that it does not simply reflect averaging predictions over more task windows, we
repeated the comparison, drawing one random task window per recording in each
bootstrap replicate: a single
task minute still exceeds full rest for Stroop ($\Delta r=0.173$ [0.116, 0.229])
and n-back (0.076 [0.035, 0.116]). These comparisons are exploratory.

The age probe uses the architecture and optimisation in
Section~\ref{sec:supp-task-stage-readouts}, with mean squared error on
training-standardised age and early stopping on loss. Fitting uses 30\% of each
training recording's windows, spanning rest and tasks. Predictions are averaged
across five seeds (42--46) and then across the task windows within each recording;
test windows are not subsampled except in the single-minute comparison.

\begin{table}[htbp]\centering\footnotesize\setlength{\tabcolsep}{3pt}
\begin{tabular*}{\linewidth}{@{\extracolsep{\fill}}lcccccc@{}}
\toprule
 & & \multicolumn{3}{c}{Age $r$ [95\% CI]} & & \\
\cmidrule(lr){3-5}
Task & Recordings & Task windows & Full rest & Task $-$ rest & \begin{tabular}[b]{@{}c@{}}Task $-$ rest,\\performance partialled\end{tabular} & \begin{tabular}[b]{@{}c@{}}Task MAE,\\years\end{tabular}\\\midrule
N-back & 1,555 & \begin{tabular}[t]{@{}c@{}}0.744\\{\scriptsize[0.707, 0.781]}\end{tabular} & \begin{tabular}[t]{@{}c@{}}0.622\\{\scriptsize[0.573, 0.665]}\end{tabular} & \begin{tabular}[t]{@{}c@{}}0.121$^{*}$\\{\scriptsize[0.091, 0.155]}\end{tabular} & \begin{tabular}[t]{@{}c@{}}0.123$^{*}$\\{\scriptsize[0.094, 0.158]}\end{tabular} & \begin{tabular}[t]{@{}c@{}}4.72\\{\scriptsize[4.45, 4.99]}\end{tabular}\\\addlinespace[3pt]
P100 VEP & 923 & \begin{tabular}[t]{@{}c@{}}0.639\\{\scriptsize[0.574, 0.692]}\end{tabular} & \begin{tabular}[t]{@{}c@{}}0.557\\{\scriptsize[0.494, 0.614]}\end{tabular} & \begin{tabular}[t]{@{}c@{}}0.082$^{*}$\\{\scriptsize[0.036, 0.130]}\end{tabular} & -- & \begin{tabular}[t]{@{}c@{}}4.86\\{\scriptsize[4.56, 5.19]}\end{tabular}\\\addlinespace[3pt]
Stroop & 1,167 & \begin{tabular}[t]{@{}c@{}}0.783\\{\scriptsize[0.745, 0.819]}\end{tabular} & \begin{tabular}[t]{@{}c@{}}0.573\\{\scriptsize[0.514, 0.626]}\end{tabular} & \begin{tabular}[t]{@{}c@{}}0.211$^{*}$\\{\scriptsize[0.165, 0.260]}\end{tabular} & \begin{tabular}[t]{@{}c@{}}0.227$^{*}$\\{\scriptsize[0.177, 0.277]}\end{tabular} & \begin{tabular}[t]{@{}c@{}}4.06\\{\scriptsize[3.83, 4.29]}\end{tabular}\\\addlinespace[3pt]
MOT & 884 & \begin{tabular}[t]{@{}c@{}}0.769\\{\scriptsize[0.674, 0.840]}\end{tabular} & \begin{tabular}[t]{@{}c@{}}0.672\\{\scriptsize[0.558, 0.757]}\end{tabular} & \begin{tabular}[t]{@{}c@{}}0.097$^{*}$\\{\scriptsize[0.052, 0.154]}\end{tabular} & \begin{tabular}[t]{@{}c@{}}0.099$^{*}$\\{\scriptsize[0.048, 0.152]}\end{tabular} & \begin{tabular}[t]{@{}c@{}}4.67\\{\scriptsize[4.35, 5.04]}\end{tabular}\\\addlinespace[3pt]
MMST & 320 & \begin{tabular}[t]{@{}c@{}}0.715\\{\scriptsize[0.589, 0.798]}\end{tabular} & \begin{tabular}[t]{@{}c@{}}0.645\\{\scriptsize[0.527, 0.728]}\end{tabular} & \begin{tabular}[t]{@{}c@{}}0.070\\{\scriptsize[0.000, 0.137]}\end{tabular} & \begin{tabular}[t]{@{}c@{}}0.072$^{*}$\\{\scriptsize[0.002, 0.137]}\end{tabular} & \begin{tabular}[t]{@{}c@{}}4.03\\{\scriptsize[3.59, 4.49]}\end{tabular}\\
\bottomrule\end{tabular*}
\caption{\textbf{Age prediction from task windows compared with full rest.} Test recordings with both task windows and a rest block. Task windows: the attentive GLIMPSE age probe applied to one-minute windows of the named task, predictions averaged over five probe seeds and then over the recording's windows. Full rest: the paper's three-part rest ridge readout (eyes open, instruction, eyes closed; Table~\ref{tab:supp-rest-age-models}) for the same recordings. Performance partialled: the recording's own task performance score is partialled out of both age and prediction before correlating (P100 VEP has no performance score). Brackets: 95\% participant-cluster bootstrap intervals (1,000 draws); differences are paired point estimates on the original test sample. $^{*}$: interval excludes zero (exploratory, uncorrected).}\label{tab:supp-age-by-paradigm}
\end{table}

\FloatBarrier

\subsubsection{Readout-encoder and preprocessing controls}
\label{sec:supp-readout-encoder-pupil-controls}
\paragraph{Readout encoder.}
To compare full GLIMPSE fairly with the reconstruction-only model, we checked
whether its advantage depends on using an exponential-moving-average (EMA)
encoder. The main GLIMPSE readouts use this teacher encoder, whereas the
reconstruction-only model has no EMA copy. We therefore repeated GLIMPSE's rest
readouts using its student encoder. The results are similar to the teacher
readouts, and the advantages over reconstruction-only training remain
(Table~\ref{tab:supp-student-encoder-rest}). Of these, only the age advantage
replicates across training seeds (Section~\ref{sec:supp-seed-replicates}).
\begin{table}[!htbp]
\centering\footnotesize
\begin{tabular}{@{}lccccc@{}}
\toprule
 & \multicolumn{2}{c}{GLIMPSE (full)} & Reconstruction & Student $-$ reconstruction & \\
Readout & Teacher & Student & only & only [95\% CI] & $p$ \\
\midrule
Age, $r$ & 0.604 & 0.602 & 0.541 & 0.061 [0.045, 0.077] & $\leq$0.0002 \\
Age, MAE (years) & 5.46 & 5.48 & 5.90 & $-$0.42 [$-$0.52, $-$0.32] & $\leq$0.0002 \\
Aggregated performance, $r$ & 0.480 & 0.481 & 0.450 & 0.030 [0.016, 0.045] & 0.0002 \\
Age-adjusted performance, $r$ & 0.393 & 0.394 & 0.365 & 0.029 [0.012, 0.046] & 0.0004 \\
\bottomrule
\end{tabular}
\caption{\textbf{Rest readouts from the student encoder.} The age and performance ridge
readouts of the full model, repeated on tokens from its student (context) encoder instead
of the teacher (EMA) encoder; same checkpoint, recordings, readout and scoring as
Tables~\ref{tab:supp-rest-age-models}
and~\ref{tab:supp-rest-aggregated-performance-models}. The reconstruction-only model has no
EMA copy. Differences are paired participant-bootstrap comparisons (9,999 draws) of the
student readout with reconstruction-only training; $p$-values are not corrected for
multiple comparisons. The student and teacher readouts were not compared by a paired test.}
\label{tab:supp-student-encoder-rest}
\end{table}

\paragraph{Preprocessing without task data.}
\label{sec:supp-task-isolated-preprocessing}
Whole-recording preprocessing can make rest inputs depend on later task samples.
We therefore tested a task-isolated preprocessing control that uses pre-task
eyes-open pupil statistics, rejection thresholds
fixed from 19 calibration recordings (18 training, one outside the split),
inter-eye offsets centred over the preceding ten seconds, and the last earlier
binocular offset to fill gaps. Pupil thresholds remain in mm before conversion
to eyes-open z units; seven-sample cleaning and resampling remain. Replacing task
data in three recordings changed only the last five raw samples before task
onset, at least 4.3 seconds after the evaluated rest input. This is a rest-block
control, not sample-by-sample causal processing throughout a task.

Task-isolated preprocessing requires an eyes-open interval and 600 valid raw pupil samples per eye;
111/7,541 manuscript-split test recordings (1.5\%) lack usable exports. Paired
cohorts contain 7,163 recordings for age, 4,482 for aggregated and 4,486 for
age-adjusted performance. Original quality/label filters remain, so eligibility
is not fully prospective. The full and reconstruction-only encoders remain frozen
at 100 epochs; ridges are refitted with the same labels, splits and validation
selection. Full GLIMPSE's age and aggregate correlations change by less than
0.003, but upcoming n-back falls by 0.042 (Holm $p=0.045$); only reconstruction-only
age improves significantly in correlation ($+0.020$, $p=0.005$).

\begin{table}[!htbp]
\centering\scriptsize\setlength{\tabcolsep}{3pt}
\begin{tabular}{@{}lrrrrrr@{}}
\toprule Readout & $n$ & Original & \begin{tabular}[t]{@{}c@{}}Task-\\isolated\end{tabular} & Difference [95\% CI] & $p$ & Holm $p$\\\midrule
\multicolumn{7}{l}{\textbf{Full GLIMPSE}}\\\midrule
Age, $r$ & 7,163 & 0.610 & 0.613 & $-0.003$ [$-0.013$, 0.007] & 0.574 & 1.000\\
Age, MAE (years) & 7,163 & 5.41 & 5.42 & $-0.01$ [$-0.07$, 0.05] & 0.744 & 0.744\\
Aggregated performance, $r$ & 4,482 & 0.486 & 0.485 & 0.001 [$-0.007$, 0.008] & 0.885 & 1.000\\
Age-adjusted performance, $r$ & 4,486 & 0.399 & 0.397 & 0.002 [$-0.006$, 0.009] & 0.686 & 1.000\\
Upcoming Stroop, $r$ & 864 & 0.496 & 0.495 & 0.001 [$-0.017$, 0.019] & 0.938 & 1.000\\
Upcoming MOT, $r$ & 670 & 0.364 & 0.342 & 0.022 [$-0.0003$, 0.044] & 0.051 & 0.355\\
Upcoming P3b, $r$ & 911 & 0.347 & 0.340 & 0.008 [$-0.011$, 0.027] & 0.437 & 1.000\\
Upcoming n-back, $r$ & 1,089 & 0.373 & 0.331 & 0.042 [0.013, 0.073] & 0.006 & 0.045\\
Upcoming MMST, $r$ & 234 & 0.209 & 0.186 & 0.023 [$-0.022$, 0.072] & 0.339 & 1.000\\
\midrule
\multicolumn{7}{l}{\textbf{Reconstruction only}}\\\midrule
Age, $r$ & 7,163 & 0.546 & 0.566 & $-0.020$ [$-0.030$, $-0.009$] & $<0.001$ & 0.005\\
Age, MAE (years) & 7,163 & 5.85 & 5.72 & 0.13 [0.07, 0.19] & $<0.001$ & $<0.001$\\
Aggregated performance, $r$ & 4,482 & 0.457 & 0.457 & 0.0001 [$-0.009$, 0.009] & 0.990 & 1.000\\
Age-adjusted performance, $r$ & 4,486 & 0.371 & 0.367 & 0.004 [$-0.006$, 0.014] & 0.467 & 1.000\\
Upcoming Stroop, $r$ & 864 & 0.466 & 0.450 & 0.016 [0.0003, 0.032] & 0.049 & 0.293\\
Upcoming MOT, $r$ & 670 & 0.378 & 0.354 & 0.024 [0.003, 0.044] & 0.029 & 0.200\\
Upcoming P3b, $r$ & 911 & 0.324 & 0.326 & $-0.003$ [$-0.019$, 0.014] & 0.749 & 1.000\\
Upcoming n-back, $r$ & 1,089 & 0.357 & 0.331 & 0.026 [$-0.008$, 0.059] & 0.141 & 0.707\\
Upcoming MMST, $r$ & 234 & 0.202 & 0.216 & $-0.014$ [$-0.074$, 0.046] & 0.634 & 1.000\\
\bottomrule\end{tabular}
\caption{\textbf{Rest readouts after preprocessing without task data.} The same frozen checkpoints are evaluated on inputs from the original whole-recording preprocessing and from task-isolated preprocessing. Differences are original minus task-isolated estimates. Performance ridges are refitted with the current manuscript labels on common training and validation recordings, then tested on common eligible recordings; age retains each preprocessing's eligible training/validation set and is scored on common test recordings. All four encoder/input combinations share the displayed test cohort. $n$ counts recordings; aggregate-target correlations weight each participant equally. Intervals use 9,999 paired participant-cluster draws. Tests are two-sided (two tails for age, centred for performance). Holm correction covers the eight correlation outcomes separately for each encoder; the two age-MAE preprocessing contrasts form a separate family. The encoders were trained on inputs from the original preprocessing and are unchanged. This is an inference-time sensitivity analysis, not an additive decomposition of predictive information.}\label{tab:supp-eo-pupil-normalisation}
\end{table}

These refitted comparisons test sensitivity to preprocessing; they do not
partition predictive information.

\paragraph{Absolute pupil information.}
Normalisation removes absolute pupil scale, which may itself carry age
information. Adding eight eyes-open pupil statistics (each eye's mean and
standard deviation in mm, and their logarithms) to the original features raised
age $r$ from 0.608 to 0.639 (difference 0.031 [0.022, 0.041], 9,999 paired draws).
Aggregated performance changed from 0.486 to 0.490 (0.004 [0.001, 0.007]) and
upcoming-task correlations by at most 0.006. This analysis uses its own eligible
cohort and indicates information in absolute pupil scale; it does not identify
which preprocessing operation accounts for changes under task-isolated preprocessing.
\FloatBarrier

\subsubsection{Results within the main recording site}
\label{sec:supp-main-site}
The main site's mean age is 24.9 years, versus 40.9 elsewhere. We refitted
and tuned ridges within this site using the original splits and metrics.
Performance changes little, whereas age correlation falls to 0.546 and MAE is
not clearly below the constant predictor (difference $-0.09$ [$-0.32$, $+0.15$]
years; Tables~\ref{tab:supp-main-site-rest}--\ref{tab:supp-main-site-upcoming}).
Full GLIMPSE exceeds reconstruction only for age, aggregated performance and
the age-adjusted target in this training run; only the age difference replicates
across training seeds (Section~\ref{sec:supp-seed-replicates}). Rescoring all-site fits gives similar
correlations (0.459 aggregated, 0.384 age-adjusted, 0.534 age).

\begin{table}[!htbp]\centering\small
\setlength{\tabcolsep}{3pt}
\begin{tabular}{@{}>{\raggedright\arraybackslash}p{.43\linewidth}ll@{}}\toprule
Readout & All sites & Main site only \\\midrule
Aggregated performance, $r$ & 0.480 [0.439, 0.519] & 0.459 [0.415, 0.500] \\
\quad sessions / participants & 4,541 / 1,223 & 4,301 / 1,168 \\
Age-adjusted aggregated performance, $r$ & 0.393 [0.349, 0.435] & 0.383 [0.338, 0.427] \\
\quad sessions / participants & 4,545 / 1,224 & 4,301 / 1,168 \\
Aggregated performance, full $-$ reconstruction only, $r$ & $+0.030$ [$+0.016$, $+0.044$] & $+0.022$ [$+0.008$, $+0.037$] \\
Age-adjusted, full $-$ reconstruction only, $r$ & $+0.029$ [$+0.012$, $+0.046$] & $+0.021$ [$+0.004$, $+0.038$] \\\midrule
Age, $r$ & 0.604 [0.563, 0.643] & 0.546 [0.500, 0.589] \\
Age, MAE (years) & 5.46 [5.23, 5.69] & 4.97 [4.74, 5.20] \\
Age, MAE of a constant predictor (years) & 5.90 [5.52, 6.30] & 5.05 [4.72, 5.40] \\
Age, full $-$ reconstruction only, $r$ & $+0.063$ [$+0.047$, $+0.079$] & $+0.058$ [$+0.039$, $+0.077$] \\
\quad recordings / participants & 7,262 / 1,727 & 6,818 / 1,555 \\
\bottomrule\end{tabular}
\caption{\textbf{Rest-block results within the main recording site.}
Ridges fitted, tuned and scored on all sites or main-site recordings.
Brackets: 95\% participant-cluster intervals (9,999 draws). The constant predictor
uses the training median age (23 years). Reconstruction-only contrasts are
uncorrected and from the main (seed-42) runs.}\label{tab:supp-main-site-rest}
\end{table}

\begin{table}[!htbp]\centering\small
\setlength{\tabcolsep}{2pt}
\begin{tabular}{@{}llllll@{}}\toprule
 & Main-site & \multicolumn{2}{c}{$r$} & \multicolumn{2}{c}{Age-partial $r$} \\
\cmidrule(lr){3-4}\cmidrule(lr){5-6}
Task & recordings & All sites & Main site only & All sites & Main site only \\\midrule
Stroop & 835 of 876 & 0.496 [0.442, 0.548] & 0.475 [0.418, 0.531] & 0.373 [0.312, 0.431] & 0.366 [0.306, 0.426] \\
MOT & 631 of 677 & 0.362 [0.291, 0.426] & 0.326 [0.250, 0.399] & 0.279 [0.203, 0.354] & 0.269 [0.186, 0.346] \\
P3b & 878 of 920 & 0.340 [0.281, 0.396] & 0.311 [0.249, 0.371] & 0.256 [0.195, 0.316] & 0.248 [0.184, 0.310] \\
N-back & 1,066 of 1,103 & 0.366 [0.312, 0.419] & 0.357 [0.303, 0.412] & 0.332 [0.277, 0.385] & 0.325 [0.270, 0.380] \\
MMST & 217 of 239 & 0.225 [0.111, 0.335] & 0.180 [0.066, 0.295] & 0.221 [0.104, 0.335] & 0.173 [0.061, 0.292] \\
\bottomrule\end{tabular}
\caption{\textbf{Upcoming-task performance within the main recording site.}
Same fitting and uncertainty conventions as Table~\ref{tab:supp-main-site-rest}.
Age-partial $r$ removes a quadratic age trend from predictions and targets.}\label{tab:supp-main-site-upcoming}
\end{table}

\paragraph{Recording covariates.}
Glasses, time of day and recording order alone predict aggregate performance
($r=0.122$ [0.070, 0.174]) but add nothing to age. Removing these covariates from
predictions and targets leaves $r=0.469$ [0.428, 0.508] for aggregate and
0.389 [0.344, 0.431] for age-adjusted performance. The three covariates are available for every test recording; their readout is fitted on training recordings using the same scoring protocol as the rest readouts.

\subsubsection{Training-seed replicates of the objective comparison}
\label{sec:supp-seed-replicates}
To validate the differences between GLIMPSE and reconstruction-only training, we
trained both objectives twice more (seeds 43 and 44) with the same settings and 100 epochs (Methods), and repeated the
rest readouts with the same ridge readouts, recordings and scoring
(Table~\ref{tab:supp-seed-replicates}). The age advantage replicates in every seed;
aggregated and age-adjusted performance and the upcoming tasks are similar under
both objectives.
\begin{table}[!htbp]
\centering\footnotesize
\setlength{\tabcolsep}{3pt}
\begin{tabular}{@{}lccccc@{}}
\toprule
 & \multicolumn{3}{c}{Training seed} & Mean across seeds & Holm \\
Readout & 42 (main) & 43 & 44 & [95\% CI] & $p$ \\
\midrule
Age, $r$ & 0.604 / 0.541 & 0.599 / 0.539 & 0.595 / 0.535 & 0.600 / 0.538 & \\
\quad difference & $+$0.063 & $+$0.060 & $+$0.060 & $+$0.061 [$+$0.046, $+$0.075] & $\leq$0.001 \\\addlinespace
Age, MAE (years) & 5.46 / 5.90 & 5.49 / 5.86 & 5.51 / 5.90 & 5.49 / 5.88 & \\
\quad difference & $-$0.44 & $-$0.37 & $-$0.38 & $-$0.40 [$-$0.48, $-$0.31] & $\leq$0.001 \\\addlinespace
Aggregated performance, $r$ & 0.480 / 0.450 & 0.460 / 0.457 & 0.464 / 0.461 & 0.468 / 0.456 & \\
\quad difference & $+$0.030 & $+$0.003 & $+$0.004 & $+$0.012 [$+$0.002, $+$0.023] & 0.04 \\\addlinespace
Age-adjusted performance, $r$ & 0.393 / 0.365 & 0.368 / 0.373 & 0.374 / 0.376 & 0.378 / 0.371 & \\
\quad difference & $+$0.029 & $-$0.006 & $-$0.002 & $+$0.007 [$-$0.004, $+$0.018] & 0.33 \\\addlinespace
Upcoming Stroop, $r$ & 0.496 / 0.467 & 0.469 / 0.474 & 0.491 / 0.485 & 0.486 / 0.475 & \\
\quad difference & $+$0.029 & $-$0.005 & $+$0.007 & $+$0.010 [$-$0.013, $+$0.033] & 1.00 \\\addlinespace
Upcoming MOT, $r$ & 0.362 / 0.373 & 0.372 / 0.390 & 0.346 / 0.378 & 0.360 / 0.380 & \\
\quad difference & $-$0.011 & $-$0.018 & $-$0.033 & $-$0.020 [$-$0.046, $+$0.004] & 0.31 \\\addlinespace
Upcoming P3b, $r$ & 0.340 / 0.319 & 0.306 / 0.329 & 0.324 / 0.327 & 0.323 / 0.325 & \\
\quad difference & $+$0.021 & $-$0.023 & $-$0.003 & $-$0.002 [$-$0.023, $+$0.019] & 1.00 \\\addlinespace
Upcoming n-back, $r$ & 0.366 / 0.347 & 0.360 / 0.330 & 0.363 / 0.346 & 0.363 / 0.341 & \\
\quad difference & $+$0.019 & $+$0.029 & $+$0.017 & $+$0.022 [$+$0.003, $+$0.041] & 0.08 \\\addlinespace
Upcoming MMST, $r$ & 0.225 / 0.216 & 0.134 / 0.185 & 0.162 / 0.204 & 0.174 / 0.202 & \\
\quad difference & $+$0.009 & $-$0.050 & $-$0.042 & $-$0.028 [$-$0.097, $+$0.045] & 1.00 \\
\bottomrule
\end{tabular}
\caption{\textbf{Full GLIMPSE versus reconstruction-only training across training seeds.}
Test-set values (full / reconstruction only) and differences (full minus
reconstruction only; lower MAE is better) for the three-part rest ridge readouts, each
seed's full model paired with the reconstruction-only model of the same seed. Seed 42 is the main run reported
elsewhere. Readouts, recordings and resampling follow
Tables~\ref{tab:supp-rest-age-models}, \ref{tab:supp-rest-aggregated-performance-models}
and~\ref{tab:supp-upcoming-task-performance}: age by participant bootstrap
(two-sided), performance by $1/n_p$-weighted cluster bootstrap (one-sided), upcoming
tasks by participant-cluster bootstrap (centred two-sided); 9,999 draws each. The mean
column averages the three seeds' values and, for differences, the three per-seed
differences within each draw; its interval resamples
participants only and treats the seeds as fixed, so it does not capture variation
between training runs. Holm correction is over the four contrasts (three seeds and
mean) of each readout.}
\label{tab:supp-seed-replicates}
\end{table}
\FloatBarrier

\subsubsection{Consistency across recordings and dependence on the scored task}
\label{sec:supp-prediction-agreement}
\paragraph{Consistency across recordings.}
We first asked whether separate rest recordings from the same participant give
similar predictions. A one-way random-effects ICC(1), using participants with at least two recordings, unbalanced groups and counting each recording once,
is 0.745 [0.722, 0.766] for aggregate performance (1,207 participants; 4,525 recordings),
0.680 [0.654, 0.703] for age-adjusted performance (1,208) and
0.782 [0.757, 0.802] for age (1,624). Almost all recordings are from one day,
so this measures within-visit agreement. Averaging predictions by participant
raises the respective correlations to 0.530, 0.447 and 0.665; the aggregate gain is 0.050 [0.045, 0.054].

\paragraph{Dependence on the scored recording's task.}
We next asked whether the association depends on including the immediately
following task in the participant's aggregate label. For 84\% of recordings,
the aggregate label includes that session's task.
Excluding those task data while retaining the original reference and gates leaves
4,129 recordings/1,201 participants; the unchanged predictions correlate at
0.440 [0.398, 0.480] versus 0.469 [0.426, 0.510] with the original labels on the same subset ($\Delta r=-0.029$
[$-0.035$, $-0.022$]). Age-adjusted performance similarly falls from 0.379 [0.334, 0.423] to
0.351 [0.307, 0.393] (4,133 recordings; $-0.028$ [$-0.036$, $-0.021$]). Intervals use 2,000
participant draws (performance seed 42, age seed 0). Thus, associations remain
when the scored recording's own task is excluded, although both estimates decrease.

\subsubsection{Behavioural associations of age-prediction residuals}
\label{sec:supp-age-gap-associations}
We screened 20 behavioural targets for associations with age-readout residuals.
To account for compressed predictions, the gaze-age gap is
\begin{equation}
 g_i=\widehat a_i-(\widehat\alpha_{-k(i)}+\widehat\beta_{-k(i)}a_i),
\end{equation}
where $a_i$ is chronological age. Five-fold trend fits exclude participant $i$'s
fold and weight recordings by $1/n_p$. Positive gaps indicate older-looking gaze
relative to that age's expected prediction; behaviour does not enter the definition.

The cohort contains 5,567 test recordings from 1,335 participants. We average gap
and behaviour within participants for targets with at least 50 recordings
(13 participant-level and seven recording-level scores). Each of 9,999
participant-bootstrap draws refits the trends. The centred two-sided test uses
\[
p=\frac{1+\sum_{b=1}^{B}\mathbf{1}(|r_b^*-r|\geq |r|)}{B+1},\qquad B=9{,}999.
\]
Here $r_b^*$ denotes the bootstrap correlation with the age trends refitted.
Benjamini--Hochberg correction covers 20 targets and gives the adjusted values $q$; uncertainty conditions on the
age readout and fixed folds.

Table~\ref{tab:supp-age-gap-all-targets} reports the complete screen.
Six corrected associations are significant, all negative: higher-than-expected
age predictions accompany lower aggregated performance ($r=-0.112$ [$-0.173$,
$-0.054$], 1,232 participants, $q=0.0013$) and lower Stroop performance, the largest
association ($r=-0.159$ [$-0.230$, $-0.087$], 912 participants, $q=0.0010$).
The remaining significant targets are age-adjusted aggregated performance,
participant-level dual-oddball performance, and the recording-level n-back and
Stroop scores averaged within participant. These small exploratory associations explain at most about 3\% of score variance;
they do not establish biological age, clinical impairment or causation.

\begin{table}[!htbp]\centering\small\setlength{\tabcolsep}{4pt}
\caption{\textbf{Complete exploratory screen of age-prediction residuals.}
All 20 targets, including non-significant results. Every correlation uses one
mean gap and one mean score per participant. The groups distinguish targets
originally defined across a participant's recordings from those defined for
individual task recordings; both are analysed at participant level. Brackets
are 95\% intervals from 9,999 participant-bootstrap draws with age trends
refitted. $q$ is the Benjamini--Hochberg-adjusted value across these 20 tests;
six are below 0.05.}
\label{tab:supp-age-gap-all-targets}
\begin{tabular*}{\linewidth}{@{\extracolsep{\fill}}>{\raggedright\arraybackslash}p{.40\linewidth}rcc@{}}
\toprule Target & Participants & Pearson $r$ [95\% CI] & $q$\\\midrule
\multicolumn{4}{@{}l}{\textit{Participant-level target definitions}}\\
Aggregated performance & 1,232 & $-0.112 \; [-0.173, -0.054]$ & 0.0013\\
Age-adjusted aggregated performance & 1,232 & $-0.124 \; [-0.184, -0.065]$ & 0.0010\\
Working memory & 1,242 & $-0.056 \; [-0.110, -0.002]$ & 0.0818\\
Speed over accuracy style & 1,327 & $-0.008 \; [-0.062, 0.049]$ & 0.7858\\
Load resilience & 1,242 & $-0.013 \; [-0.070, 0.045]$ & 0.7313\\
Stress resilience & 249 & $-0.030 \; [-0.176, 0.116]$ & 0.7313\\
N-back performance & 1,242 & $-0.056 \; [-0.110, -0.004]$ & 0.0800\\
MOT performance & 706 & $-0.099 \; [-0.186, -0.013]$ & 0.0665\\
MMST performance & 251 & $-0.044 \; [-0.165, 0.071]$ & 0.5892\\
Flanker performance & 913 & $-0.062 \; [-0.134, 0.008]$ & 0.1520\\
Stroop performance & 912 & $-0.159 \; [-0.230, -0.087]$ & 0.0010\\
P3b response speed & 962 & $-0.074 \; [-0.147, -0.003]$ & 0.0818\\
Dual-oddball performance & 912 & $-0.108 \; [-0.187, -0.030]$ & 0.0237\\
\addlinespace
\multicolumn{4}{@{}l}{\textit{Recording-level target definitions, averaged within participant}}\\
N-back performance & 1,184 & $-0.080 \; [-0.137, -0.024]$ & 0.0192\\
MOT performance & 675 & $-0.074 \; [-0.162, 0.014]$ & 0.1638\\
MMST performance & 241 & $-0.026 \; [-0.146, 0.087]$ & 0.7313\\
Flanker performance & 866 & $-0.032 \; [-0.107, 0.039]$ & 0.5169\\
Stroop performance & 874 & $-0.119 \; [-0.198, -0.037]$ & 0.0192\\
P3b response speed & 915 & $-0.089 \; [-0.162, -0.013]$ & 0.0531\\
Dual-oddball performance & 865 & $-0.064 \; [-0.146, 0.014]$ & 0.1734\\
\addlinespace
\bottomrule\end{tabular*}\end{table}

\FloatBarrier

\FloatBarrier
\clearpage
\subsection{Tokenizer and reconstruction objective}
\label{sec:supp-model-components-visualisations}
These schematics distinguish naturally missing samples from artificial training
masks, and show how signal reconstruction and validity prediction contribute to
the objective in Section~\ref{sec:methods-architecture-pretraining}.

\begin{figure}[!htbp]\centering
\includegraphics[width=\linewidth,height=0.29\textheight,keepaspectratio]{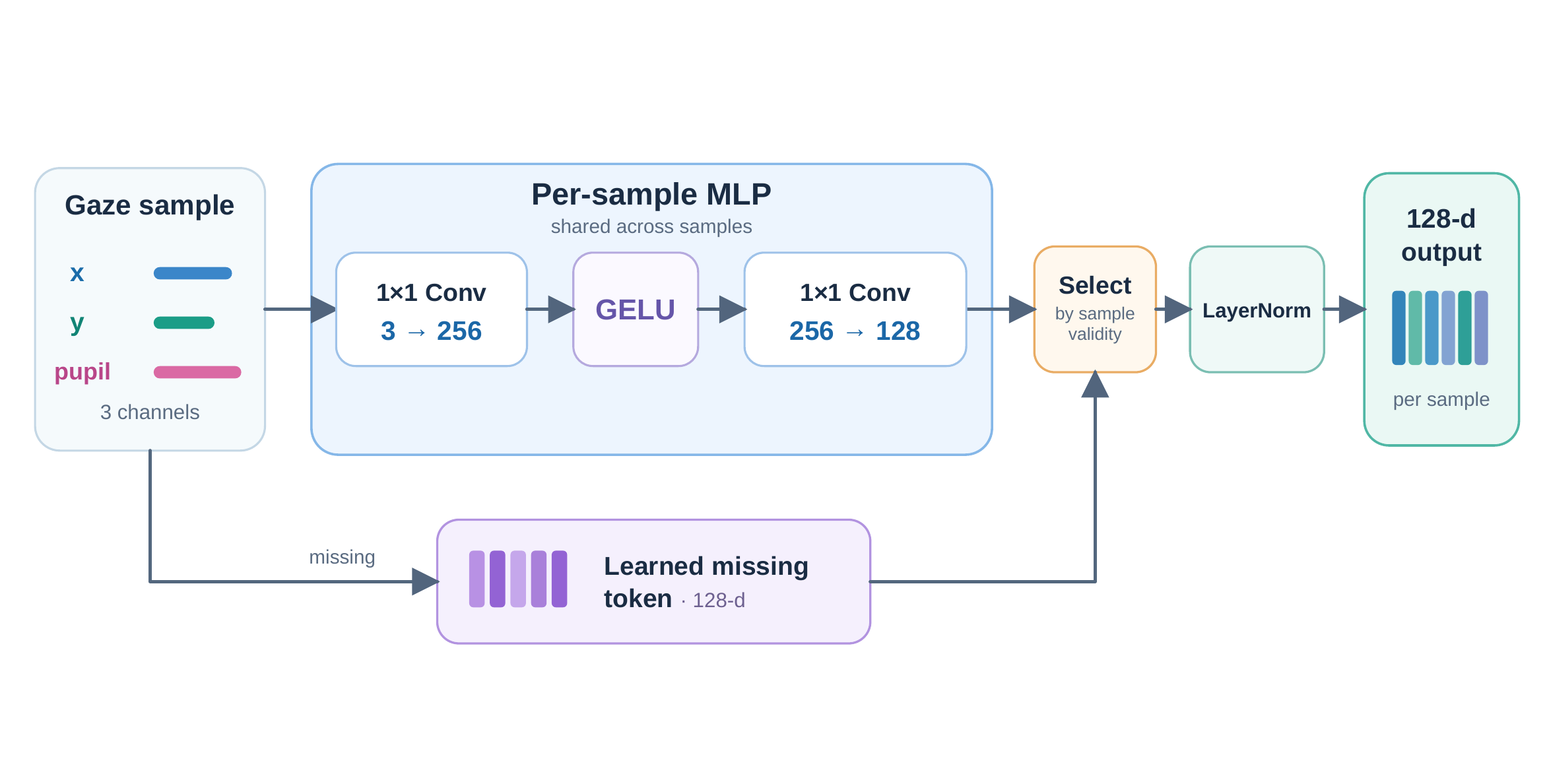}
\caption{\textbf{Per-sample gaze tokenizer.}
Valid horizontal gaze, vertical gaze, and pupil values pass through two
pointwise convolutions with a GELU activation between them, equivalent to an MLP
applied independently to each sample, to produce a 128-dimensional feature vector. For a
missing sample, a learned 128-dimensional token replaces that feature vector
before LayerNorm. This missing-sample token is distinct from the artificial
input-mask token used only in pretraining.}\label{fig:supp-sample-tokenizer}\end{figure}
\begin{figure}[!htbp]\centering
\includegraphics[width=\linewidth,height=0.29\textheight,keepaspectratio]{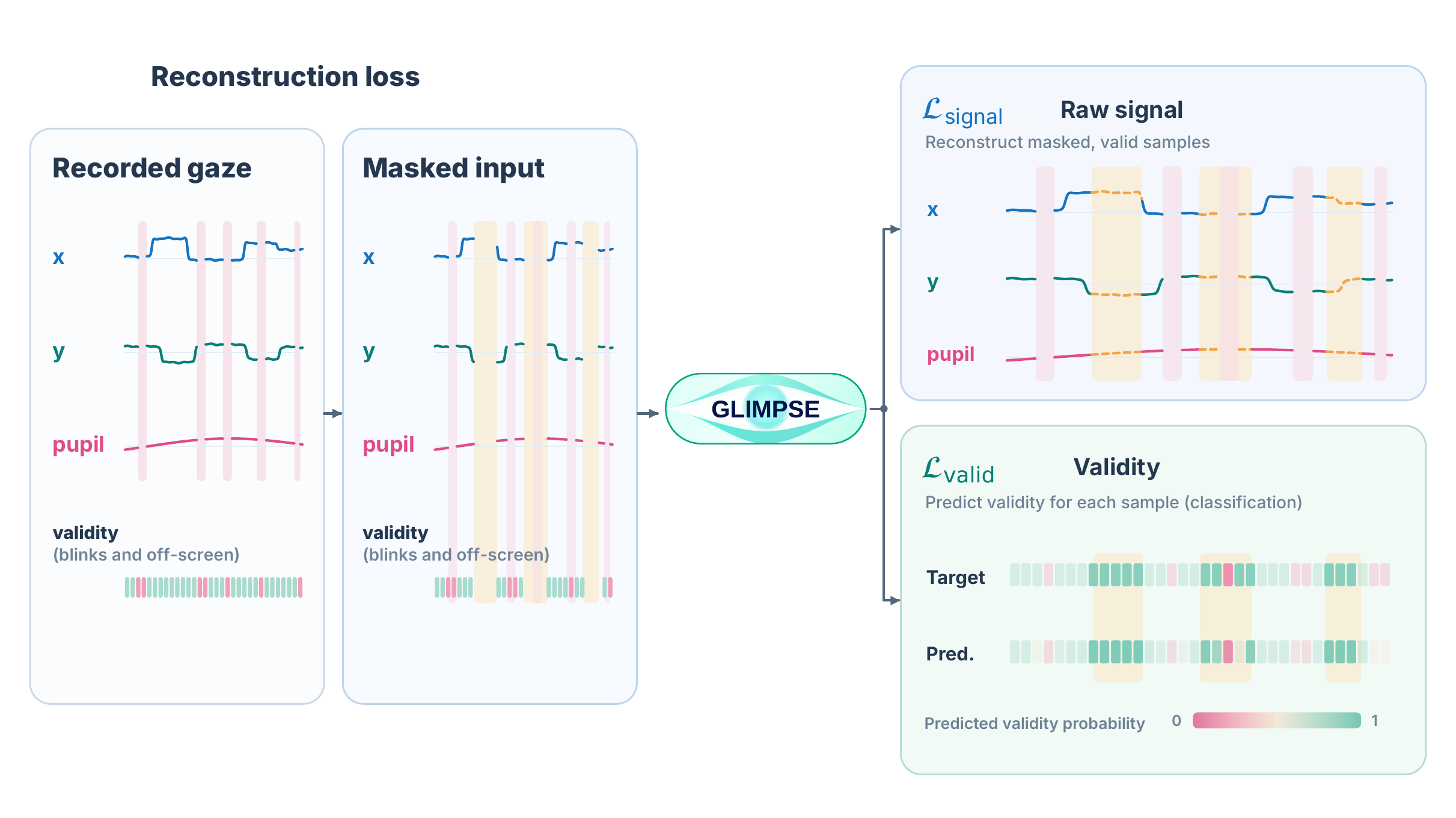}
\caption{\textbf{Signal and validity reconstruction
losses.}
The same artificial mask selects the positions scored by both heads.
$\mathcal{L}_{\mathrm{signal}}$ uses mean squared error only where masked samples
were originally recorded; $\mathcal{L}_{\mathrm{valid}}$ uses class-weighted
binary cross-entropy on all masked samples, including originally missing
samples. Both enter the training objective, weighted as in
Eq.~\eqref{eq:objective}. The traces and predictions are
schematic.}\label{fig:supp-reconstruction-losses}\end{figure}

\FloatBarrier

\subsection{Statistical design and correction families}
\label{sec:supp-significance-tests}
Table~\ref{tab:supp-statistics-summary} combines the scoring units, bootstrap sizes
and correction families. All resampling is by participant, retaining their
recordings and trials. Families include non-significant and unplotted comparisons;
a result shown in both a table and a figure is counted once. Complete per-figure
sample sizes and raw and Holm-adjusted paired $p$ values are provided in Table~\ref{tab:supp-figure-tests}.

\paragraph{Rest-block comparison families.}
For Section~\ref{sec:supp-rest-decomposition}, EO, I and EC denote eyes-open,
instruction-centred and eyes-closed embeddings; S5 encodes only the five
instruction seconds. L, V and M denote explicit closure features, explicit
validity features and the learned validity-only embedding; $+$ denotes
concatenation. Family D contains six comparisons: I versus EO; EO+I versus EO;
the full block versus EO+I; S5 versus EO; EO+S5 versus EO; and EO+I versus EO+S5.
Family P contains seven: EO+I versus each of EO, EO+L, EO+L+V and EO+L+V+M;
EO+I+L+V+M versus each of EO+L+V+M and EO+I; and EO+S5+L+V+M versus EO+L+V+M.
Holm correction is applied separately within each family, outcome and metric,
including comparisons not displayed. Paired tests use 9,999 shared
participant-bootstrap draws: twice the smaller tail probability for aggregate
performance and age, and centred two-sided tests for upcoming-task performance.
Intervals are marginal 95\% intervals. These exploratory families were specified
before these fits but after earlier test-set analyses; correction does not
account for that reuse.

\begingroup\footnotesize\setlength{\tabcolsep}{3pt}
\begin{longtable}{@{}>{\raggedright\arraybackslash}p{.25\linewidth}>{\raggedright\arraybackslash}p{.15\linewidth}r>{\raggedright\arraybackslash}p{.48\linewidth}@{}}
\caption{\textbf{Statistical design and multiple-comparison families.} All draws resample participants, retaining their recordings, windows and trials together. Tests are paired and two-sided unless indicated. Holm comparisons are full GLIMPSE versus each other model, separately per stated outcome/metric; named contrasts compare input/objective variants. Correlation intervals are marginal. These families do not form one paper-wide test.}\label{tab:supp-statistics-summary}\label{tab:supp-multiplicity-families}\\
\toprule Analysis & Scored unit & Draws & Correction and scope\\\midrule\endfirsthead
\toprule Analysis & Scored unit & Draws & Correction and scope\\\midrule\endhead
Paradigm and stages & 60-s window & 2,000 & Holm: 32 input/objective comparisons (8 variants; paradigm and 3 stage outcomes); 28 other-model comparisons (5 generic variants, OBF and random initialisation on paradigm/stages); 4 classical comparisons.\\
Stage preference and direct performance & Recording, participant-averaged & 2,000 & Intervals only; the two readouts are not tested against each other.\\
N-back decoding & Trial, within condition & 2,000 & Holm: 14 per metric; separate families of 2 named, 2 matched-classical and 4 off-screen contrasts.\\
N-back prediction & Trial & 2,000 & Holm: 15 per metric; 1 named contrast.\\
Stroop/Flanker responses & Trial; pooled folds for Flanker & 2,000 & Holm: 14 per metric in 12 families (3 outcomes, pooled/within-session, 2 tasks).\\
Response-history controls & Trial & 2,000 & Holm: 14. GLIMPSE versus history and n-back decoded history versus GLIMPSE are two-sided; adding GLIMPSE to the matched history stack uses six one-sided improvement tests.\\
Rest aggregate/age-adjusted performance and age & Recording$^{a}$ & 9,999 & Holm: 14 per metric, including supervised encoders, in 6 families (raw/age-partial $r$ for both performance targets; age $r$/MAE); separate 3-contrast named families per applicable readout/metric.\\
Rest decomposition/closure controls & Recording$^{a}$ & 9,999 & Holm: 6 D or 7 P contrasts per outcome/metric, defined in Section~\ref{sec:supp-significance-tests}. Two-tail tests, centred for upcoming tasks. Prior test-set reuse is not covered.\\
Upcoming-task and held-out-task performance & Recording; pooled participant folds for transfer & 9,999 & Holm: 13 per task/metric in 14 families; centred tests. Fold-selected MOMENT/Moirai transfer comparisons: 2 per held-out task.\\
Task-isolated preprocessing & Recording$^{a}$ & 9,999 & Holm: 8 correlation changes per encoder and 2 age-MAE changes (3 families); centred for performance.\\
Age within/between bands & Recording & 9,999 & Marginal intervals for age-band scores and paired MAE differences from the training-median predictor (Section~\ref{sec:supp-rest-age-models}; Table~\ref{tab:supp-age-bands}).\\
Age by paradigm & Recording & 1,000 & Exploratory, uncorrected intervals; predictions averaged over 5 attentive-probe seeds. Other attentive readouts use one fit; ridges are deterministic.\\
Gaze-age gap and behaviour & Participant & 9,999 & BH across 20 exploratory targets; centred two-sided tests.\\
Main-site/student controls & As corresponding primary readout & 9,999 & Marginal intervals and uncorrected paired contrasts.\\
Agreement and own-task exclusion & Recording$^{a}$ & 2,000 & Marginal participant-cluster intervals.\\
\bottomrule
\multicolumn{4}{@{}p{\linewidth}@{}}{$^{a}$Aggregate and age-adjusted performance weight each participant equally; age and upcoming-task readouts weight recordings equally.}\end{longtable}\endgroup

\clearpage
\begingroup\scriptsize\setlength{\tabcolsep}{3pt}
\begin{longtable}{@{}l>{\raggedright\arraybackslash}p{.22\linewidth}>{\raggedright\arraybackslash}p{.29\linewidth}rrrcc@{}}
\caption{\textbf{Detailed figure comparisons.} One row per figure comparison, including non-significant results. Figure numbers refer to the main paper or this supplement (S prefix). $n$ counts recordings (rec.) or rest sessions (sess.); every bootstrap resamples participants. $p$ is the raw paired-bootstrap probability and $p_{\mathrm{adj}}$ its Holm-adjusted value within the declared family (Table~\ref{tab:supp-multiplicity-families}). Tests are two-sided except marked one-sided tests of adding GLIMPSE to response history. Values use two significant digits; reporting bounds follow Methods (Section~\ref{sec:methods-multiple-comparisons}) and are rounded up. Marks: * adjusted $p$ or $q<0.05$; -- not significant.}\label{tab:supp-figure-tests}\\
\toprule Figure & Outcome & Comparison & $n$ & $p$ & $p_{\mathrm{adj}}$ & Corr. & Mark\\\midrule\endfirsthead
\toprule Figure & Outcome & Comparison & $n$ & $p$ & $p_{\mathrm{adj}}$ & Corr. & Mark\\\midrule\endhead
\ref{fig:task-stage-classification-and-performance}C & Paradigm (six classes) & GLIMPSE vs. MOMENT unadapted & 7,405 rec. & $\leq$0.001 & $\leq$0.028 & Holm & *\\
\ref{fig:task-stage-classification-and-performance}C & Paradigm (six classes) & GLIMPSE vs. Moirai unadapted & 7,405 rec. & $\leq$0.001 & $\leq$0.028 & Holm & *\\
\ref{fig:task-stage-classification-and-performance}C & Paradigm (six classes) & GLIMPSE vs. Classical features & 7,405 rec. & $\leq$0.001 & $\leq$0.004 & Holm & *\\
\ref{fig:task-stage-classification-and-performance}C & N-back stage & GLIMPSE vs. MOMENT unadapted & 1,555 rec. & $\leq$0.001 & $\leq$0.028 & Holm & *\\
\ref{fig:task-stage-classification-and-performance}C & N-back stage & GLIMPSE vs. Moirai adapted + pretrained top & 1,555 rec. & $\leq$0.001 & $\leq$0.028 & Holm & *\\
\ref{fig:task-stage-classification-and-performance}C & N-back stage & GLIMPSE vs. Classical features & 1,555 rec. & $\leq$0.001 & $\leq$0.004 & Holm & *\\
\ref{fig:task-stage-classification-and-performance}C & MMST stage & GLIMPSE vs. MOMENT adapted & 320 rec. & $\leq$0.001 & $\leq$0.028 & Holm & *\\
\ref{fig:task-stage-classification-and-performance}C & MMST stage & GLIMPSE vs. Moirai adapted + pretrained top & 320 rec. & $\leq$0.001 & $\leq$0.028 & Holm & *\\
\ref{fig:task-stage-classification-and-performance}C & MMST stage & GLIMPSE vs. Classical features & 320 rec. & $\leq$0.001 & $\leq$0.004 & Holm & *\\
\ref{fig:task-stage-classification-and-performance}C & MOT stage & GLIMPSE vs. MOMENT adapted & 884 rec. & $\leq$0.001 & $\leq$0.028 & Holm & *\\
\ref{fig:task-stage-classification-and-performance}C & MOT stage & GLIMPSE vs. Moirai unadapted & 884 rec. & $\leq$0.001 & $\leq$0.028 & Holm & *\\
\ref{fig:task-stage-classification-and-performance}C & MOT stage & GLIMPSE vs. Classical features & 884 rec. & $\leq$0.001 & $\leq$0.004 & Holm & *\\
\midrule
\ref{fig:nback-response-decoding}C & N-back decoding, pooled AUROC & GLIMPSE pupil vs. GLIMPSE position & 1,441 rec. & $\leq$0.001 & $\leq$0.002 & Holm & *\\
\ref{fig:nback-response-decoding}C & N-back decoding, pooled AUROC & GLIMPSE vs. GLIMPSE position & 1,441 rec. & $\leq$0.001 & $\leq$0.014 & Holm & *\\
\ref{fig:nback-response-decoding}C & N-back decoding, pooled AUROC & GLIMPSE vs. GLIMPSE pupil & 1,441 rec. & $\leq$0.001 & $\leq$0.014 & Holm & *\\
\ref{fig:nback-response-decoding}C & N-back decoding, pooled AUROC & GLIMPSE vs. 3 binned traces & 1,441 rec. & $\leq$0.001 & $\leq$0.002 & Holm & *\\
\ref{fig:nback-response-decoding}C & N-back decoding, pooled AUROC & GLIMPSE vs. MOMENT adapted & 1,441 rec. & $\leq$0.001 & $\leq$0.014 & Holm & *\\
\ref{fig:nback-response-decoding}C & N-back decoding, pooled AUROC & GLIMPSE vs. Moirai adapted + pretrained top & 1,441 rec. & $\leq$0.001 & $\leq$0.014 & Holm & *\\
\ref{fig:nback-response-decoding}D & N-back decoding, within-session AUC & GLIMPSE pupil vs. GLIMPSE position & 1,441 rec. & $\leq$0.001 & $\leq$0.002 & Holm & *\\
\ref{fig:nback-response-decoding}D & N-back decoding, within-session AUC & GLIMPSE vs. GLIMPSE position & 1,441 rec. & $\leq$0.001 & $\leq$0.014 & Holm & *\\
\ref{fig:nback-response-decoding}D & N-back decoding, within-session AUC & GLIMPSE vs. GLIMPSE pupil & 1,441 rec. & $\leq$0.001 & $\leq$0.014 & Holm & *\\
\ref{fig:nback-response-decoding}D & N-back decoding, within-session AUC & GLIMPSE vs. 3 binned traces & 1,441 rec. & $\leq$0.001 & $\leq$0.002 & Holm & *\\
\ref{fig:nback-response-decoding}D & N-back decoding, within-session AUC & GLIMPSE vs. MOMENT adapted & 1,441 rec. & $\leq$0.001 & $\leq$0.014 & Holm & *\\
\ref{fig:nback-response-decoding}D & N-back decoding, within-session AUC & GLIMPSE vs. Moirai adapted + pretrained top & 1,441 rec. & $\leq$0.001 & $\leq$0.014 & Holm & *\\
\midrule
\ref{fig:supp-prestimulus-response-prediction}A & N-back prediction, across sessions & GLIMPSE vs. Response history (no gaze) & 1,441 rec. & $\leq$0.001 & $\leq$0.012 & Holm & *\\
\ref{fig:supp-prestimulus-response-prediction}A & N-back prediction, across sessions & Response history + GLIMPSE vs. Response history (no gaze) (one-sided) & 1,441 rec. & $\leq$0.0005 & $\leq$0.007 & Holm & *\\
\ref{fig:supp-prestimulus-response-prediction}A & N-back prediction, across sessions & Decoded response history vs. GLIMPSE & 1,441 rec. & $\leq$0.001 & $\leq$0.012 & Holm & *\\
\ref{fig:supp-prestimulus-response-prediction}A & Stroop prediction, across sessions & GLIMPSE vs. Response history (no gaze) & 658 rec. & $\leq$0.001 & $\leq$0.012 & Holm & *\\
\ref{fig:supp-prestimulus-response-prediction}A & Stroop prediction, across sessions & Response history + GLIMPSE vs. Response history (no gaze) (one-sided) & 658 rec. & $\leq$0.0005 & $\leq$0.007 & Holm & *\\
\ref{fig:supp-prestimulus-response-prediction}A & Flanker prediction, across sessions & GLIMPSE vs. Response history (no gaze) & 793 rec. & $\leq$0.001 & $\leq$0.012 & Holm & *\\
\ref{fig:supp-prestimulus-response-prediction}A & Flanker prediction, across sessions & Response history + GLIMPSE vs. Response history (no gaze) (one-sided) & 793 rec. & 0.18 & 0.72 & Holm & --\\
\ref{fig:supp-prestimulus-response-prediction}B & N-back prediction, within session & GLIMPSE vs. Response history (no gaze) & 1,441 rec. & $\leq$0.001 & $\leq$0.012 & Holm & *\\
\ref{fig:supp-prestimulus-response-prediction}B & N-back prediction, within session & Response history + GLIMPSE vs. Response history (no gaze) (one-sided) & 1,441 rec. & 0.57 & 1 & Holm & --\\
\ref{fig:supp-prestimulus-response-prediction}B & N-back prediction, within session & Decoded response history vs. GLIMPSE & 1,441 rec. & $\leq$0.001 & $\leq$0.012 & Holm & *\\
\ref{fig:supp-prestimulus-response-prediction}B & Stroop prediction, within session & GLIMPSE vs. Response history (no gaze) & 658 rec. & 0.046 & 0.23 & Holm & --\\
\ref{fig:supp-prestimulus-response-prediction}B & Stroop prediction, within session & Response history + GLIMPSE vs. Response history (no gaze) (one-sided) & 658 rec. & 0.53 & 1 & Holm & --\\
\ref{fig:supp-prestimulus-response-prediction}B & Flanker prediction, within session & GLIMPSE vs. Response history (no gaze) & 793 rec. & $\leq$0.001 & $\leq$0.012 & Holm & *\\
\ref{fig:supp-prestimulus-response-prediction}B & Flanker prediction, within session & Response history + GLIMPSE vs. Response history (no gaze) (one-sided) & 793 rec. & 0.3 & 0.89 & Holm & --\\
\midrule
\ref{fig:rest-predicts-performance}D & Aggregated performance & GLIMPSE vs. GLIMPSE position & 4,541 sess. & $\leq$0.0002 & $\leq$0.0028 & Holm & *\\
\ref{fig:rest-predicts-performance}D & Aggregated performance & GLIMPSE vs. GLIMPSE pupil & 4,541 sess. & $\leq$0.0002 & $\leq$0.0028 & Holm & *\\
\ref{fig:rest-predicts-performance}D & Aggregated performance & GLIMPSE vs. GLIMPSE validity only & 4,541 sess. & $\leq$0.0002 & $\leq$0.0028 & Holm & *\\
\ref{fig:rest-predicts-performance}D & Aggregated performance & GLIMPSE vs. GLIMPSE random initialisation & 4,541 sess. & $\leq$0.0002 & $\leq$0.0028 & Holm & *\\
\ref{fig:rest-predicts-performance}D & Aggregated performance & GLIMPSE vs. Classical features & 4,541 sess. & $\leq$0.0002 & $\leq$0.0028 & Holm & *\\
\ref{fig:rest-predicts-performance}D & Aggregated performance & GLIMPSE vs. MOMENT unadapted & 4,541 sess. & $\leq$0.0002 & $\leq$0.0028 & Holm & *\\
\ref{fig:rest-predicts-performance}D & Aggregated performance & GLIMPSE vs. Moirai adapted + pretrained top & 4,541 sess. & $\leq$0.0002 & $\leq$0.0028 & Holm & *\\
\ref{fig:rest-predicts-performance}F & Upcoming Stroop & GLIMPSE vs. MOMENT unadapted & 876 rec. & $\leq$0.0001 & $\leq$0.0013 & Holm & *\\
\ref{fig:rest-predicts-performance}F & Upcoming Stroop & GLIMPSE vs. Moirai adapted + pretrained top & 876 rec. & $\leq$0.0001 & $\leq$0.0013 & Holm & *\\
\ref{fig:rest-predicts-performance}F & Upcoming MOT & GLIMPSE vs. MOMENT unadapted & 677 rec. & 0.0058 & 0.052 & Holm & --\\
\ref{fig:rest-predicts-performance}F & Upcoming MOT & GLIMPSE vs. Moirai unadapted & 677 rec. & 0.001 & 0.012 & Holm & *\\
\ref{fig:rest-predicts-performance}F & Upcoming P3b & GLIMPSE vs. MOMENT unadapted & 920 rec. & 0.1 & 0.33 & Holm & --\\
\ref{fig:rest-predicts-performance}F & Upcoming P3b & GLIMPSE vs. Moirai unadapted & 920 rec. & 0.18 & 0.36 & Holm & --\\
\ref{fig:rest-predicts-performance}F & Upcoming N-back & GLIMPSE vs. MOMENT adapted & 1,103 rec. & $\leq$0.0001 & $\leq$0.0013 & Holm & *\\
\ref{fig:rest-predicts-performance}F & Upcoming N-back & GLIMPSE vs. Moirai adapted & 1,103 rec. & $\leq$0.0001 & $\leq$0.0013 & Holm & *\\
\ref{fig:rest-predicts-performance}F & Upcoming MMST & GLIMPSE vs. MOMENT unadapted & 239 rec. & 0.14 & 1 & Holm & --\\
\ref{fig:rest-predicts-performance}F & Upcoming MMST & GLIMPSE vs. Moirai adapted + pretrained top & 239 rec. & 0.75 & 1 & Holm & --\\
\midrule
\ref{fig:supp-age-adjusted-performance}B & Age-adjusted aggregated performance & GLIMPSE vs. GLIMPSE position & 4,545 sess. & 0.012 & 0.016 & Holm & *\\
\ref{fig:supp-age-adjusted-performance}B & Age-adjusted aggregated performance & GLIMPSE vs. GLIMPSE pupil & 4,545 sess. & $\leq$0.0002 & $\leq$0.0028 & Holm & *\\
\ref{fig:supp-age-adjusted-performance}B & Age-adjusted aggregated performance & GLIMPSE vs. GLIMPSE validity only & 4,545 sess. & $\leq$0.0002 & $\leq$0.0028 & Holm & *\\
\ref{fig:supp-age-adjusted-performance}B & Age-adjusted aggregated performance & GLIMPSE vs. GLIMPSE random initialisation & 4,545 sess. & $\leq$0.0002 & $\leq$0.0028 & Holm & *\\
\ref{fig:supp-age-adjusted-performance}B & Age-adjusted aggregated performance & GLIMPSE vs. Classical features & 4,545 sess. & 0.0004 & 0.0028 & Holm & *\\
\ref{fig:supp-age-adjusted-performance}B & Age-adjusted aggregated performance & GLIMPSE vs. MOMENT unadapted & 4,545 sess. & $\leq$0.0002 & $\leq$0.0028 & Holm & *\\
\ref{fig:supp-age-adjusted-performance}B & Age-adjusted aggregated performance & GLIMPSE vs. Moirai adapted + pretrained top & 4,545 sess. & $\leq$0.0002 & $\leq$0.0028 & Holm & *\\
\midrule
\ref{fig:rest-predicts-age}D & Rest age, $r$ & GLIMPSE pupil vs. GLIMPSE position & 7,262 rec. & $\leq$0.0002 & $\leq$0.0006 & Holm & *\\
\ref{fig:rest-predicts-age}D & Rest age, $r$ & GLIMPSE vs. GLIMPSE position & 7,262 rec. & $\leq$0.0002 & $\leq$0.0028 & Holm & *\\
\ref{fig:rest-predicts-age}D & Rest age, $r$ & GLIMPSE vs. GLIMPSE pupil & 7,262 rec. & $\leq$0.0002 & $\leq$0.0028 & Holm & *\\
\ref{fig:rest-predicts-age}D & Rest age, $r$ & GLIMPSE vs. MOMENT unadapted & 7,262 rec. & $\leq$0.0002 & $\leq$0.0028 & Holm & *\\
\ref{fig:rest-predicts-age}D & Rest age, $r$ & GLIMPSE vs. Moirai adapted + pretrained top & 7,262 rec. & $\leq$0.0002 & $\leq$0.0028 & Holm & *\\
\ref{fig:rest-predicts-age}D & Rest age, $r$ & GLIMPSE vs. GLIMPSE random initialisation & 7,262 rec. & $\leq$0.0002 & $\leq$0.0028 & Holm & *\\
\ref{fig:rest-predicts-age}D & Rest age, $r$ & GLIMPSE vs. Classical features & 7,262 rec. & $\leq$0.0002 & $\leq$0.0028 & Holm & *\\
\bottomrule
\end{longtable}\endgroup

\end{document}